\pdfoutput=1
\documentclass[aps,prl,twocolumn,longbibliography,nofootinbib]{revtex4-2}
\usepackage{amsmath,amssymb,amsfonts,bm,mathtools}
\usepackage{graphicx}
\usepackage[dvipsnames]{xcolor}
\usepackage{tikz}
\usetikzlibrary{arrows.meta,calc,positioning,decorations.pathreplacing,decorations.markings,shapes.geometric,patterns,fit,backgrounds}
\usepackage[colorlinks=true,linkcolor=RoyalBlue,citecolor=RoyalBlue,urlcolor=RoyalBlue]{hyperref}

\newif\ifdraftmarks \draftmarksfalse

\newcommand{\Fm}{F}
\newcommand{\Gm}{G}
\newcommand{\Cm}{C}
\newcommand{\Uf}{U^{f}}
\newcommand{\Ug}{U^{g}}
\newcommand{\Ph}{\Phi}
\newcommand{\Bf}{B}

\newcommand{\tr}{\operatorname{tr}}

\newcommand{\Jperp}{J_{\perp}}
\newcommand{\JK}{J_{K}}
\newcommand{\kt}{\kappa_{2}}
\newcommand{\pstar}{p^{*}}

\newcommand{\ii}{\mathrm{i}}

\newcommand{\FLs}{\mathrm{FL}^{*}}
\newcommand{\dSC}{d\text{-SC}}

\newcommand{\per}[2]{#1\text{-}\mathrm{#2}}

\usepackage{pdfpages}
\makeatletter
\AtBeginDocument{\let\LS@rot\@undefined}
\makeatother
\begin{document}

\title{A Lieb--Meissner mechanism for intertwined orders in hole-doped cuprates}

\author{Zhaoyu Han}
\email{zhan@fas.harvard.edu}
\affiliation{Department of Physics, Harvard University, Cambridge, Massachusetts 02138, USA}
\author{Subir Sachdev}
\email{sachdev@g.harvard.edu}
\affiliation{Department of Physics, Harvard University, Cambridge, Massachusetts 02138, USA}

\begin{abstract}

We propose a gauge--matter model in which the cuprates' signature phases, including the $d$-wave superconductor, the pseudogap metal, and stripy charge orders near $p\approx 1/8$, are all reproduced at saddle-point level. The model is minimal for the assumed degrees of freedom, gauge structure, and symmetry, and has only four tuning parameters. With a small perturbation tipping the balance among the nearly degenerate orders, a doping--temperature ($p$--$T$) phase diagram highly reminiscent of that of the cuprates is obtained for certain values of the parameters. The fate of the dynamical gauge flux organizes the phase diagram through a simple mechanism: a fermionic spinon favors $\pi$ flux of the gauge field according to Lieb's theorem, leading to a Fermi liquid at large $p$, whereas a bosonic chargeon, condensed by the Kondo resonance at small $p$, expels this flux through the Meissner effect, leading to a pseudogap regime. At intermediate $p$ the two mechanisms compete and lead to frustration, and the gauge flux can survive only by breaking charge conservation or translation symmetry and possibly also time-reversal symmetry. This provides an explanation of the intertwining of superconductivity, density waves and loop-current orders, and potentially suggests a new origin of the strange metallicity.

\end{abstract}

\maketitle

\begin{figure*}[t]
\centering
\begin{minipage}[t][156pt][t]{214.5pt}{\raggedright\textsf{\textbf{a}}\par}\vfill
{\centering\includegraphics{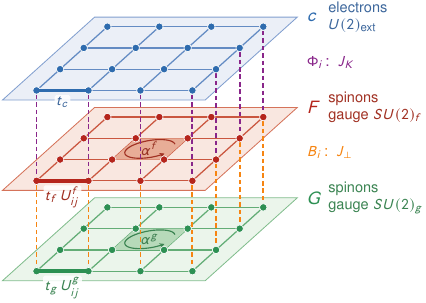}\par}\vfill\end{minipage}\hfill
\begin{minipage}[t][156pt][t]{104.5pt}{\raggedright\textsf{\textbf{b}}\par}\vfill
{\centering\includegraphics{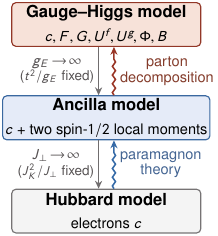}\par}\vfill\nointerlineskip\null\end{minipage}\hfill
\begin{minipage}[t][156pt][t]{179.5pt}{\raggedright\textsf{\textbf{c}}\par}\vfill
{\centering\includegraphics{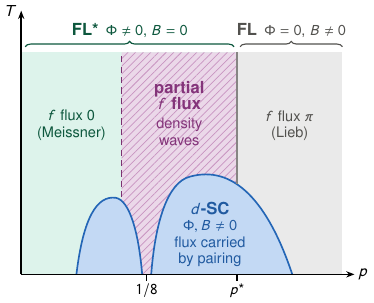}\par}\vfill\end{minipage}
\caption{The model and its phases. (a)~Electrons $c$, with their charge and spin symmetry $U(2)_\text{ext} = [U(1)_{\rm EM}\times SU(2)_{\rm spin}]/\mathbb{Z}_2$, and two layers of
fermionic spinons, $f$ and $g$ (or in matrix form
$\Fm$ and $\Gm$), each with its own $SU(2)$ gauge field on the links, $\Uf_{ij}$ and $\Ug_{ij}$, and carrying spin-$1/2$. The chargeon $\Ph_i$, a
Kondo--Higgs field, binds $c$ to $f$ and carries charge $1$; the bi-fundamental boson $\Bf_i$ binds $f$ to $g$ and carries both gauge charges. The $f$ flux
$\alpha^f_\square$ of a plaquette is defined by the Wilson loop of the $f$ links around it, $W_\square=\tfrac12\tr\prod_{\ell\in\square}\Uf_\ell=\cos\alpha^f_\square$. (b)~Relations to the ancilla model
and the Hubbard model: limits (straight arrows) and approximations that are neither exact nor controlled (wavy arrows)~\cite[Sec.~S2]{SM}. (c)~Schematic phase
diagram: the condensed bosons and the $f$ flux of each phase.
The density waves with partial flux (hatched) form a regime inside $\FLs$. The computed diagrams are in
Figs.~\ref{fig:vanilla} and~\ref{fig:kappa}.}
\label{fig:model}
\end{figure*}

Four decades after the discovery of high-temperature superconductivity in the cuprates~\cite{BednorzMuller1986}, no phenomenological model yet reproduces their global phase diagram in the hole-doped regime, from the pseudogap metal of underdoped samples, through the dome of the $d$-wave superconductor ($\dSC$) and a regime of strange metallicity, to the Fermi liquid (FL) on the overdoped side~\cite{Keimer2015}. Especially puzzling is how closely superconductivity borders on a plethora of other orders, which mostly appear within the pseudogap regime at higher temperatures. Most notably, charge order is found in every major family of hole-doped cuprates~\cite{Comin2016,ArpaiaGhiringhelli2021}, mostly short-ranged~\cite{Ghiringhelli2012,Chang2012,Comin2014,DaSilvaNeto2014},
and high magnetic fields can stabilize it~\cite{WuJulien2011}; it is strongest near a doping of $p\approx1/8$ holes per
copper in the lanthanum and yttrium compounds~\cite{Hucker2011,Croft2014,BlancoCanosa2014}, its fluctuations pervade a
wide region of the phase diagram~\cite{Arpaia2019,ArpaiaGhiringhelli2021}, and in some compounds it persists into
overdoped samples~\cite{Peng2018,Tam2022}. In La$_{2-x}$Ba$_x$CuO$_4$ and related compounds it forms static
stripes~\cite{Tranquada1995,Abbamonte2005,Hucker2011}, which suppress $T_c$ almost to zero near
$p=1/8$~\cite{Moodenbaugh1988,Hucker2011}, with hints of a pair-density wave (PDW)~\cite{Li2007,Berg2007}, a superconductor whose pair field
oscillates in space~\cite{Agterberg2020}. Besides, evidence of broken rotational
symmetry~\cite{Hinkov2008,Daou2010,Lawler2010,Sato2017,Murayama2019}, enhanced nematic susceptibility~\cite{Auvray2019,Ishida2020}, broken time-reversal
symmetry~\cite{Fauque2006,Xia2008,Li2008}
or slow magnetic fluctuations~\cite{Zhang2018}, and broken inversion and mirror
symmetries~\cite{Zhao2017,Lim2022} has also been reported and debated~\cite{MacDougall2008,Mounce2013,Croft2017,Karapetyan2014} in or near the pseudogap regime,
several of them setting in near the temperature at which the pseudogap opens. Such findings have motivated the notion
of intertwined orders: distinct patterns of broken symmetry may have a common
origin~\cite{Kivelson1998,Berg2009,FradkinKivelsonTranquada,Agterberg2020,BergFradkinKivelson2009,Lee2014,Wang2015,NieTarjusKivelson,FernandesOrthSchmalian}.

A similar intertwining behavior appears in numerical studies of paradigmatic models of strongly correlated electrons. In the
Hubbard model at intermediate coupling and in the $t$--$J$ model, the uniform $\dSC$, stripes with and without
superconductivity~\cite{WhiteScalapino1998,Zheng2017,Xu2024}, and PDW~\cite{Himeda2002,Corboz2014} lie extremely close in energy, often within $10^{-2}$ of the electron
hopping per site, so that small changes of the model or of the numerical method decide between
them~\cite{Corboz2014,Zheng2017,JiangDevereaux2019,Qin2022}. At higher temperatures,
numerical studies and cold-atom quantum simulations have found signatures of a
pseudogap~\cite{Wu2018,Simkovic2024,Chalopin2026,Kendrick2026}.

These complicated observations call for a unified explanation. Theories that use a gauge-theory
description of the pseudogap regime have made progress~\cite{Chatterjee2017,Sachdev2019PRB,Sachdev2019RPP,Sachdev2025,Bonetti2026}, in which the pseudogap metal is described as a fractionalized Fermi liquid, $\FLs$: a metal coexisting with a quantum spin liquid with a deconfined emergent gauge field (the asterisk denotes this
residual gauge sector~\cite{Senthil2003,Scheurer2018}), whose Fermi surface encloses only the $p$ doped holes
per site, instead of the $1+p$ of a conventional metal~\cite{Senthil2003,SenthilVojtaSachdev,ZhangSachdev2020}, consistent with the
Hall number~\cite{Badoux2016}, the angle-dependent magnetoresistance~\cite{Fang2022} and its Yamaji
effect~\cite{Chan2025Yamaji,Zhao2026Yamaji}. When a boson carrying the gauge charge condenses from this state, or the gauge
field confines, this parent state can give FL, the $\dSC$, charge order or
antiferromagnetism (AF)~\cite{ZhangSachdev2020,Christos2023,ChristosSachdev2024,Bonetti2024,Pandey2026}. This picture has gained experimental support from a recent scanning tunneling microscopy study, in which the tunneling spectra of underdoped superconductors are well described by a $\dSC$ that emerges from an $\FLs$~\cite{DavisUnpublished}. What remains elusive
is whether a simple version of such a theory can reproduce the global phase diagram of the cuprates, and what makes distinct orders closely intertwine.

Here we design a minimal model that reproduces much of the cuprate phase diagram, guided by a simple, unified mechanism. Besides the
electrons, the model has two species of fermionic spinons, $f$ and $g$, each coupled to its own $SU(2)$ gauge field, called $U^f$ and $U^g$, and
two bosons: a bosonic chargeon $\Ph$, the Kondo--Higgs field that hybridizes the electrons with $f$, and a
bi-fundamental boson $\Bf$ that hybridizes $f$ with $g$ [Fig.~\ref{fig:model}(a)]. These additional degrees of freedom can be regarded as a fractionalization of the paramagnon fluctuations of the Hubbard model~\cite{Hertz76}. Condensing $\Bf$ alone gives
FL, condensing $\Ph$ alone gives $\FLs$, and each condensation is tied to a configuration of the gauge flux of $U^f$. By Lieb's theorem, fermions hopping on a half-filled square lattice gain
energy from flux $\pi$ through every plaquette~\cite{Hasegawa1989,Lieb1994,MacrisNachtergaele}. This energetics favors
the condensation of $\Bf$, which binds $f$ and $g$ into rung singlets and, with both layers at flux $\pi$, gaps out the Dirac spinons of both~\cite[Sec.~S1H]{SM}. The chargeon instead condenses where the $f$ spinons resonate with the
electrons at the Fermi level, and its condensate expels the $f$ flux, as a superconductor expels a magnetic field: a
Meissner effect. Doping tunes between the two limits and opens an intermediate window in which the two mechanisms compete and cause frustration for the flux. There, we
show, a uniform state holds flux only by pairing, and an unpaired state holds flux only by breaking translation
symmetry: in this \emph{Lieb--Meissner mechanism}, superconductivity and density waves are two answers to the same
frustration. This naturally explains their intertwining, and it sets the scale of pairing by the energy of the flux
rather than by a weak-coupling instability of a metal, which is a natural route to the high superconducting $T_c$ of the
cuprates.

The saddle-point solution of the model realizes this picture for suitable couplings. $\FLs$ occupies small $p$ at high temperature and FL occupies large
$p$, and at intermediate $p$ the $\dSC$ and density waves lie within about $10^{-2}$ of the
electron hopping per site of one another. A minimal local term that penalizes only pairing tips this balance. When it is
weak, it leaves a dome of the $\dSC$ at low temperature, below $\FLs$ and beside FL, with a density wave of bond currents
above its top; when it is somewhat stronger, though still much smaller than other terms in the theory~\cite[Sec.~S5E]{SM}, a crystal of hole puddles cuts the dome at
$p=1/8$, closely resembling La$_{2-x}$Ba$_x$CuO$_4$. Several enigmatic features of the cuprates emerge without
further tuning: a superfluid stiffness proportional to the doping on the underdoped side, hole pockets in the pseudogap metal
that resemble Fermi arcs, loop currents in the pseudogap metal, and the sign of the spinon hopping that earlier theories
had to choose to match photoemission and tunneling data. This simple model thus captures much of the global landscape of
the cuprates through one unified mechanism.

\section{Design of the model}
We now build the model  [Fig.~\ref{fig:model}(a)]. The electrons $c_{i\sigma}$
hop on a square lattice, with hoppings fixed to $(t_c,t_{c1},t_{c2})=(1,-0.3,0.1)$ on nearest, diagonal and distance-2
bonds, mimicking the band of the cuprates; energies are therefore in units of $t_c$. The spinons $f_{i\sigma}$ and $g_{i\sigma}$
represent two auxiliary spins, or ancillas, on each site~\cite{ZhangSachdev2020}, written as Abrikosov
fermions~\cite{Abrikosov1965}, as in fermionic theories of quantum spin
liquids~\cite{BaskaranZouAnderson1987,AZHA,DagottoFradkinMoreo1988}; each species hops on nearest-neighbor bonds
$\langle ij\rangle$, with strength $t_f$ or $t_g$, through its own $SU(2)$ gauge field, $\Uf_{ij}$ or $\Ug_{ij}$. The
chargeon $\Ph_i$ carries the $f$ gauge charge and the electric charge; $\Bf_i$ carries both gauge charges and is
neutral~\cite[Secs.~S1A, S1B]{SM}. Writing the fermions as $2\times2$
matrices~\cite{AZHA,DagottoFradkinMoreo1988},
$\Cm_i=\bigl(\begin{smallmatrix}c_{i\uparrow}& c_{i\downarrow}\\ c^\dagger_{i\downarrow}&-c^\dagger_{i\uparrow}
\end{smallmatrix}\bigr)$ and likewise $\Fm_i$ and $\Gm_i$, and each boson as a $2\times2$ matrix with two complex
components, $\Ph_i=\bigl(\begin{smallmatrix}\Phi_{1i}&-\Phi^*_{2i}\\ \Phi_{2i}&\Phi^*_{1i}\end{smallmatrix}\bigr)$
with $|\Ph_i|^2=|\Phi_{1i}|^2+|\Phi_{2i}|^2$, and likewise $\Bf_i$, the Hamiltonian is
\begin{align}
H={}&-\sum_{i,\bm r}t_{\bm r}\,\tr\bigl(\Cm_i^\dagger\tau^3\Cm_{i+\bm r}\bigr)
+\sum_i\Bigl(\frac{|\Ph_i|^2}{\JK}+\frac{|\Bf_i|^2}{\Jperp}\Bigr)\nonumber\\
&+\ii\sum_{\langle ij\rangle}\tr\bigl(t_f\,\Fm_i^\dagger\Uf_{ij}\Fm_j+t_g\,\Gm_i^\dagger\Ug_{ij}\Gm_j\bigr)\nonumber\\
&+\frac{\ii}{2}\sum_i\tr\bigl(\Fm_i^\dagger\Ph_i\Cm_i+\Gm_i^\dagger\Bf_i\Fm_i\bigr)+H_\lambda ,\label{eq:H}
\end{align}
where each trace includes its Hermitian conjugate and $\tau^3$ is a Pauli matrix. The Yukawa couplings let $\Ph$
hybridize $c$ with $f$, and $\Bf$ hybridize $f$ with $g$; the masses $1/\JK$ and $1/\Jperp$ set how readily each boson
condenses: $\JK$ favors $\Ph$, which ties $f$ to the electrons, as the Kondo coupling of a heavy-fermion metal does, and
$\Jperp$ favors $\Bf$, which binds $f$ and $g$ into rung singlets. Below we will consider saddle points with static configurations of $\{\Ph,\Bf,\Uf,\Ug\}$ that minimize the free energy. $H_\lambda$ imposes the Gauss-law constraints of one $f$ and one $g$
spinon per site~\cite{AZHA,AffleckMarston,LNW}, which our static saddle points enforce on
average~\cite[Secs.~S1C--S1E]{SM}. The full action and the commutation relations are given in
the Supplemental Material~\cite[Secs.~S1D, S1E, S2C]{SM}.

This phenomenological model has four tuning parameters, $t_f$, $t_g$, $\JK$ and
$\Jperp$, and is minimal for its degrees of freedom, gauge structure and symmetries: it is the most local Hamiltonian at
the lowest order in the bosons~\cite[Sec.~S1F]{SM}. In particular, the bosons have no kinetic term of their own and
enter only through on-site masses and Yukawa couplings;  the
energetics of the gauge flux come from the fermions, so that the competition between Lieb and Meissner is not put in by hand,
but emerges.

The model is related to existing models by parametric limits and by approximations [Fig.~\ref{fig:model}(b)]. At strong gauge
coupling, $g_E\to\infty$ at fixed $t^2/g_E$, where $g_E$ is the energy of the gauge electric field and $t$ the spinon
hopping, it reduces to the ancilla model of Ref.~\cite{ZhangSachdev2020}, and the
ancilla model becomes the Hubbard model when its two layers of ancillas lock into rung singlets, at large
$\Jperp$~\cite{ZhangSachdev2020,Nikolaenko2021,Christos2023}~\cite[Sec.~S2B]{SM}. Conversely, a paramagnon theory leads from the Hubbard
model to the ancilla model~\cite{Mascot2022}, and a parton decomposition from the ancilla model to
ours~\cite{ZhangSachdev2020,Christos2023}. We note that none of these mappings is controlled at our couplings~\cite[Sec.~S2]{SM}.

To tip the balance among the competing orders, we will also add the simplest bond
term that raises the energy of paired states and leaves every unpaired state unchanged~\cite[Sec.~S1G]{SM},
\begin{equation}
H_2=\kt\sum_{\langle ij\rangle}\bigl|\bigl(\Ph_i^\dagger\Uf_{ij}\Ph_j\bigr)_{12}\bigr|^2 .
\label{eq:H2}
\end{equation}
The matrix $\Ph_i^\dagger\Uf_{ij}\Ph_j$ carries an electron from site $j$ to site $i$ through the $f$ layer, $c_j\to
f_j\to f_i\to c_i$: its diagonal entries hop the electron, and its off-diagonal entries, of charge 2, pair electrons on
the bond. $H_2$ thus penalizes the pair field in $U^f$ that the $f$ layer hands to the electrons. In other words, it punishes how far the $f$ links,
seen from the condensate, are turned from hopping into pairing. It vanishes in every state that conserves charge. We use
$H_2$ as a weak probe of the near-degeneracy, not as an intrinsic part of the theory.  Similar bond terms enter earlier
Higgs theories as terms allowed by symmetry, with chosen coefficients~\cite{Christos2023,Pandey2026}.

\section{Lieb--Meissner mechanism: the heuristics}
First, two simple states describe the two limits of interest [Fig.~\ref{fig:model}(c)]. When only $\Bf$ condenses, it binds $f$ to
$g$ on each site and leaves the electrons alone, leading to an ordinary FL with a large Fermi surface; when only $\Ph$ condenses, the $f$ spinons become
charged and hybridize with the electrons into small hole pockets, while the $g$ spinons form a spin liquid: the
$\FLs$~\cite{ZhangSachdev2020}. What changes between them is the flux of the $f$ gauge field. It is defined by the holonomy $\Uf_\square\equiv\prod_{\ell\in\square}\Uf_{\ell}$, the ordered product of the $f$ links around a
plaquette, whose gauge-invariant half trace, the Wilson loop, we parametrize with an angle $\alpha^f_\square\in[0,\pi]$,
$W_\square\equiv\tfrac12\tr\Uf_\square=\cos\alpha^f_\square$.

Two driving forces act on this flux. The first is Lieb's: a half-filled layer of spinons gains energy from flux $\pi$, so each layer favors it on its own, and every FL of our diagrams has flux $\pi$ in both~\cite[Sec.~S3C]{SM}. The second is a Meissner effect, which is controlled by doping through the Kondo resonance between the $f$ spinons and the electrons at the Fermi level, most strongly at low doping: this resonance condenses
the chargeon, which hybridizes $f$ spinons and electrons, so it senses the difference between the flux of the $f$ links and that
of the electron band, which has none. This causes an energy cost that grows with the condensate, as a magnetic field costs a
superconductor its London energy. It therefore expels the flux: $\alpha^f_\square=0$ in $\FLs$. Similar forces compete in doped quantum dimer models, where the resonance of the dimers favors
flux $\pi$ and the hopping of the doped holes expels it at large doping~\cite{FradkinKivelson1990,Balents2005b}; here
the order is reversed, because the chargeon condensate, unlike a condensate of doped holes, is strongest at low doping.

At intermediate doping, the two factors compete: $\Ph$ is condensed with moderate amplitude, yet the $f$ spinons still gain from flux. However, no uniform, unpaired state can hold that flux~\cite[Sec.~S3C]{SM}; the flux can survive only by breaking a symmetry, and the two ways of doing so go with two different patterns of condensation. In the first, $\Bf$ condenses together with $\Ph$, and
the $f$ and $g$ fluxes take any uniform values; the resulting state is the $\dSC$~\cite{Christos2023}~\cite[Secs.~S3C, S5D]{SM}. Its spinon links pair as in resonating-valence-bond theories of
the cuprates~\cite{Anderson1987,BaskaranZouAnderson1987,KotliarLiu1988,ZhangGrosRiceShiba1988}, and its $f$ flux
grows with that pairing~\cite{AZHA,DagottoFradkinMoreo1988,WenLee1996,HsuMarstonAffleck1991} while the $g$ flux stays nearly unchanged from $\pi$. In the second, $\Ph$
condenses alone, as in $\FLs$, and translation symmetry breaks by forming flux lattices; the resulting state is $\FLs$ coexisting with density waves. If they keep time
reversal, which reverses the phases of unpaired links, every plaquette carries flux 0 or $\pi$, and the quanta of $\pi$
bind to hole-rich puddles where the condensate is weak, forming crystals that recall vortex lattices and the vortices
that earlier theories attached to holes or to charge
order~\cite{Abrikosov1957,LeeWen2001,IvanovLeeWen2000,Tesanovic2004,Balents2005,Pandey2026}. If they break time
reversal, intermediate flux can enter, with circulating currents~\cite[Sec.~S3D]{SM}. The two routes can also combine: PDWs, or superconductors coexisting with density waves, break charge conservation and translation
symmetry together, and a paired state without $\Bf$ condensation keeps the residual gauge sector of $\FLs$, as in the
$\per{2}{PDW}^*$ below.

\begin{figure*}[t]
\centering
\includegraphics[width=\textwidth]{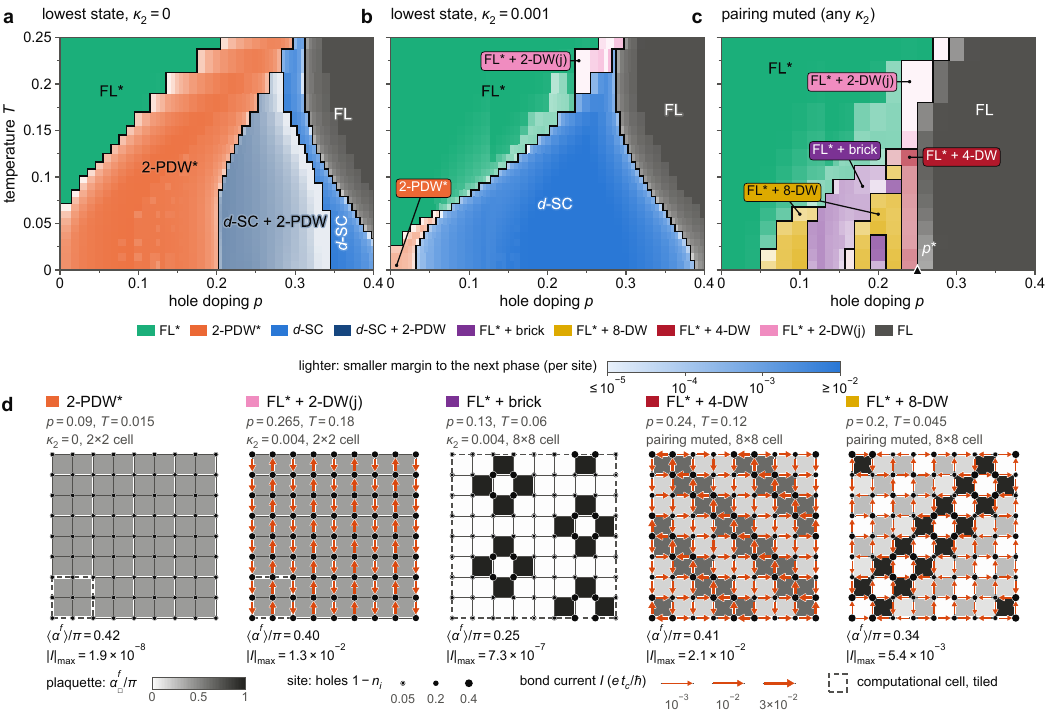}
\caption{Near-degenerate orders and a cuprate-like phase diagram, for the main set of couplings,
$(t_f,t_g,\JK,\Jperp)=(0.3,1,7,7.2)$. (a)~Lowest state without the probe of Eq.~\eqref{eq:H2}, and (b)~with a weak
probe, $\kt=0.001$. (c)~Lowest unpaired state (pairing muted), the same for every $\kt$; one label per phase, with a
leader to each of its regions of four or more cells; triangle: $\pstar$, where $\Ph$ vanishes and $\Bf$ condenses at $T=0.005$. $n$-DW:
density wave of period $n$; brick: the crystal of periods 4 and 8 drawn in (d); (j): a density wave of bond currents at
uniform charge density. Every density wave of (c) has $\Bf=0$, hence the residual gauge sector of $\FLs$. The brightness
of each cell shows the free-energy margin of its state over the lowest state of another phase (key; lighter: closer).
(d)~Flux configurations, at the $(p,T)$ and $\kt$ given above each (two unpaired states, the same at every $\kt$, are
taken from Fig.~\ref{fig:kappa}(a)): plaquettes shaded by the $f$ flux $\alpha^f_\square/\pi$ (white: 0, black: 1), dots
sized by the hole density, arrows for the electric bond currents~\cite[Sec.~S4E]{SM}; the window of the brick is placed
to show its puddles with their clovers of flux. The $\per{2}{PDW}^*$ carries uniform flux through its pairing; the brick
keeps time reversal, with flux $\pi$ on the four plaquettes around each hole puddle; the other density waves carry
currents and intermediate flux.}
\label{fig:vanilla}
\end{figure*}

\section{Nearly degenerate states at intermediate doping}

In this work, we look for saddle points where the fermions move in static fields. We do not search the entire configuration space of these fields. Instead, at each doping and temperature, we search within several families of ansatzes, each restricted to
one class of field configurations on a periodic cell: uniform and period-2 states with every field free, and unpaired crystals with $\Bf=0$ on $8\times8$ cells; we then compare the saddle-point free energies and check the lowest state against fully unrestricted calculations on $8\times8$ cells~\cite[Secs.~S4B, S5A, S5K]{SM}. The unrestricted screening sometimes finds configurations that resemble phase separation and lie lower than the reported state, particularly on the overdoped side; we leave those cases out of the main text but record them in the Supplemental Material~\cite[Sec.~S5K]{SM}. All condensable fields are spin singlets, so magnetism is excluded. Figure~\ref{fig:vanilla} shows the main set of
couplings, $(t_f,t_g,\JK,\Jperp)=(0.3,1,7,7.2)$; at least two more sets give qualitatively similar phase diagrams and
landscapes~\cite[Sec.~S5H]{SM}.

As the heuristics anticipate, $\FLs$ holds the low dopings at high temperature and FL the high dopings
[Fig.~\ref{fig:vanilla}(a)]. Between them two families of states compete. The first is paired: the $\dSC$, alone or
coexisting with a period-2 PDW with wavevector $(\pi,0)$, and, over most of the underdoped side, a period-2 PDW with a
residual gauge sector, $\per{2}{PDW}^*$, in which the $g$ spinons remain deconfined. Unlike the PDWs
reported in the cuprates, of period 4 or 8~\cite{Hamidian2016,Edkins2019}, the $\per{2}{PDW}^*$ should be regarded as an avatar of AF in our restricted calculation: our saddle point excludes magnetic order and keeps the $g$ spinons deconfined, and their confinement would likely produce an AF~\cite{WangNahum2017,Christos2023,ChenSachdevMeng2026}.

The second family is unpaired. We reveal it by computing the restricted phase diagram that allows only unpaired $\FLs$, with possible density waves, and FL [Fig.~\ref{fig:vanilla}(c)]. Between $\FLs$ and FL, from
$p\approx0.06$ to 0.24 at low temperature, the lowest unpaired states are density waves with partial flux
[Fig.~\ref{fig:vanilla}(d)]. All of them have $\Bf=0$, and hence the residual gauge sector of $\FLs$: they are crystals
of hole puddles, mostly $2\times2$ groups of sites with an excess of holes, each surrounded by a clover of $f$ flux, and at high temperature a
period-2 current density wave, $\FLs+\per{2}{DW}$(j). At $p=1/8$ the puddles, each
binding two holes, form a crystal of periods 4 and 8 whose rows are offset like the bricks of a wall, the
$\FLs+\mathrm{brick}$, with flux $\pi$ on the four plaquettes around each puddle and zero elsewhere; the crystals of period 4 or 8
found at other dopings mostly carry currents and intermediate flux. Most of the crystals break the fourfold rotation
symmetry of the lattice, as stripes do, and often carry circulating currents, although none is modulated along one axis
only~\cite[Secs.~S5C, S5D, S5I]{SM}. They are density waves of an $\FLs$. Reference~\cite{ChowdhurySachdev2014} obtained such states instead as instabilities of its hole pockets; they are not the charged domain walls of the AF order found in Hartree--Fock theories of the Hubbard model~\cite{ZaanenGunnarsson1989,Machida1989,Schulz1989,PoilblancRice1989}.

Which particular
crystal is lowest changes from point to point, and crystals on larger cells, or irregular arrangements of the puddles,
lie lower at many points~\cite[Secs.~S5C, S5H, S5N]{SM}; this rugged landscape, reminiscent of a vortex
glass~\cite{Fisher1989,FisherFisherHuse1991}, may reflect glassy behavior or a tendency toward incommensurate
order~\cite[Secs.~S5H, S5I]{SM}. What is robust is that density waves, not a uniform state, are lowest between $\FLs$
and FL when pairing is muted. They end at the critical doping $\pstar\approx0.25$, where, with pairing muted at our
lowest temperature, $\Ph$ vanishes and $\Bf$ condenses. This lies near the top of the would-be $\dSC$ dome.

The two families are nearly degenerate. At $p=1/8$ and low temperature, without the probe, the $\FLs+\mathrm{brick}$ lies only about a
tenth of the Lieb gain above the $\dSC$, the Lieb gain being the energy, $0.295\,t_f$ per site, that a decoupled
half-filled $f$ layer gains from flux $\pi$~\cite[Secs.~S3C, S5B, S5E]{SM}; the brightness in Fig.~\ref{fig:vanilla}
shows how close the next phase lies at every point. No symmetry enforces this near-degeneracy, unlike in theories where
an approximate or emergent symmetry rotates $d$-wave pairing into charge order or AF~\cite{Zhang1997,MetlitskiSachdev2010,Efetov2013,SachdevLaPlaca2013,Christos2023,Hayward2014}:
here superconductivity and the density waves are simply the only two ways of reconciling the $f$ gauge flux with the $\Phi$ condensate.

\begin{figure*}[t]
\centering
\includegraphics[width=\textwidth]{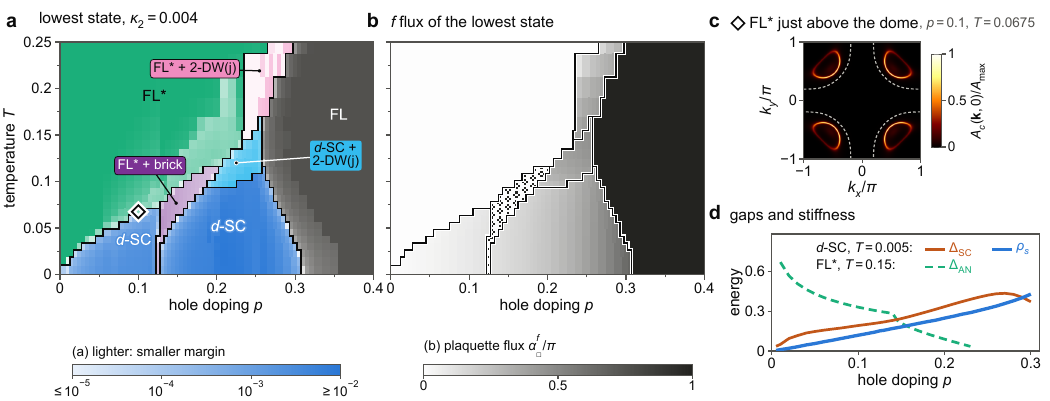}
\caption{Tipping the balance with the probe at $\kt=0.004$, for the couplings of Fig.~\ref{fig:vanilla}. (a)~Lowest
state: the $\FLs+\mathrm{brick}$ cuts the dome of the $\dSC$ at $p=1/8$; $\dSC+\per{2}{DW}$(j) is the $\dSC$ coexisting
with the period-2 current density wave. Diamond: the state of (c). (b)~The $f$ flux $\alpha^f_\square/\pi$ of
the lowest state (white: 0, black: 1); density waves show their own pattern, tiled. (c)~Electron spectral function at
the Fermi level of the $\FLs$ just above the dome, averaged over its four current domains (broadening 0.02); dashed: the
Fermi surface of the bare band at the same density~\cite[Secs.~S4E, S5G]{SM}. (d)~Solid: the uniform $\dSC$ at $T=0.005$, from $p=0.005$ to the overdoped end of its region: its superconducting gap
$\Delta_{\rm SC}$, defined as the largest pairing part of the lowest electron excitation energy on the minimum-gap locus, and its superfluid
stiffness $\rho_s$. Dashed: the antinodal gap $\Delta_{\rm AN}$ of the $\FLs$ at $T=0.15$: the minimum on the zone edge of its lowest electron excitation energy~\cite[Sec.~S5M]{SM}.}
\label{fig:kappa}
\end{figure*}

\section{Tipping the balance: a cuprate-like phase diagram}
Because the two families are so close, a weak penalty on pairing significantly reorganizes the diagram. A weak probe, $\kt=0.001$,
removes most of the $\per{2}{PDW}^*$ [Fig.~\ref{fig:vanilla}(b)]: the $\dSC$ becomes the lowest state across the dome
at low temperature, with $\FLs$ above its underdoped side, FL beyond its overdoped side and the $\FLs+\per{2}{DW}$(j)
above its top, while the $\per{2}{PDW}^*$ survives only at the lowest dopings, $p\le0.06$.
This is already a cuprate-like phase diagram, in its simplest, ``vanilla'' form, in which no density wave cuts the
dome.

A stronger probe tips the balance at $p=1/8$ [Fig.~\ref{fig:kappa}(a)]. At $\kt=0.004$, where it raises the $\dSC$ energy at
$p=1/8$ by about 60\% of its condensation energy~\cite[Sec.~S5E]{SM}, the $\FLs+\mathrm{brick}$
splits the $\dSC$ into two domes: at $p=1/8$ it is the lowest state up to $T\approx0.04$, and at $p=0.13$--0.20 it
replaces the $\dSC$ on warming, between the tops of the two domes. Above the top of the overdoped dome lies the
$\FLs+\per{2}{DW}$(j), and along the upper edge of the dome the $\dSC$ coexists with its current density wave. The
margins are narrow and the competition is subtle, so the boundaries are not sharply determined; but
the existence of a density-wave phase near $p\approx 1/8$ survives every check we made, on a finer momentum mesh, on larger cells and with every field free~\cite[Secs.~S5F, S5K]{SM}. The $f$ flux [Fig.~\ref{fig:kappa}(b)] shows
the two routes of the mechanism side by side: the brick crystal holds a quarter of its plaquettes at $\pi$, while in the $\dSC$
the flux grows smoothly with doping. The two other sets of couplings show the same cut at $p=1/8$ for comparable
strengths of the probe~\cite[Sec.~S5H]{SM}. The diagram recalls that of La$_{2-x}$Ba$_x$CuO$_4$, whose stripes suppress
$T_c$ near $p=1/8$~\cite{Moodenbaugh1988,Hucker2011}.

\section{Matching the phenomenology of the cuprates}

Beyond the shape of the phase diagram, the saddle point reproduces several features of the cuprates, as we list below.

\emph{High-$T_c$.} The two ends of the diagram are fixed: $\FLs$ at small $p$ and FL at
large $p$. In between, the flux must take one of the two
routes, and every option, paired or not, gains energy on the same scale. Nothing
makes any of these scales exponentially small, so no phase need have a small transition temperature. Entropy decides which state takes which temperatures: the $\dSC$, gapped except at its nodes, has almost no entropy at low temperature, whereas an $\FLs$ has a Fermi surface, and hence an entropy $\gamma T$ with $\gamma=\pi^2\rho_0/3$, where $\rho_0$ is the density of states at the Fermi level. The $\dSC$ therefore may give way to the metal at
$T_c\approx(2\Delta E/\gamma)^{1/2}$, where $\Delta E$ is its energy gain over the metal at $T=0$; for $p\le0.2$ this crude estimate captures more than 85\% of the temperature at which the computed free energies of the $\dSC$
and the $\FLs$ cross~\cite[Sec.~S5M]{SM}. The brick at $p=1/8$, commensurate with its density, has even less entropy than the $\dSC$, which is why, once the probe makes it the lowest state at $T\to0$, the
$\dSC$ returns on warming [Fig.~\ref{fig:kappa}(a)].

\emph{Fermi arcs.} Our $\FLs$ is a pseudogap metal: its Fermi surface counts $p$ holes rather than $1+p$. Just above the
dome [Fig.~\ref{fig:kappa}(c)] the quasiparticles on the side of each hole pocket that faces the zone center carry markedly
more electron weight than those on its far side, so that the pocket is brightest there~\cite[Sec.~S5G]{SM} and
resembles the Fermi arcs seen in photoemission~\cite{Norman1998,Kanigel2006}, as in earlier theories of the pseudogap
metal~\cite{YRZ2006,ZhangSachdev2020,Mascot2022,Pandey2026}. The antinodal gap of our $\FLs$, which carries no
pairing, grows toward low doping [dashed in Fig.~\ref{fig:kappa}(d)], as does the pseudogap seen near the antinode in
photoemission~\cite{Hufner2008,Hashimoto2014}. It falls with doping at every temperature we computed~\cite[Sec.~S5M]{SM}.

\emph{The sign of the spinon hopping.} In the gauge where $\Ph_i=|\Ph_i|\,\mathbf 1$, the $f$ spinons carry the
electron's charge, and their nearest-neighbor hopping can be compared with that of the electrons. In every uniform
$\FLs$ and $\dSC$ state we examined, it has the opposite sign~\cite[Sec.~S5M]{SM}. Level repulsion favors this sign: with
opposite dispersions, each occupied electron state meets an empty $f$ state at the same momentum, so the hybridization
through $\Ph$ lowers the energy at every momentum. Earlier ancilla theories argued for this sign heuristically~\cite{ZhangSachdev2020} and assumed it to
obtain hole pockets that fit photoemission spectra of Bi$_2$Sr$_2$CuO$_{6+\delta}$ and
Bi$_2$Sr$_2$CaCu$_2$O$_{8+\delta}$~\cite{Mascot2022,He2011,Chen2019}, and a fit of the
ancilla theory to scanning tunneling spectra of the superconductor also requires it~\cite{DavisUnpublished}; here it readily emerges.

\emph{A superfluid stiffness proportional to the doping.} The stiffness $\rho_s$ of our $\dSC$, the free-energy cost of a
uniform twist of the electrons' phase, grows nearly in proportion to the doping, $\rho_s\approx1.3\,p$
[Fig.~\ref{fig:kappa}(d)], much as observed in the cuprates~\cite{Uemura1989,Bernhard2001}. The
mechanism here is a chain of bindings. The electrons reach the pairing only through two condensates: $\Ph$ ties them to the $f$
spinons, and $\Bf$ ties $f$ to the neutral $g$ spinons, whose flux $\pi$ is, seen from the electrons, the $d$-wave pair
field. A twist of the electrons' phase strains these links in series, and, as in the Ioffe--Larkin rule of slave-boson
theories~\cite{IoffeLarkin1989,NagaosaLee1992,LNW}, the weakest link sets its cost. On the underdoped side that link is
$\Bf$: at small $p$ the $f$ links largely follow the twist, which then strains mostly the binding of $f$ to $g$, at a
cost of order $|\Bf|^2$. We find $|\Bf|^2\sim p$, as one may expect, since each doped hole frees the Kondo partner $f$ of an electron, which can then bind to $g$~\cite[Sec.~S5M]{SM}. The superfluid weight is thus carried by
the doped holes, in the spirit of doped spin liquids, whose charge carriers condense with a density proportional to the
doping~\cite{Anderson1987,KivelsonRokhsarSethna1987,RokhsarKivelson1988,SachdevRead1991,LeeWen1997,Balents2005b,LNW}.
In comparison, the gap $\Delta_{\rm SC}$ grows more rapidly, about as $|\Bf|\propto p^{1/2}$ for small $p\le0.15$, so that
$\rho_s/\Delta_{\rm SC}$ falls toward low doping
[Fig.~\ref{fig:kappa}(d)]~\cite[Sec.~S5M]{SM}. Such behaviors support the scenario that Emery and Kivelson proposed for the cuprates~\cite{EmeryKivelson}: phase
fluctuations, rather than the pairing gap, could set $T_c$ in the underdoped regime.

\emph{Loop currents.} Toward low temperature or larger $p$, much of our $\FLs$ develops uniform bond currents without net current,
which break time reversal, inversion and fourfold rotation, similar to the loop-current order proposed for the pseudogap~\cite{Varma1997,Varma2006}. Each current domain then has a single hole pocket, in one quadrant of the zone, which at low temperature
encloses $p/2$ of the zone per spin, as an $\FLs$ requires~\cite[Sec.~S5G]{SM}. With disorder and fluctuations, these currents, and the
current density waves, could leave vestigial nematic and time-reversal-breaking
orders~\cite{NieTarjusKivelson,FernandesOrthSchmalian}, which may bear on the debated observations in the pseudogap
regime~\cite{Fauque2006,Xia2008,Li2008,Sato2017,Zhao2017}.

\section{Discussion and Outlook}

This work offers a new perspective on $\pstar$. Seen from the side of FL, where the $f$ and $g$ spinons both hold flux $\pi$, the condensation of $\Bf$ can be regarded as a confinement of the $SU(2)\times SU(2)$ gauge theory that turns the spinons into a trivial paramagnet, a perspective complementary to the Higgs description used in this work~\cite{FradkinShenker}. The transition from FL to $\FLs$ can then be viewed as a single Higgs transition of $\Ph$, which couples to the low-energy Dirac nodes of $f$ and to the electron Fermi surface, where the $f$ flux is expected to strongly fluctuate.  Such a critical
point would give a form of $\pstar$ that differs from earlier
proposals~\cite{ZhangSachdev2020,ZhangSachdev2020b,Nikolaenko2021,Bonetti2026} and may lead to strange-metal behavior due to flux fluctuations, which we leave for future studies. Our numerical results already hint at strong fluctuations of the $f$ flux near $p^*$, since many flux configurations lie nearly degenerate.

We do not aim at a quantitative account of every aspect of the cuprates, which saddle-point solutions of a phenomenological model certainly cannot give. We also note several important omissions of the current theory. The first is phase separation. Translation symmetry breaks here because unpaired
links cannot hold uniform flux, not because a long-range Coulomb repulsion frustrates phase
separation~\cite{EmeryKivelson1993}. Phase separation nevertheless appears when our free energies are read with their
convex hull, which we do not draw~\cite[Sec.~S4C]{SM}. We leave it out of the diagrams because fluctuations,
disorder and long-range interactions can all alter the nature of these
transitions~\cite{Baxter1973,Wu1982,ImryWortis1979,AizenmanWehr1989,Greenblatt2009,SpivakKivelson2004,JameiKivelsonSpivak2005},
which is beyond the scope of this work. The second is
fluctuations of the gauge fields, of the bosons and of the flux. No small parameter controls them at our
couplings~\cite[Sec.~S2]{SM}, but the model may be simulable by quantum Monte Carlo methods for lattice gauge theories~\cite{AssaadGrover2016,Xu2019,GazitAssaadSachdev2020,ChenSachdevMeng2026}. The third is magnetism, which the saddle point excludes, so that the phase diagram has no AF phase. However, we anticipate that all phases with a deconfined $g$ sector will be confined to AF, as a recent quantum Monte Carlo study reveals~\cite{ChenSachdevMeng2026}. Therefore, any phases with an asterisk at small $p$ should really be considered as having an AF component at low temperature.

\begin{acknowledgments}
We thank Maine Christos, Pietro Bonetti, Felix Desrochers, Pavel Nosov and especially Steven Kivelson for helpful
discussions. The computations were performed on the FASRC Cannon cluster of Harvard University. Claude Opus 5.5 and GPT
6.2-Astra were used interactively to derive the results and create the plots. The authors reviewed and revised all
AI-generated material.
\end{acknowledgments}

\nocite{Wen2002,Osterwalder1978,FlintDzeroColeman2008,Semenoff1992,Giles1981,tHooft1974,Elitzur1975,
Kotliar1988,Axe1989,Chakravarty2001,KogutSusskind,VojtaSachdev1999,NelsonKosterlitz1977}

\bibliography{refs}

\newpage


\section*{Supplementary material}

# Supplemental Material for “A Lieb–Meissner mechanism for intertwined orders in hole-doped cuprates”


Zhaoyu Han[1] and Subir Sachdev[1]

[1]*Department of Physics, Harvard University, Cambridge, Massachusetts 02138, USA*


## CONTENTS

## GUIDE

The table below points from each statement of the main text to the section, figure or table of this Supplemental Material that supports it. Section S1 defines the model, Sec. S2 relates it to the ancilla and Hubbard models, Sec. S3 gives the gauge-invariant flux and the mechanism, Sec. S4 the method, Sec. S5 the results, and Sec. S6 the data and code.

| statement of the main text | where in the Supplemental Material |
| --- | --- |
| *Model and phases* | |
| fields, gauge and global symmetries, Hamiltonian, coupling sets | Secs. S1A–C; Tables S1, S2 |
| Gauss law, electric term $g_E$, path integral and static saddle point | Secs. S1D, S1E |
| the model is minimal and phenomenological; the hopping of $\Phi$ is omitted | Sec. S1F |
| the $\kappa_2$ probe: the simplest bond term vanishing on unpaired states, the pairing angle, why a probe | Sec. S1G |
| phases as Higgs patterns; what the asterisk means | Sec. S1H; Table S3 |
| relations to the ancilla and Hubbard models, and what they control | Sec. S2; Table S4 |
| *Flux and mechanism* | |
| gauge-invariant flux $\alpha_\square$; Wilson loops; the frame of $\Phi$ | Secs. S3A, S3B; Fig. S1 |
| Lieb's gain, $0.295\,t$ per site, and its check for $SU(2)$ links | Secs. S3C, S5D; Eq. (S67) |
| a uniform state holds flux only by pairing, an unpaired one only by breaking translation; quanta of $\pi$ with time reversal, intermediate flux without | Sec. S3C; Table S5 |
| the flux of the $d$-SC grows with the pairing of its links ($4\beta$), the gauge-invariant form of the staggered flux | Sec. S3C; Eq. (S69) |
| puddles, flux $\pi$ on four plaquettes where $\lvert\Phi\rvert$ is weak; not vortex lattices | Sec. S3D; Fig. S1(d) |
| *Method* | |
| functional; restricted families, grids, joins, continuation in $\kappa_2$, acceptance | Secs. S4A, S4B |
| labels at fixed density, resolution, $T_c$ and $T_X$; names of states | Secs. S4C, S4D |
| electron spectral function, currents in the figures; checks of the code | Secs. S4E, S4F |
| *Results* | |
| coupling sets and calculations; the families of saddle points compared | Sec. S5A; Table S6 |
| Fig. 2(a): the diagram at $\kappa_2 = 0$; the 2-PDW$^*$; the competition near 1/8 is close but not degenerate | Sec. S5B; Tables S7, S8; Fig. S3 |
| Fig. 2(b): the diagram at $\kappa_2 = 0.001$; margins at 1/8; $T_c$ | Sec. S5M |
| Fig. 2(c): pairing muted; the crystals, their symmetries and currents; where FL begins ($p^*$); larger cells; cross-seeding | Secs. S5C, S5N |
| Figs. 2(a) and 3(a): checks with every field free; the overdoped side at $\kappa_2 = 0.004$ | Sec. S5K; Table S13 |
| Figs. 2(d), 3(b): flux patterns and currents; two routes of the flux | Secs. S3D, S5D; Table S9; Figs. S4, S6 |
| what $\kappa_2$ does; its cost to the $d$-SC; the ladder at 1/8; the series from 0 to 0.005 | Sec. S5E; Table S10; Fig. S5 |
| Fig. 3(a): the main set at $\kappa_2 = 0.004$; the brick region and its neck; $T_c$, $T_X$; larger cells | Sec. S5F; Fig. S6 |
| the flux of the $d$-SC grows smoothly with $p$ (from $0.006\pi$ to $0.66\pi$ along $T = 0.005$ at $\kappa_2 = 0.004$) | Sec. S5D; Fig. S4 |
| Fig. 3(c): currents of FL$^*$, unchanged on meshes up to $384 \times 384$, inversion breaking; one pocket per current domain, Luttinger count, arcs | Sec. S5G; Table S9 |
| Fig. 3(d): the $d$-SC at $\kappa_2 = 0.004$ (and at 0.001, Fig. S8); superfluid stiffness, phase fluctuations, gaps; the antinodal gap of FL$^*$; sign of the $f$ hopping | Sec. S5M; Fig. S8 |
| high $T_c$: energy gains and entropies of the competing states, $T_c \approx (2\Delta E/\gamma)^{1/2}$ | Sec. S5M |
| robustness: the two corroborating sets, sensitivity to $\kappa_2$, standard and regular variants of the join | Sec. S5H; Tables S11, S12; Figs. S2, S7 |
| near-degenerate packings of the puddles; commensuration with the cell; glassiness | Secs. S4B, S5I |
| first-order transitions | Sec. S5J |
| checks with every field free at 132 points of the main set and 319 of $(0.25, 1.4, 7, 9)$; the cut at 1/8; the overdoped caveat; density-modulated states that resemble phase separation | Sec. S5K; Table S13 |
| magnetism: excluded by construction; the starred phases are expected to confine into Néel order at small $p$ | Secs. S1B, S1H |
| limits of the method | Sec. S5L |
| data and code | Sec. S6 |

# S1. THE MODEL

The main text studies the static saddle point of one lattice model: electrons coupled to two layers of fermionic spinons through two Higgs fields, with an $SU(2)$ gauge field on the bonds of each spinon layer. Its form descends from the ancilla theory of the pseudogap metal [1–6], by an exact parton rewriting and one approximation, the fixed modulus of the bond fields (Sec. S2C). We do not rely on this derivation, and treat the model as phenomenological, in the spirit of Ginzburg and Landau: it contains the fields that the phases need, couples the Higgs fields only on site and at the lowest order that the symmetries allow, and leaves the rest, including the stiffness of the Higgs fields and the energetics of the gauge flux, to the fermions. This section defines the fields (Sec. S1A), their symmetries (Sec. S1B), the Hamiltonian and the coupling sets (Sec. S1C), the gauge-invariant Hilbert space (Sec. S1D) and the path integral whose saddle point we compute (Sec. S1E). It then states in what sense the model is minimal (Sec. S1F), defines the one added term, $\kappa_2$ (Sec. S1G), and lists the phases (Sec. S1H).

## A. Degrees of freedom

*Fermions as $2 \times 2$ matrices.* The sites $i$ of the square lattice (lattice constant 1; nearest-neighbor pairs $\langle ij \rangle$ counted once, positively oriented bonds $(i, i + \hat{\mu})$, $\hat{\mu} = \hat{x}, \hat{y}$) carry three species of spin-$\frac{1}{2}$ fermions: the electrons $c_{i\sigma}$, and the spinons $f_{i\sigma}$ and $g_{i\sigma}$, which represent the spins of the two ancilla layers [1]. Each species is collected in a matrix,

$$X_i = \begin{pmatrix} x_{i\uparrow} & x_{i\downarrow} \\ x_{i\downarrow}^\dagger & -x_{i\uparrow}^\dagger \end{pmatrix}, \quad (X, x) \in \{(C, c), (F, f), (G, g)\}, \qquad X_i^\star = -\tau^y X_i\, \sigma^y. \tag{S1}$$

The rows carry a Nambu index, acted on from the left by Pauli matrices $\boldsymbol{\tau}$ (gauge index for the spinons, charge index for the electrons); the columns carry spin, acted on from the right by Pauli matrices $\boldsymbol{\sigma}$. The first column is the Nambu doublet $\Psi_{xi} = (x_{i\uparrow}, x_{i\downarrow}^\dagger)^T$, the doublet $\psi_i$ of the $SU(2)$ mean-field theory of spin liquids [7]; the second, $\mathrm{i}\tau^y (\Psi_{xi}^\dagger)^T$, is the doublet $\bar{\psi}_i = \mathrm{i}\tau^2 \psi_i^*$ of Ref. [8]. They are tied by the second relation in Eq. (S1) ($X^\star$: Hermitian conjugate of every entry, not transposed), which $X_i \to V X_i R^T$ preserves for $V, R \in SU(2)$: the left $SU(2)$ is the gauge redundancy of the spinons [7–9], the right one spin rotation, and $x \to e^{\mathrm{i}\theta} x$ is the subgroup $e^{\mathrm{i}\theta\tau^3}$ of the left $SU(2)$, not an extra $U(1)$.

*Trace identities.* Every term of the model is a trace $\mathrm{tr}(X_i^\dagger A Y_j)$ with a c-number block $A$ on the Nambu index. Let $q = a_0 + \mathrm{i}\boldsymbol{a} \cdot \boldsymbol{\tau}$ be a real quaternion ($a_\mu$ real). For two different species, or two different sites,

$$\mathrm{tr}\left(X_i^\dagger\, \mathrm{i}q\, Y_j\right) = \Psi_{xi}^\dagger\, \mathrm{i}q\, \Psi_{yj} + \mathrm{h.c.} = \mathrm{tr}\left(Y_j^\dagger (\mathrm{i}q)^\dagger X_i\right), \tag{S2}$$

$$\mathrm{i}q = \begin{pmatrix} A_{11} & A_{12} \\ A_{12}^* & -A_{11}^* \end{pmatrix} : \qquad \mathrm{tr}\left(X_i^\dagger\, \mathrm{i}q\, Y_j\right) = A_{11} \sum_\sigma x_{i\sigma}^\dagger y_{j\sigma} + A_{12} \left(x_{i\uparrow}^\dagger y_{j\downarrow}^\dagger - x_{i\downarrow}^\dagger y_{j\uparrow}^\dagger\right) + \mathrm{h.c.}, \tag{S3}$$

$$\mathrm{tr}\left(X_i^\dagger \tau^a X_i\right) = 2\, \Psi_{xi}^\dagger \tau^a \Psi_{xi}, \qquad \Psi_{xi}^\dagger \tau^3 \Psi_{xi} = n_{xi} - 1, \qquad \mathrm{tr}\left(X_i^\dagger X_i\right) = 2. \tag{S4}$$

So the trace with a block $\mathrm{i}q$ is Hermitian and contains its own Hermitian conjugate, while $\mathrm{tr}(X_i^\dagger q Y_j)$ is anti-Hermitian: a Hermitian coupling of two matrices has a block (S3), a spin-singlet hopping $A_{11}$ plus a spin-singlet pair amplitude $A_{12}$, with no triplet part. Equation (S4) holds on one site, with $n_{xi} = \sum_\sigma x_{i\sigma}^\dagger x_{i\sigma}$. These operator identities hold without ordering constants, which we verified on the full Fock space; they make the trace form of every term below exact.

*Spin and gauge charge.* For $(L, \ell) \in \{(F, f), (G, g)\}$,

$$X_i^\dagger X_i = \mathbf{1} + 2\, \boldsymbol{S}_{Xi} \cdot \boldsymbol{\sigma}^T, \qquad \boldsymbol{S}_{Xi} = \tfrac{1}{4}\, \mathrm{tr}\left(X_i^\dagger X_i\, \boldsymbol{\sigma}^T\right) = \tfrac{1}{2} \sum_{\sigma\sigma'} x_{i\sigma}^\dagger \boldsymbol{\sigma}_{\sigma\sigma'} x_{i\sigma'}, \tag{S5}$$

$$Q_{\ell i}^a = \tfrac{1}{4}\, \mathrm{tr}\left(L_i^\dagger \tau^a L_i\right) = \tfrac{1}{2} \Psi_{\ell i}^\dagger \tau^a \Psi_{\ell i}, \qquad Q_{\ell i}^3 = \tfrac{1}{2}(n_{\ell i} - 1), \qquad Q_{\ell i}^1 + \mathrm{i} Q_{\ell i}^2 = \ell_{i\uparrow}^\dagger \ell_{i\downarrow}^\dagger. \tag{S6}$$

$\boldsymbol{S}_{Ci}$ is the electron spin. The gauge charges commute with the spin, and $e^{\mathrm{i}\boldsymbol{\theta} \cdot \boldsymbol{Q}_{\ell i}}$ maps $L_i$ to $e^{-\mathrm{i}\boldsymbol{\theta} \cdot \boldsymbol{\tau}/2} L_i$. The four states of a site split into a spin doublet that is a gauge singlet (one spinon) and a gauge doublet that is a spin singlet (no spinon or two), so the spin is unchanged by an independent $SU(2)$ rotation of $L_i$ on every site. For the electrons the band keeps only the subgroup $e^{\mathrm{i}\gamma\tau^3}$, electromagnetism.

*Links.* Each spinon layer $\ell = f, g$ has a link $U_{ij}^\ell \in SU(2)$ on every nearest-neighbor bond, with $U_{ji}^\ell = U_{ij}^{\ell\dagger}$. On the positively oriented bond $(i, i + \hat{\mu})$ the spinons hop with the block $\mathrm{i}t_\ell U_{i,i+\hat{\mu}}^\ell$: by Eq. (S3), a spinon hopping and a spin-singlet spinon pair amplitude, with $|(\mathrm{i}t_\ell U_{ij}^\ell)_{11}|^2 + |(\mathrm{i}t_\ell U_{ij}^\ell)_{12}|^2 = t_\ell^2$. This is the general spin-rotation-invariant bond matrix of the $SU(2)$ mean-field theory, $\mathrm{i}\rho_{ij} W_{ij}$ with real $\rho_{ij}$ and $W_{ij} \in SU(2)$ [7], with its modulus fixed, $\rho_{ij} = t_\ell$. Only the direction $U_{ij}^\ell$ varies: it is the lattice gauge field of $SU(2)_\ell$.

TABLE S1. How the fields transform. $V_i$, $W_i$ are local; $R$, $e^{\mathrm{i}\gamma}$ and the lattice operation $\mathtt{g}$ (site $i$ to $\mathtt{g}(i)$; $\epsilon_{ij} = -1$ on bonds whose orientation it reverses, $+1$ otherwise) are global; $\mathcal{T}$ is antiunitary. Empty: invariant ($\mu_c$ under all). Below the line, composites ($M_{ij}$ of Sec. S1G, the plaquette holonomy $U^f(\square)$ of Eq. (S55), $\chi_{ij} = \sum_\sigma \langle c^\dagger_{i\sigma} c_{j\sigma}\rangle$, $\Delta_{ij} = \langle c_{i\uparrow}c_{j\downarrow} - c_{i\downarrow}c_{j\uparrow}\rangle$). The charges $\boldsymbol{Q}_{\ell i}$ are adjoint and go to $(Q^1, -Q^2, Q^3)$ under $\mathcal{T}$.

| field | $SU(2)_f$ | $SU(2)_g$ | $SU(2)_{\mathrm{s}}$ | $U(1)_{\mathrm{em}}$ | lattice $\mathtt{g}$ | $\mathcal{T}$ |
| --- | --- | --- | --- | --- | --- | --- |
| $C_i$ | | | $C_i R^T$ | $e^{\mathrm{i}\gamma\tau^3} C_i$ | $C_{\mathtt{g}(i)}$ | $C_i(-\mathrm{i}\sigma^y)$ |
| $F_i$ | $V_i F_i$ | | $F_i R^T$ | | $F_{\mathtt{g}(i)}$ | $F_i(-\mathrm{i}\sigma^y)$ |
| $G_i$ | | $W_i G_i$ | $G_i R^T$ | | $G_{\mathtt{g}(i)}$ | $G_i(-\mathrm{i}\sigma^y)$ |
| $U^f_{ij}$ | $V_i U^f_{ij} V_j^\dagger$ | | | | $\epsilon_{ij} U^f_{\mathtt{g}(i)\mathtt{g}(j)}$ | $-U^{f*}_{ij}$ |
| $U^g_{ij}$ | | $W_i U^g_{ij} W_j^\dagger$ | | | $\epsilon_{ij} U^g_{\mathtt{g}(i)\mathtt{g}(j)}$ | $-U^{g*}_{ij}$ |
| $\Phi_i$ | $V_i \Phi_i$ | | | $\Phi_i e^{-\mathrm{i}\gamma\tau^3}$ | $\Phi_{\mathtt{g}(i)}$ | $-\Phi_i^*$ |
| $B_i$ | $B_i V_i^\dagger$ | $W_i B_i$ | | | $B_{\mathtt{g}(i)}$ | $-B_i^*$ |
| $\boldsymbol{\lambda}_{fi} \cdot \boldsymbol{\tau}$ | $V_i(\cdot)V_i^\dagger - \dot{V}_i V_i^\dagger$ | | | | $\boldsymbol{\lambda}_{f\mathtt{g}(i)} \cdot \boldsymbol{\tau}$ | $(\cdot)^*$ |
| $\boldsymbol{\lambda}_{gi} \cdot \boldsymbol{\tau}$ | | $W_i(\cdot)W_i^\dagger - \dot{W}_i W_i^\dagger$ | | | $\boldsymbol{\lambda}_{g\mathtt{g}(i)} \cdot \boldsymbol{\tau}$ | $(\cdot)^*$ |
| $M_{ij} = \Phi_i^\dagger U^f_{ij} \Phi_j$ | | | | $e^{\mathrm{i}\gamma\tau^3}(\cdot)\, e^{-\mathrm{i}\gamma\tau^3}$ | $\epsilon_{ij} M_{\mathtt{g}(i)\mathtt{g}(j)}$ | $-M^*_{ij}$ |
| $U^f(\square)$ | $V_i(\cdot)V_i^\dagger$ | | | | image | $U^f(\square)^*$ |
| $\chi_{ij}$, $\Delta_{ij}$ | | | | $\chi_{ij}$, $e^{2\mathrm{i}\gamma}\Delta_{ij}$ | image | $\chi^*_{ij}$, $\Delta^*_{ij}$ |

*Bosons.* On every site a Kondo–Higgs field $\Phi_i$ couples $F_i$ to $C_i$, and a bi-fundamental boson $B_i$ couples $G_i$ to $F_i$. Both are real quaternions,

$$\Phi_i = a_{0i} + \mathrm{i}\boldsymbol{a}_i \cdot \boldsymbol{\tau} = \begin{pmatrix} \Phi_{1i} & -\Phi^*_{2i} \\ \Phi_{2i} & \Phi^*_{1i} \end{pmatrix}, \qquad \Phi_{1i} = a_{0i} + \mathrm{i}a_{3i}, \quad \Phi_{2i} = \mathrm{i}a_{1i} - a_{2i}, \tag{S7}$$

$$|\Phi_i|^2 = \det \Phi_i = \tfrac{1}{2} \operatorname{tr} \Phi_i^\dagger \Phi_i = |\Phi_{1i}|^2 + |\Phi_{2i}|^2 = \textstyle\sum_\mu a_{\mu i}^2, \qquad \Phi_i = |\Phi_i|\, P_i, \quad P_i \in SU(2), \tag{S8}$$

and $B_i$ likewise from $(B_{1i}, B_{2i})$; the frame $P_i$ is defined where $\Phi_i \neq 0$. $\Phi_1$ hybridizes $f$ with $c$ and $\Phi_2$ pairs them into a spin singlet [Eq. (S13)]; $B_1$ and $B_2$ do the same for $g$ and $f$. Each site also carries three real multipliers per layer, $\boldsymbol{\lambda}_{fi}$ and $\boldsymbol{\lambda}_{gi}$, and the electrons have one global chemical potential $\mu_c$. Energies, temperatures and couplings are in units of the electron hopping $t_c$ ($k_B = \hbar = 1$); $|\Phi|$ and $|B|$ are energies.

## B. Symmetries

The model has the local gauge symmetry $SU(2)_f \times SU(2)_g$, with $V_i \in SU(2)_f$ and $W_i \in SU(2)_g$ chosen independently on every site, and four global symmetries: electromagnetism $U(1)_{\mathrm{em}}$, spin rotation $SU(2)_{\mathrm{s}}$, the space group of the square lattice (translations and the point group $C_{4v}$ of a site), and time reversal $\mathcal{T}$ (Table S1). The spinons, their links and $B$ are electrically neutral; $\Phi_i$ carries the $f$ gauge index on its left and electric charge on its right, its first column being an $SU(2)_f$ doublet with the charge of $c^\dagger$, as befits $\langle c^\dagger_{i\sigma} f_{i\sigma}\rangle$. Spin rotation is global; the original ancilla construction also gauges it, to build in a constraint that holds at infinite rung exchange [1], which is not needed at finite $J_\perp$.

*Every coupling is a spin singlet.* Every term below has the form $\operatorname{tr}(X_i^\dagger A Y_j)$ with $A$ on the Nambu index, so a spin rotation $X_i \to X_i R^T$ cancels inside the trace, and only the fermions carry spin. For every configuration of the bosonic fields the fermion Hamiltonian and its thermal state are spin-rotation invariant: no saddle point has a magnetic moment, a spin-density wave or triplet pairing (we also verified this on random fields). The model is thus restricted by construction to states without magnetic order. Magnetism can arise only beyond the saddle point: the deconfined $SU(2)_g$ gauge field of the starred phases (Sec. S1H) is expected to confine into Néel order [5, 10, 11], so that the starred phases at small $p$ stand for antiferromagnets.

*Lattice operations* relabel sites and bonds. The sign $\epsilon_{ij}$ comes from the factor $\mathrm{i}$ of the hopping block, odd under reversal of the bond: by Eq. (S2), $\operatorname{tr}(F_j^\dagger\, \mathrm{i}t_f U_{ij}^{f\dagger} F_i) = -\operatorname{tr}(F_i^\dagger\, \mathrm{i}t_f U_{ij}^f F_j)$. The signs are a central gauge transformation [e.g., $V_i = (-1)^{x_i}$ for the mirror $x \to -x$], so lattice operations act on gauge-invariant quantities as pure relabelings. The electron band respects the full space group.

*Time reversal* maps $c_{i\uparrow} \to c_{i\downarrow}$, $c_{i\downarrow} \to -c_{i\uparrow}$, and likewise $f$ and $g$, that is, $X_i \to X_i(-\mathrm{i}\sigma^y)$, and conjugates c-numbers, so that $\operatorname{tr}(X_i^\dagger A Y_j) \to \operatorname{tr}(X_i^\dagger A^* Y_j)$; the blocks $\mathrm{i}t_\ell U^\ell_{ij}$, $\frac{\mathrm{i}}{2}\Phi_i$, $\frac{\mathrm{i}}{2}B_i$ are restored by $U^\ell \to -U^{\ell *}$, $\Phi \to -\Phi^*$,

$B \to -B^*$. Since $-U^* = -(\mathrm{i}\tau^y)U(\mathrm{i}\tau^y)^\dagger$, time reversal acts on the links alone as the gauge transformation $V_i = W_i = (-1)^{x_i+y_i}\mathrm{i}\tau^y$: links by themselves cannot break it, and Wilson loops are even; its breaking shows only in quantities read in the frame $P_i$ of $\Phi$ (Sec. S3A). In general a state keeps a symmetry if it maps every gauge-invariant quantity to itself, charged ones up to one global electromagnetic phase; on the fields it may then act with a gauge transformation, as in the projective symmetry group [7].

## C. The Hamiltonian

At given links, Higgs fields and multipliers the Hamiltonian is quadratic in the fermions,

$$H = H_c + H_F + H_G + H_\Phi + H_B + H_\lambda. \tag{S9}$$

This is the model without the probe, $\kappa_2 = 0$. The probe $H_2$ of Sec. S1G is added for the phase diagrams with $\kappa_2 > 0$; the electric term $H_E$ of Sec. S1D completes the quantum theory of the links but does not enter the saddle point (Sec. S1E).

*Electrons.*

$$H_c = -\sum_{i,\boldsymbol{r}} t_{\boldsymbol{r}} \,\mathrm{tr}\left(C_i^\dagger \tau^3 C_{i+\boldsymbol{r}}\right) - \frac{\mu_c}{2}\sum_i \mathrm{tr}\left(C_i^\dagger \tau^3 C_i\right) = -\sum_{i,\boldsymbol{r}} t_{\boldsymbol{r}} \sum_\sigma \left(c_{i\sigma}^\dagger c_{i+\boldsymbol{r},\sigma} + \mathrm{h.c.}\right) - \mu_c \sum_i \left(n_{ci} - 1\right), \tag{S10}$$

by Eqs. (S3) and (S4), since $\tau^3 = \mathrm{i}(-\mathrm{i}\tau^3)$ has the form $\mathrm{i}q$. Here $\boldsymbol{r}$ runs over one of each pair $\pm\boldsymbol{r}$, with $t_{\boldsymbol{r}} = t_c$ for $\hat{x}, \hat{y}$, $t_{c1}$ for $\hat{x} \pm \hat{y}$ and $t_{c2}$ for $2\hat{x}, 2\hat{y}$: the band $\varepsilon_{\boldsymbol{k}} = -2t_c(\cos k_x + \cos k_y) - 4t_{c1}\cos k_x \cos k_y - 2t_{c2}(\cos 2k_x + \cos 2k_y)$, with $(t_c, t_{c1}, t_{c2}) = (1, -0.3, 0.1)$ throughout. These hopping ratios are of the size used for the bands of $\mathrm{Bi_2Sr_2CaCu_2O_{8+\delta}}$ and $\mathrm{YBa_2Cu_3O_{6+\mathit{x}}}$, but the band has no longer-range or interlayer hopping, and its van Hove singularity lies at $p = 0.50$, at a higher doping than in those materials: the Fermi surface of the model's FL is hole-like at every doping below 0.50. The multiplier $\mu_c$ fixes the mean density, $n_c = 1 - p$. The electrons interact only through their coupling to the $f$ layer.

*Spinon layers.*

$$H_F = \mathrm{i}t_f \sum_{i,\hat{\mu}} \mathrm{tr}\left(F_i^\dagger U^f_{i,i+\hat{\mu}} F_{i+\hat{\mu}}\right), \qquad H_G = \mathrm{i}t_g \sum_{i,\hat{\mu}} \mathrm{tr}\left(G_i^\dagger U^g_{i,i+\hat{\mu}} G_{i+\hat{\mu}}\right). \tag{S11}$$

Each trace contains its Hermitian conjugate, so the sums run over positively oriented bonds only. A bond of $H_F$ is the spinon hopping $(\mathrm{i}t_f U^f_{ij})_{11} \sum_\sigma f_{i\sigma}^\dagger f_{j\sigma}$ plus the singlet pair amplitude $(\mathrm{i}t_f U^f_{ij})_{12}(f_{i\uparrow}^\dagger f_{j\downarrow}^\dagger - f_{i\downarrow}^\dagger f_{j\uparrow}^\dagger)$, plus their Hermitian conjugates; $U^f_{ij} = -\mathrm{i}\tau^3$ on every bond, for instance, is the uniform real hopping $+t_f \sum_\sigma (f_{i\sigma}^\dagger f_{j\sigma} + \mathrm{h.c.})$, with zero flux.

*Kondo–Higgs field and bi-fundamental boson.*

$$H_\Phi = \sum_i \left[\frac{\det \Phi_i}{J_K} + \frac{\mathrm{i}}{2}\,\mathrm{tr}\left(F_i^\dagger \Phi_i C_i\right)\right], \qquad H_B = \sum_i \left[\frac{\det B_i}{J_\perp} + \frac{\mathrm{i}}{2}\,\mathrm{tr}\left(G_i^\dagger B_i F_i\right)\right], \tag{S12}$$

$$\frac{\mathrm{i}}{2}\,\mathrm{tr}\left(F_i^\dagger \Phi_i C_i\right) = \frac{\mathrm{i}}{2}\,\Phi_{1i} \sum_\sigma f_{i\sigma}^\dagger c_{i\sigma} - \frac{\mathrm{i}}{2}\,\Phi_{2i}^* \left(f_{i\uparrow}^\dagger c_{i\downarrow}^\dagger - f_{i\downarrow}^\dagger c_{i\uparrow}^\dagger\right) + \mathrm{h.c.}, \tag{S13}$$

and likewise $\frac{\mathrm{i}}{2}\,\mathrm{tr}(G_i^\dagger B_i F_i)$ with $(f, c, \Phi) \to (g, f, B)$. The masses $\det \Phi_i/J_K = |\Phi_i|^2/J_K$ and $\det B_i/J_\perp$ are positive, so neither field condenses on its own, only where the fermions make it favorable; at the saddle point with $\kappa_2 = 0$, $\Phi_{1i} = \frac{\mathrm{i}}{2}J_K \sum_\sigma \langle c_{i\sigma}^\dagger f_{i\sigma}\rangle$ is a hybridization and $\Phi_{2i}$ the corresponding pair amplitude [Eq. (S45)].

*Multipliers.*

$$H_\lambda = \frac{1}{2}\sum_i \sum_{\ell=f,g} \boldsymbol{\lambda}_{\ell i} \cdot \mathrm{tr}\left(L_i^\dagger \boldsymbol{\tau} L_i\right) = \sum_{i,\ell} \boldsymbol{\lambda}_{\ell i} \cdot \Psi_{\ell i}^\dagger \boldsymbol{\tau} \Psi_{\ell i} = 2\sum_{i,\ell} \boldsymbol{\lambda}_{\ell i} \cdot \boldsymbol{Q}_{\ell i}, \tag{S14}$$

with $L = F$ for $\ell = f$ and $L = G$ for $\ell = g$. In electron language $\boldsymbol{\lambda} \cdot \Psi_{\ell i}^\dagger \boldsymbol{\tau} \Psi_{\ell i} = \lambda^3(n_{\ell i} - 1) + [(\lambda^1 - \mathrm{i}\lambda^2)\,\ell_{i\uparrow}^\dagger \ell_{i\downarrow}^\dagger + \mathrm{h.c.}]$: a chemical potential and an on-site pair field for each layer, which impose one spinon per site and no on-site pair on average (Sec. S1E).

*Parameters and coupling sets.* Besides the band, the model has four couplings, quoted as $(t_f, t_g, J_K, J_\perp)$; $\kappa_2$ is the strength of the probe of Sec. S1G. Table S2 lists the sets used in this work: the main set $(0.3, 1, 7, 7.2)$, whose diagrams are those of the main text, and two corroborating sets, $(0.25, 1, 6, 6.45)$ and $(0.25, 1.4, 7, 9)$ (Sec. S5A). Other sets are quoted by their couplings. The critical doping $p^*$, where on the lowest row of the pairing-muted diagram $\Phi$ vanishes and $B$ condenses, labels $J_\perp$; it is not a coupling (Table S2).

TABLE S2. Coupling sets $(t_f, t_g, J_K, J_\perp)$ of this work, in units of $t_c$; the band is $(t_c, t_{c1}, t_{c2}) = (1, -0.3, 0.1)$ throughout. Above the line, the three sets whose phase diagrams are shown, computed in the restricted families of Sec. S4B for $\kappa_2$ from 0 in steps of 0.0005 over the range given, and with pairing muted. Below the line, two sets whose stored states with $B = 0$ enter the joins of the production set with the same $(t_f, t_g, J_K)$ (Sec. S4B). $p^*$: on the row $T = 0.005$ of the pairing-muted diagram, the midpoint between the last doping with $\Phi \neq 0$, $B = 0$ and the first FL with $\Phi = 0$, $B \neq 0$; in parentheses, the crossing of the lowest $\mathrm{FL}^*$ and FL states of the production table at $T = 0.005$, and the crossing of the uniform $\mathrm{FL}^*$ with the uniform metal with $\Phi = 0$ (dash: not computed; Sec. S5C).

| $(t_f, t_g, J_K, J_\perp)$ | $J_K/J_\perp$ | $p^*$ | $\kappa_2$ | use |
|---|---|---|---|---|
| $(0.3, 1, 7, 7.2)$ | 0.97 | 0.25 (0.205; 0.226) | 0–0.005 | main set, main text |
| $(0.25, 1, 6, 6.45)$ | 0.93 | 0.23 (0.213; —) | 0–0.006 | corroboration |
| $(0.25, 1.4, 7, 9)$ | 0.78 | 0.25 (0.235; 0.236) | 0–0.005 | corroboration |
| $(0.3, 1, 7, 7)$ | 1.00 | | | shared states with $B = 0$ |
| $(0.25, 1, 6, 6)$ | 1.00 | | | shared states with $B = 0$ |

*Which term favors what.* $J_K$ favors the Kondo–Higgs condensate $\Phi$, which binds the $f$ spinons to the electrons, as in the Kondo–Higgs description of heavy-fermion metals [12]; $J_\perp$ favors the bi-fundamental condensate $B$, which binds $f$ and $g$ into rung singlets and locks the fluxes of the two layers together. The hoppings $t_f$ and $t_g$ make each half-filled spinon layer prefer flux $\pi$ through every plaquette, by Lieb's theorem, proved for $U(1)$ hopping phases [13–15] and checked numerically for $SU(2)$ links; a decoupled layer gains $0.295\,t_\ell$ per site at $T = 0$ [Eq. (S67)]. A condensed $\Phi$, carrying both the $f$ gauge index and electric charge, locks the $f$ spinons to the electrons, which see no gauge flux, and so expels the $f$ flux: the Meissner effect of the Kondo–Higgs condensate. Section S3C shows how the two preferences are reconciled. Where $\Phi$ is condensed, a translation-invariant state can hold $f$ flux only through pairing, and an unpaired state only by breaking translation symmetry. If the unpaired state keeps time reversal, its flux comes in quanta of $\pi$; if it breaks time reversal, intermediate flux can enter, odd under time reversal like the flux of a loop current. In our calculations the quanta bind to hole puddles where $|\Phi|$ is weak (Sec. S3D), and the intermediate flux comes with circulating currents, as in the $\mathrm{FL}^* + 2$-DW(j).

## D. The gauge-invariant Hilbert space

*States.* In Hamiltonian form the model is a lattice gauge theory in the sense of Kogut and Susskind [16]. Its Hilbert space is the Fock space of $c$, $f$ and $g$, 64 states per site, times the space $L^2(SU(2))$ of wave functions of each link of each layer, on which $U^\ell_{ij}$ acts by multiplication. The Higgs fields are not degrees of freedom of this space: they enter without time derivatives, as the auxiliary (Hubbard–Stratonovich) fields of the Kondo and rung exchanges, $J_K \boldsymbol{S}_{Fi} \cdot \boldsymbol{S}_{Ci}$ and $J_\perp \boldsymbol{S}_{Fi} \cdot \boldsymbol{S}_{Gi}$, which integrating them out restores (Sec. S2D).

*Electric fields and the Gauss law.* On each link, electric fields $\boldsymbol{E}^\ell_{ij}$ and $\tilde{\boldsymbol{E}}^\ell_{ij}$ generate the rotations at its first and at its second end,

$$e^{\mathrm{i}\boldsymbol{\theta}\cdot\boldsymbol{E}^\ell_{ij}}\, U^\ell_{ij}\, e^{-\mathrm{i}\boldsymbol{\theta}\cdot\boldsymbol{E}^\ell_{ij}} = e^{-\mathrm{i}\boldsymbol{\theta}\cdot\boldsymbol{\tau}/2}\, U^\ell_{ij}, \qquad e^{\mathrm{i}\boldsymbol{\theta}\cdot\tilde{\boldsymbol{E}}^\ell_{ij}}\, U^\ell_{ij}\, e^{-\mathrm{i}\boldsymbol{\theta}\cdot\tilde{\boldsymbol{E}}^\ell_{ij}} = U^\ell_{ij}\, e^{\mathrm{i}\boldsymbol{\theta}\cdot\boldsymbol{\tau}/2}. \tag{S15}$$

By the Peter–Weyl theorem $L^2(SU(2))$ is the sum of the representations $(l, l)$ of the two rotation groups, $l = 0, \frac{1}{2}, 1, \ldots$, on which $(\boldsymbol{E}^\ell_{ij})^2 = (\tilde{\boldsymbol{E}}^\ell_{ij})^2 = l(l+1)$. The generators of the gauge transformations at site $i$ are the spinon charge plus the electric fields of the four links that end there,

$$\mathcal{G}^a_{fi} = Q^a_{fi} + \sum_{\hat\mu = \hat x, \hat y} \left( E^{f,a}_{i,i+\hat\mu} + \tilde{E}^{f,a}_{i-\hat\mu,i} \right), \qquad \mathcal{G}^a_{gi} = Q^a_{gi} + \sum_{\hat\mu = \hat x, \hat y} \left( E^{g,a}_{i,i+\hat\mu} + \tilde{E}^{g,a}_{i-\hat\mu,i} \right). \tag{S16}$$

With $V_i = e^{-\mathrm{i}\boldsymbol{\theta}\cdot\boldsymbol{\tau}/2}$, $e^{\mathrm{i}\boldsymbol{\theta}\cdot\boldsymbol{\mathcal{G}}_{fi}}$ rotates everything at site $i$ that carries the $f$ index,

$$e^{\mathrm{i}\boldsymbol{\theta}\cdot\boldsymbol{\mathcal{G}}_{fi}} \left( F_i,\ U^f_{i,i+\hat\mu},\ U^f_{i-\hat\mu,i} \right) e^{-\mathrm{i}\boldsymbol{\theta}\cdot\boldsymbol{\mathcal{G}}_{fi}} = \left( V_i F_i,\ V_i U^f_{i,i+\hat\mu},\ U^f_{i-\hat\mu,i} V_i^\dagger \right), \tag{S17}$$

as in Table S1, and $\boldsymbol{\mathcal{G}}_{gi}$ likewise with $W_i$; the Hamiltonian commutes with them. The auxiliary fields $\Phi_i$ and $B_i$ carry no charge in $\boldsymbol{\mathcal{G}}$. The physical states obey the Gauss law,

$$\mathcal{G}^a_{\ell i}\, |\mathrm{phys}\rangle = 0 \qquad (\ell = f, g;\ a = 1, 2, 3;\ \text{every } i), \tag{S18}$$

which ties the gauge charge of the spinons on a site to the electric fields of the links that end there. By itself it does not fix one spinon per site: a site at which a single link in the representation $l = \frac{1}{2}$ ends holds zero or two spinons of that layer, whose gauge doublet combines with the electric field into a singlet.

*The electric term*

$$H_E = \sum_{\ell=f,g} g_E^\ell \sum_{\langle ij\rangle} \left(\boldsymbol{E}_{ij}^\ell\right)^2 \tag{S19}$$

gives the links their own dynamics, at the cost $g_E^\ell\, l(l+1)$ for a link in the representation $(l,l)$. Only for $g_E^\ell \to \infty$ is every link in its singlet $l=0$, the constant wave function, on which both electric fields vanish; the Gauss law then reduces to $Q_{\ell i}^a = 0$, one spinon and no spinon pair per site, and each site keeps $4\times 2\times 2 = 16$ states, an electron site and two spins $\frac{1}{2}$: the local Hilbert space of the ancilla model [1]. At finite $g_E^\ell$, empty and doubly occupied spinon sites, bound to electric flux, are physical states as well; at large $g_E^\ell$ the spinons hop only virtually, through links raised to $l=\frac{1}{2}$, and the model becomes the ancilla model with the exchange $J_\ell = 16t_\ell^2/(3g_E^\ell)$ within each layer (Sec. S2D). The saddle point of the main text imposes $Q_{\ell i}^a = 0$ only on average, site by site (Sec. S1E).

## E. Path integral and saddle point

With $\tau$ the imaginary time (not to be confused with the Pauli matrices $\tau^a$), the partition function is $\mathcal{Z} = \int \mathcal{D}[\bar{X},X]\,\mathcal{D}U^f\mathcal{D}U^g\,\mathcal{D}\Phi\,\mathcal{D}B\,\mathcal{D}\boldsymbol{\lambda}_f\mathcal{D}\boldsymbol{\lambda}_g\; e^{-\mathcal{S}}$, with the action

$$\begin{aligned}
\mathcal{S} = \int_0^{1/T} \mathrm{d}\tau \bigg\{ &\sum_i \sum_{X=C,F,G} \frac{1}{2}\,\mathrm{tr}\left[\bar{X}_i(\partial_\tau + \Lambda_{Xi})X_i\right] + H_c' + H_F + H_G \\
&+ \sum_i \left[\frac{\det\Phi_i}{J_K} + \frac{\det B_i}{J_\perp} + \frac{\mathrm{i}}{2}\,\mathrm{tr}\left(\bar{F}_i\Phi_i C_i\right) + \frac{\mathrm{i}}{2}\,\mathrm{tr}\left(\bar{G}_i B_i F_i\right)\right]\bigg\} + \mathcal{S}_E.
\end{aligned} \tag{S20}$$

Here $\bar{X}_i = \left(\begin{smallmatrix}\bar{x}_{i\uparrow} & x_{i\downarrow}\\ \bar{x}_{i\downarrow} & -x_{i\uparrow}\end{smallmatrix}\right)$ is $X_i^\dagger$ with every creation operator replaced by an independent Grassmann variable, as in $H_F$, $H_G$ and the hopping part $H_c'$ of $H_c$; $\frac{1}{2}\,\mathrm{tr}(\bar{X}_i\partial_\tau X_i) = \sum_\sigma \bar{x}_{i\sigma}\partial_\tau x_{i\sigma}$ up to a total derivative; $\Lambda_{Ci} = -\mu_c\tau^3$, $\Lambda_{Fi} = \boldsymbol{\lambda}_{fi}\cdot\boldsymbol{\tau}$ and $\Lambda_{Gi} = \boldsymbol{\lambda}_{gi}\cdot\boldsymbol{\tau}$. The measures (Grassmann; Haar for every link and time slice; $\prod_\mu \mathrm{d}a_\mu$ for $\Phi_i$ and $B_i$) are gauge invariant, since $SU(2)$ acting on a real quaternion rotates its components.

*Operators and auxiliary fields.* Equation (S20) is the full action of the model; with the probe, $\int \mathrm{d}\tau\, H_2$ is added. In the Hamiltonian form of Sec. S1D the fermions obey $\{x_{i\sigma}, x_{j\sigma'}^\dagger\} = \delta_{ij}\delta_{\sigma\sigma'}$ for $x = c, f, g$, every other anticommutator vanishing, and each link is a quantum rotor: the entries of $U_{ij}^\ell$ commute with one another, and Eq. (S15) gives

$$\left[E_{ij}^{\ell,a}, U_{ij}^\ell\right] = -\tfrac{1}{2}\tau^a U_{ij}^\ell, \qquad \left[\tilde{E}_{ij}^{\ell,a}, U_{ij}^\ell\right] = \tfrac{1}{2}U_{ij}^\ell\tau^a, \qquad \left[E_{ij}^{\ell,a}, E_{ij}^{\ell,b}\right] = \mathrm{i}\epsilon^{abc}E_{ij}^{\ell,c}, \tag{S21}$$

likewise for $\tilde{\boldsymbol{E}}_{ij}^\ell$, with $[E_{ij}^{\ell,a}, \tilde{E}_{ij}^{\ell,b}] = 0$ and the operators of different links commuting. The bosons $\Phi_i$ and $B_i$, like the multipliers, enter $\mathcal{S}$ without time derivatives. They have no conjugate momenta, hence no commutation relations of their own: they are c-number fields, which commute with every operator and are integrated over independently at every instant. In $H$ [Eq. (S9)], as in Eq. (1) of the main text, they are numbers, not operators. Integrating them out restores the Kondo and rung exchanges [Eq. (S43)]; the static saddle point instead fixes them, and a term in their time derivatives, which vanishes on static fields, would not change it.

*The multipliers are the temporal gauge fields.* Under a time-dependent gauge transformation $F_i \to V_i(\tau)F_i$ the time-derivative term produces $V_i^\dagger\partial_\tau V_i$, which is absorbed by $\Lambda_{Fi} \to V_i\Lambda_{Fi}V_i^\dagger - (\partial_\tau V_i)V_i^\dagger$, the transformation of the temporal component of an $SU(2)$ gauge field; likewise $\Lambda_{Gi}$ with $W_i$. Integrated along the imaginary axis, so that $\Lambda$ lies in the Lie algebra of $SU(2)$, $\boldsymbol{\lambda}_{\ell i}(\tau)$ projects on the gauge-invariant states (S18); without $\mathcal{S}_E$ it imposes $Q_{\ell i}^a = 0$ at every instant.

*The electric term* of the action is the kinetic term of the links,

$$\mathcal{S}_E = \sum_{\ell=f,g} \frac{1}{2g_E^\ell} \int_0^{1/T} \mathrm{d}\tau \sum_{\langle ij\rangle} \mathrm{tr}\left[(D_\tau U_{ij}^\ell)(D_\tau U_{ij}^\ell)^\dagger\right], \qquad D_\tau U_{ij}^\ell = \partial_\tau U_{ij}^\ell + \Lambda_{Li}U_{ij}^\ell - U_{ij}^\ell\Lambda_{Lj}, \tag{S22}$$

gauge invariant since $D_\tau U_{ij}^\ell$ is covariant. It describes a particle on $SU(2) \simeq S^3$: with $U = u_0 + \mathrm{i}\boldsymbol{u}\cdot\boldsymbol{\tau}$, $\mathrm{tr}(\dot{U}\dot{U}^\dagger) = 2|\dot{u}|^2$, the mass is $2/g_E^\ell$, and the Laplacian of the unit three-sphere has the eigenvalues $-4l(l+1)$, so the Hamiltonian of Eq. (S22) is $H_E$ of Eq. (S19), up to a constant. As $g_E^\ell \to \infty$ the term vanishes and the directions of the links decorrelate from one instant to the next, as do those of the Hubbard–Stratonovich bond fields of the exact rewriting (Sec. S2C).

*The saddle point.* The calculations keep the static saddle point of $\mathcal{Z}$: the links, $\Phi$, $B$ and the multipliers are independent of $\tau$; $\boldsymbol{\lambda}$ and $\mu_c$ are real; and the fermions are in the Gaussian (Hartree–Fock–Bogoliubov) state of the quadratic Hamiltonian (S9). The free energy per site is minimized over $(\Phi, B, U^f, U^g)$ and maximized over $(\mu_c, \boldsymbol{\lambda})$ [Eq. (S48)], which imposes the constraints on average, $\langle \mathrm{tr}(L_i^\dagger \tau^a L_i) \rangle = 0$ on every site and $n_c = 1 - p$; the links, of fixed modulus, are self-consistent in direction only (Sec. S2C). The saddle point drops $\mathcal{S}_E$: its links are classical, while its constraint is that of strong coupling, imposed on average. It becomes exact in large-$N$ generalizations at fixed $g_E$, in which it does not depend on $g_E$, but it is not controlled at the physical $N = 1$ (Sec. S2E).

## F. In what sense the model is minimal

For these fields and symmetries the Hamiltonian (S9) is the most local one at the lowest order in the Higgs fields. *(i) Fermion bilinears.* The six Hermitian on-site bilinears of a spinon species are its spin, a gauge singlet, and its gauge charge, a spin singlet; none but a constant is invariant under both groups. The spinons therefore enter only through gauge-covariant hopping, through couplings to other species mediated by a Higgs field, and through the multipliers. On a bond the only gauge-covariant spin-singlet bilinear without further fields is $\mathrm{tr}(F_i^\dagger U_{ij}^f F_j)$, with the Hermitian coefficient $\mathrm{i}t_f$, $t_f$ real (its sign is absorbed into $U^f \to -U^f$): minimal coupling. *(ii) Yukawa couplings.* By Eq. (S2), the Hermitian part of an on-site spin-singlet bilinear $\mathrm{tr}(F_i^\dagger A C_i)$ is $\frac{\mathrm{i}}{2}\,\mathrm{tr}(F_i^\dagger \Phi_i C_i)$ with a real quaternion $\Phi_i$, so the real-quaternion form of the Higgs fields is no restriction; gauge and charge invariance require $\Phi_i \to V_i \Phi_i e^{-\mathrm{i}\gamma\tau^3}$, which no c-number does: the coupling needs the Higgs field, linearly at lowest order; likewise for $G$ and $F$ with $B_i \to W_i B_i V_i^\dagger$. A direct coupling of $G$ to $C$ would need a field with both the $SU(2)_g$ index and electric charge, or the product $B_i \Phi_i$; it is not included. *(iii) Higgs potential.* Since $\Phi_i^\dagger \Phi_i = \det \Phi_i \, \mathbf{1}$, the only on-site invariant quadratic in $\Phi_i$ is $\det \Phi_i$, and likewise for $B_i$; with $1/J_K, 1/J_\perp > 0$ the Higgs fields condense only through the fermions. *(iv) Links* enter only through the spinon hopping.

*No bare bond terms of the Higgs fields.* The Higgs fields enter only through on-site masses and on-site Yukawa couplings. The lowest bond term that the symmetries allow is the gauge-covariant hopping of $\Phi$ along the $f$ links, the $\kappa_1$ term of Sec. S1G, with its analogue for $B$, $\mathrm{tr}(B_i^\dagger U_{ij}^g B_j U_{ij}^{f\dagger})$; both are set to zero. The fermions, integrated out at fixed bosonic fields, generate the rest: an effective potential of the Higgs fields, their gauge-covariant stiffness along the links, and the dependence of the energy on the gauge flux, that is, the preference of the half-filled layers for flux $\pi$, the expulsion of $f$ flux by $\Phi$, and the cost of twisting $\Phi$ between neighbors. These ingredients of the Lieb–Meissner mechanism are not put in by hand.

*Not included.* By the same criterion the model leaves out (a) the bare bond terms of the Higgs fields just named; (b) higher orders in the Higgs fields: on-site quartic terms such as $|\Phi_i|^4$, $|B_i|^4$ and $|\Phi_i|^2 |B_i|^2$, and bond terms quartic in $\Phi$, of which $\kappa_2$ is one; (c) a magnetic (plaquette) term $\propto \sum_\square \mathrm{tr}\, U^\ell(\square)$, which would give the links an energy of their own; (d) longer-range spinon hopping, Yukawa couplings on bonds, time derivatives of the Higgs fields, and interactions among the electrons, the long-range Coulomb repulsion included. Of these, only $\kappa_2$ enters the phase diagrams that we show.

*A phenomenological model.* As in a Ginzburg–Landau theory, the form of the model is fixed by its fields and symmetries, and its couplings are parameters, chosen to give cuprate-like phase diagrams, not derived at the values used. Two features of the construction make them large: the fixed link moduli replace the exchanges $J_f$ and $J_g$, and a one-channel decoupling of each exchange gives a condensate two thirds of its exact Gaussian exchange energy, which relabels $(J_K, J_\perp)$ by a common factor [Sec. S2C, Eq. (S51)]. The values of Table S2 should therefore not be compared directly with microscopic exchanges (Sec. S2E). Unlike a Ginzburg–Landau theory, the model keeps the fermions, so its order parameters, their stiffness and their coupling to the gauge flux are computed rather than postulated.

## G. The $\kappa_2$ term

*Definition and symmetries.* On every nearest-neighbor bond, $M_{ij} = \Phi_i^\dagger U_{ij}^f \Phi_j$ (with $M_{ji} = M_{ij}^\dagger$) is the gauge-invariant hopping bilinear of the Kondo–Higgs field along the $f$ link. The $\kappa_2$ term is

$$H_2 = \kappa_2 \sum_{\langle ij \rangle} \left| (M_{ij})_{12} \right|^2, \qquad \left| (M_{ij})_{12} \right|^2 = m_1^2 + m_2^2 = \frac{1}{4} \sum_{a=1,2} \left| \mathrm{tr}(M_{ij} \tau^a) \right|^2 = \frac{1}{8} \, \mathrm{tr} \left( [M_{ij}, \tau^3]^\dagger \, [M_{ij}, \tau^3] \right), \tag{S23}$$

added to Eq. (S9) for the phase diagrams with $\kappa_2 > 0$, with $\kappa_2$ in units of $t_c^{-3}$ and $M_{ij} = m_0 + \mathrm{i}\boldsymbol{m} \cdot \boldsymbol{\tau}$, itself a real quaternion. In trace form, $H_2$ is the square of the part of $M_{ij}$ that does not commute with the charge generator $\tau^3$, which acts on the right of $\Phi$. $H_2$ is local and gauge invariant, and it conserves charge: like any $Z \to e^{\mathrm{i}\gamma\tau^3} Z e^{-\mathrm{i}\gamma\tau^3}$, $M_{ij}$

has a neutral diagonal, like an electron hopping $\langle c^\dagger c\rangle$, and an off-diagonal entry of charge 2, $(M_{ij})_{12} \to e^{2\mathrm{i}\gamma}(M_{ij})_{12}$, like a pair $\langle cc\rangle$. It is invariant under time reversal ($M_{ij} \to -M_{ij}^*$), the lattice operations ($|(M_{ij})_{12}|$ is blind to $\epsilon_{ij}$ and to the orientation of the bond) and spin rotations, and blind to $g$ and $B$. A classical function of the fields, it leaves the multipliers unchanged at fixed fields, where the free energy is exactly linear in $\kappa_2$.

*Meaning.* In Nambu form $H_\Phi$ turns an electron into an $f$ spinon with the block $\frac{\mathrm{i}}{2}\Phi_j$ and back with $-\frac{\mathrm{i}}{2}\Phi_i^\dagger$. Along the path $c_j \to f_j \to f_i \to c_i$ the three blocks compose to

$$\Big(-\frac{\mathrm{i}}{2}\Phi_i^\dagger\Big)\big(\mathrm{i}t_f U_{ij}^f\big)\Big(\frac{\mathrm{i}}{2}\Phi_j\Big) = \frac{\mathrm{i}t_f}{4}\, M_{ij}, \tag{S24}$$

a block of the form $\mathrm{i}q$. By Eq. (S3) its diagonal entry is the spin-singlet electron hopping that the $f$ layer mediates, of charge 0, and its off-diagonal entry the spin-singlet bond pair field that the $f$ layer hands to the electrons, of charge 2, with no triplet part. $\kappa_2$ is therefore a price on the pairing carried by $\Phi$, the analogue of the bond pair term of the Higgs potential of Ref. [5], not of its density term.

*An identity, and the pairing angle.* For a real quaternion the two entries of a row satisfy $|(M_{ij})_{11}|^2 + |(M_{ij})_{12}|^2 = \det M_{ij} = \det \Phi_i^\dagger \det U_{ij}^f \det \Phi_j$. Hence

$$\big|(M_{ij})_{11}\big|^2 + \big|(M_{ij})_{12}\big|^2 = |\Phi_i|^2|\Phi_j|^2, \qquad H_2 = \kappa_2 \sum_{\langle ij\rangle} |\Phi_i|^2|\Phi_j|^2 \sin^2\beta_{ij} = \kappa_2 \sum_{\langle ij\rangle} \Big(|\Phi_i|^2|\Phi_j|^2 - \big|(M_{ij})_{11}\big|^2\Big), \tag{S25}$$

where $\sin\beta_{ij} = |(P_i^\dagger U_{ij}^f P_j)_{12}|$, $0 \le \beta_{ij} \le \pi/2$, measures how far the $f$ link, read in the frames of $\Phi$ at its two ends, is turned from hopping into pairing [Eq. (S63)]. A state pays in proportion to $|\Phi|^4 \sin^2\beta$, so among states with similar $|\Phi|$ those whose links are turned furthest into pairing pay most. The pairing angles of the competing states, their costs per unit $\kappa_2$ and the states relaxed at $\kappa_2 > 0$ are given in Sec. S5E.

*It vanishes on every normal state.* A normal state does not break $U(1)_{\mathrm{em}}$, so every gauge-invariant quantity of nonzero charge vanishes in it, the electron pair amplitudes among them; $(M_{ij})_{12}$ is gauge invariant and of charge 2, so $H_2 = 0$. In terms of the fields: where $\Phi_i \neq 0$, invariance up to a gauge transformation under every $e^{\mathrm{i}\gamma}$ requires $V_i \Phi_i e^{-\mathrm{i}\gamma\tau^3} = \Phi_i$, that is, $V_i = P_i e^{\mathrm{i}\gamma\tau^3} P_i^\dagger$; then $V_i U_{ij}^f V_j^\dagger = U_{ij}^f$ says that $P_i^\dagger U_{ij}^f P_j$ commutes with $\tau^3$: the links read in the frames of $\Phi$ are diagonal and $\beta_{ij} = 0$. Where $\Phi_i = 0$, $M_{ij} = 0$ on the adjacent bonds. Conversely, $H_2 > 0$ on every bond with $\Phi \neq 0$ at both ends whose frame link has a pairing part. So $\kappa_2$ changes no normal state, and no pairing-muted phase diagram.

*A stiffness of the charge axis.* Where $\Phi_i \neq 0$, the charge axis $\hat{\boldsymbol{m}}_i$ of Eq. (S58), $\hat{\boldsymbol{m}}_i \cdot \boldsymbol{\tau} = P_i \tau^3 P_i^\dagger$ with $P_i = \Phi_i/|\Phi_i|$, is the axis of the gauge rotation that acts on $\Phi_i$ as a charge rotation: $\Phi_i e^{-\mathrm{i}\gamma\tau^3} = e^{-\mathrm{i}\gamma\,\hat{\boldsymbol{m}}_i\cdot\boldsymbol{\tau}}\,\Phi_i$. Let $R_{ij} \in SO(3)$, $R_{ij}^{ab} = \frac{1}{2}\operatorname{tr}(\tau^a U_{ij}^f \tau^b U_{ij}^{f\dagger})$, be the rotation by which the link carries vectors of the $f$ gauge space from site $j$ to site $i$. Every $W \in SU(2)$ satisfies $|W_{12}|^2 = \frac{1}{2}\big[1 - \frac{1}{2}\operatorname{tr}(\tau^3 W \tau^3 W^\dagger)\big]$, and for $W = P_i^\dagger U_{ij}^f P_j$, whose entry $|W_{12}| = \sin\beta_{ij}$ defines the pairing angle [Eq. (S25)], the half trace $\frac{1}{2}\operatorname{tr}(\tau^3 W \tau^3 W^\dagger)$ equals $\frac{1}{2}\operatorname{tr}\big[(\hat{\boldsymbol{m}}_i \cdot \boldsymbol{\tau})\, U_{ij}^f (\hat{\boldsymbol{m}}_j \cdot \boldsymbol{\tau})\, U_{ij}^{f\dagger}\big] = \hat{\boldsymbol{m}}_i \cdot R_{ij}\hat{\boldsymbol{m}}_j$. Hence

$$\cos 2\beta_{ij} = \hat{\boldsymbol{m}}_i \cdot R_{ij}\hat{\boldsymbol{m}}_j, \qquad H_2 = \frac{\kappa_2}{2} \sum_{\langle ij\rangle} |\Phi_i|^2|\Phi_j|^2 \big(1 - \hat{\boldsymbol{m}}_i \cdot R_{ij}\hat{\boldsymbol{m}}_j\big). \tag{S26}$$

$H_2$ is an aligning coupling of the charge axes along the $f$ links: it vanishes where the axes of neighboring sites agree after transport, as on every bond of a normal state (preceding paragraph), and it is largest where they are opposite, $\beta_{ij} = \pi/2$. Unlike the hopping $H_1$ below, it does not see the phase of $(M_{ij})_{11}$, which carries the flux of a normal state.

*It is not a density repulsion.* The second form of Eq. (S25) reads $H_2$ as a nearest-neighbor repulsion of the Kondo amplitudes $|\Phi_i|^2$, minus its charge-0 part, which cancels it exactly on every normal state. In the computed crystals $|\Phi_i|^2$ follows the local electron density (Sec. S5D), so the first part resembles a density–density repulsion $V \sum_{\langle ij\rangle} n_i n_j$; but such a repulsion cannot vanish on a normal state with a modulated density, and it does not single out pairing.

*A probe, not part of the theory.* The analogous bond pair term of the Higgs potentials of Refs. [5, 17], the squared charge-2 bilinear of the Higgs field on a bond, is a term allowed by symmetry with a chosen coefficient, positive in Ref. [17] and in most of the phase diagrams of Ref. [5], which also shows a negative value. We use $H_2$ likewise, as a probe of how close the paired states lie to the unpaired ones, not as part of the theory. Because it vanishes on every unpaired state and, at fixed fields, adds $\kappa_2 \mathcal{Q}_2$ to a paired state [Eq. (S76)], the value of $\kappa_2$ at which an unpaired state overtakes a paired one measures the paired state's lead against its cost per unit $\kappa_2$: at fixed fields it is the lead divided by $\mathcal{Q}_2$, and the relaxation of the paired state, which lowers $\mathcal{Q}_2$ as $\kappa_2$ grows, only raises it. For the $d$-SC at $(T, p) = (0.005, 1/8)$ in the main set, whose secant slope over the first rung is 6.1 (Sec. S5E), the fixed-field value is at most $8.44 \times 10^{-3}/6.1 \approx 0.0014$, and the brick overtakes it at $\kappa_2 = 0.00388$; the $d$-SC overtakes the 2-PDW$^*$ at $\kappa_2 \approx 0.0004$.

*Its form, and $\kappa_1$ for contrast.* The form of $H_2$ is natural: the bond terms of a local expansion in $\Phi$ are built from $M_{ij}$; those quadratic in $M_{ij}$ that conserve charge and are even under time reversal, $(m_0, m_1, m_2, m_3) \to (-m_0, m_1, -m_2, m_3)$, combine $m_0^2$, $m_3^2$ and $m_1^2 + m_2^2$, and $H_2$ is, up to normalization, the only one that vanishes on every normal state. The lowest bond term is instead the gauge-covariant hopping of $\Phi$, $H_1 = -\kappa_1 \sum_{\langle ij \rangle} \mathrm{tr}(\tau^3\, \mathrm{i} M_{ij}) = -\kappa_1 \sum_{\langle ij \rangle} (\phi_i^\dagger\, \mathrm{i} U_{ij}^f \phi_j + \mathrm{h.c.})$, with $\phi_i = (\Phi_{1i}, \Phi_{2i})^T$ and $\kappa_1$ in units of $t_c^{-1}$; adding $4\kappa_1 \sum_i |\Phi_i|^2$, a shift of $1/J_K$, makes it the gradient energy $\kappa_1 \sum_{\langle ij \rangle} |\phi_i - \mathrm{i} U_{ij}^f \phi_j|^2$, and $(C_i, \Phi_i) \to (-1)^{x_i + y_i} (C_i, \Phi_i)$ maps $(t_c, \kappa_1)$ to $(-t_c, -\kappa_1)$, so only the sign of $\kappa_1$ relative to $t_c$ matters. Unlike $H_2$, $H_1$ has charge 0, does not vanish on normal states and prices every gradient of $\Phi$, including the twists that carry the flux of a normal state [Eq. (S65)]: a Meissner-like stiffness. It is off in all phase diagrams that we show.

## H. Higgs patterns and phases

*Sectors.* The phases are sorted first by which Higgs fields condense: $\Phi$ alone, both, $B$ alone, or neither. We call these the $\Phi$, $\Phi B$, $B$ and uncondensed sectors; a state whose condensate vanishes on part of the cell is called mixed. Since a local gauge symmetry cannot break spontaneously [18], “condensation” refers to the saddle point in a fixed gauge; every statement below is gauge invariant. Table S3 lists the phases; the thresholds by which the states are classified are given in Sec. S4D.

*$\Phi$ condensed.* Where $\Phi_i \neq 0$, $V_i \Phi_i = \Phi_i$ forces $V_i = \mathbf{1}$. Combined with charge, $\Phi_i$ is invariant under $e^{\mathrm{i}\gamma} \in U(1)_{\mathrm{em}}$ together with $V_i = e^{\mathrm{i}\gamma \hat{\boldsymbol{m}}_i \cdot \boldsymbol{\tau}}$, where $\hat{\boldsymbol{m}}_i \cdot \boldsymbol{\tau} = P_i \tau^3 P_i^\dagger$ is the axis in $f$ gauge space along which electric charge acts; so $SU(2)_f \times U(1)_{\mathrm{em}} \to U(1)'_{\mathrm{em}}$. The composite $P_i^\dagger F_i$ is gauge invariant and transforms like $C_i$: the $f$ spinons bound to the condensate carry the quantum numbers of the electron. In the unitary gauge, $\Phi_i = |\Phi_i| \mathbf{1}$, the unbroken charge acts on $F$ as $e^{\mathrm{i}\gamma\tau^3}$, and in a normal state, which keeps it, the $f$ links commute with $\tau^3$ (Sec. S3B).

*$B$ condensed.* $W_i B_i V_i^\dagger = B_i$ ties the two gauge groups together, $W_i = B_i V_i B_i^{-1}$. With $\Phi = 0$ this leaves the diagonal $SU(2)$ that rotates $f$ and $g$ together, and the electrons decouple from the spinons; with $\Phi \neq 0$ as well, no part of the gauge group survives, and the $g$ spinons are charged too. In a normal state with both condensates every $f$ and $g$ link then commutes with $\tau^3$ in the unitary gauge $\Phi_i \propto B_i \propto \mathbf{1}$, so a translation-invariant one would have zero flux in both layers (Sec. S3C): the unpaired states with both condensates that we find are all modulated, FL + $n$-DW.

*Where the asterisk comes from.* An asterisk marks a residual deconfined gauge sector, and nothing else. With $\Phi \neq 0$ and $B = 0$ the $SU(2)_g$ of the $g$ layer is untouched: the $g$ spinons form a decoupled spin liquid at flux $\pi$, with Dirac nodes [5, 19], coupled to an $SU(2)$ gauge field that is deconfined at the saddle point. These are the starred phases: $\mathrm{FL}^*$ [12, 20, 21] when the electrons are unpaired, $\mathrm{SC}^*$ and $\text{2-PDW}^*$ when they pair. With both condensates no gauge group survives; Higgs phases with fundamental Higgs fields and no residual gauge group are continuously connected to confined phases [22, 23], so FL + $n$-DW and the $d$-SC carry no asterisk. With $B$ alone, the diagonal $SU(2)$ acts only on spinons that $B$ gaps. In our FL the rung faces [Eq. (S60)] have eigenphase $\pi$, so the layers hop with opposite signs in the frame of $B$, and the hybridized bands $\frac{1}{2}(t_f - t_g) d_{\boldsymbol{k}} \pm \frac{1}{2}[(t_f + t_g)^2 d_{\boldsymbol{k}}^2 + |B|^2]^{1/2}$, with $d_{\boldsymbol{k}} = 2(\cos^2 k_x + \cos^2 k_y)^{1/2}$, have the product $-t_f t_g d_{\boldsymbol{k}}^2 - |B|^2/4 < 0$: they are gapped for every $|B| > 0$. This sector is therefore expected to confine, and FL carries no asterisk. Beyond the saddle point the $SU(2)_g$ of the starred phases is expected to confine as well, into Néel order at small $p$ (Sec. S1B): asterisks are saddle-point statements.

*The $d$-SC: full Higgsing with a condensate of charge 2.* With both $\Phi$ and $B$ condensed no gauge group survives, and the only continuous symmetry left for a further condensate to break is $U(1)'_{\mathrm{em}}$. In the $d$-SC it is broken by gauge-invariant fields of charge 2, the electron pair amplitude $\Delta_{ij}$ and the $f$-mediated pair field $(M_{ij})_{12}$, uniform and with $d$-wave symmetry, the sign change between $x$ and $y$ bonds being the electromagnetic phase $\gamma = \pi/2$ that accompanies $C_4$: a conventional superconductor, without a residual gauge sector. Its $f$ flux is uniform and intermediate, frustrated between zero, which $\Phi$ prefers, and $\pi$, which the $f$ layer itself and, through the rung faces, the $g$ layer prefer; a uniform state with $\Phi \neq 0$ can hold such flux only through pairing (Sec. S3C), and at a given pairing angle $\beta$ the $d$-wave form holds the most, $\alpha_\square^f = 4\beta$ [Eq. (S69)]. Pairing is thus an energetic outcome, not a consequence of the Higgs pattern: unpaired states with both condensates exist, but a uniform one would carry no flux in either layer.

*Names.* A name gives the phase of its Higgs sector, paired or not, and appends its density waves with their periods: $\text{2-PDW}^*$, $\mathrm{FL}^*$ + 8-DW, $d$-SC + 2-PDW. The period is that of the neutral fields, so the pair momenta of a $\text{2-PDW}^*$ can be longer. A uniform paired state of the $\Phi$ sector is $\mathrm{SC}^*$, whatever its form factor; one of the $\Phi B$ sector is the $d$-SC if the $d$-wave part of its uniform pairing dominates, and SC otherwise. An unpaired modulated state with both condensates is FL + $n$-DW. Crystals are also named by the pattern of their density: the brick, the square 4-DW and stripes; 2-DW(j) is a period-2 wave of bond currents (j) at uniform density.

TABLE S3. The phases at the saddle point. Unbroken gauge group: the part of $SU(2)_f \times SU(2)_g$ left unbroken; where $\Phi \neq 0$, electric charge survives only as $U(1)'_{\rm em}$, combined with an $f$ rotation about the charge axis, and electron pairing breaks it. An asterisk marks a residual deconfined gauge sector and nothing else. Fluxes: the angles $\alpha_\square \in [0, \pi]$ of the eigenvalues $e^{\pm \mathrm{i}\alpha_\square}$ of the holonomies of the $f$ and $g$ plaquettes [Eq. (S55)] and of the rung faces, which exist where $B \neq 0$ [Eq. (S60)]; $s_\square$ is the part of the $f$ holonomy along the charge axis, odd under time reversal $\mathcal{T}$, and $\beta$ the pairing angle of Eq. (S25). Flux lattice: type 1 if a Wilson loop breaks a translation; type 2 if the holonomy read in the frame of $\Phi$ breaks a translation that every Wilson loop and every rung face keeps, or if its part $s_\square$ breaks any (Sec. S3A). Dash: not defined; n.t.: not tabulated. Other combinations are named by the same rules, for instance SC (both condensates, uniform pairing dominated by an extended-$s$ part) and the paired crystals. The uncondensed state U, never the lowest state, is listed for completeness.

| phase | condensates | unbroken gauge group | electron pairing | $f$ flux | $g$ flux | rung faces | flux lattice |
|---|---|---|---|---|---|---|---|
| FL | $B$ | $SU(2)_{\rm diag}$, acts on gapped spinons only | none | $\pi$ (Lieb) | $\pi$ | $\pi$ | none |
| FL + $n$-DW | $\Phi$, $B$ | none | none | nonzero only through the density wave | likewise | n.t. | n.t. |
| $\mathrm{FL}^*$ | $\Phi$ | $SU(2)_g$ (asterisk) | none | 0 (Meissner) | $\pi$ | — | none |
| $\mathrm{FL}^*$ with bond currents | $\Phi$ | $SU(2)_g$ (asterisk) | none | 0; uniform bond currents break $\mathcal{T}$, inversion and $C_4$ | $\pi$ | — | none |
| $\mathrm{FL}^*$ + brick, $\mathrm{FL}^*$ + 4-DW, $\mathrm{FL}^*$ + 8-DW | $\Phi$ | $SU(2)_g$ (asterisk) | none | $\pi$ on the plaquettes around each hole puddle (four around a $2 \times 2$ puddle), 0 elsewhere; intermediate, on the rims, where currents break $\mathcal{T}$ | $\pi$ | — | type 1; with currents, types 1 and 2 |
| $\mathrm{FL}^*$ + 2-DW(j) | $\Phi$ | $SU(2)_g$ (asterisk) | none | uniform and intermediate; $s_\square$ and bond currents alternate with period 2, breaking $\mathcal{T}$ and $C_4$ | $\pi$ | — | type 2 |
| $d$-SC | $\Phi$, $B$ | none | uniform, $d$-wave | uniform, carried by pairing: $4\beta$ with $s_\square = 0$ on $1 \times 1$ cells; on the $2 \times 2$ cells with bond currents (Sec. S5F), $s_\square$ alternates along one axis | just below $\pi$ | below $\pi$ | none; type 2 on those $2 \times 2$ cells |
| $\mathrm{SC}^*$ | $\Phi$ | $SU(2)_g$ (asterisk) | uniform, any form factor | uniform, carried by pairing | $\pi$ | — | none |
| 2-$\mathrm{PDW}^*$ | $\Phi$ | $SU(2)_g$ (asterisk) | at momentum $(\pi, 0)$ on $x$ bonds, $(0, \pi)$ on $y$ bonds | uniform, carried by pairing; $\mathcal{T}$ broken | $\pi$ | — | type 2 |
| $d$-SC + 2-PDW | $\Phi$, $B$ | none | uniform $d$-wave plus a period-2 part at $(\pi, 0)$ on $x$ bonds or $(0, \pi)$ on $y$ bonds; $\mathcal{T}$ and $C_4$ broken | carried by pairing; $s_\square$ alternates along one axis | just below $\pi$ | n.t. | type 2 where $\lvert s_\square \rvert$ exceeds the threshold (up to 0.22) |
| U | none | $SU(2)_f \times SU(2)_g$ | none | $\pi$ | $\pi$ | — | none; never the lowest state |

# S2. RELATION TO THE ANCILLA MODEL AND THE HUBBARD MODEL

The calculations of the main text are static saddle-point calculations of the $SU(2)_f \times SU(2)_g$ gauge–Higgs model of Sec. S1. This section explains how that model is related to the ancilla model of the cuprates [1–6] and, through it, to the one-band Hubbard model. Each relation is derived, and for each we state what it does and does not control. Section S2A gives a roadmap, Sec. S2B relates the Hubbard and ancilla models in both directions, Secs. S2C and S2D relate the ancilla and gauge–Higgs models in both directions, and Sec. S2E discusses large-$N$ generalizations and what they control.

TABLE S4. The four arrows of Eq. (S27), which Fig. 1(b) of the main text draws. “Exact” means exact as a statement about operators or partition functions in the limit given, not at the couplings of the main text.

| arrow | operation | exact when |
| --- | --- | --- |
| ancilla → Hubbard ($J_\perp \to \infty$ at fixed $J_K^2/J_\perp$) | project the ancillas onto rung singlets; canonical transformation in $1/J_\perp$ (Sec. S2B) | $J_\perp \to \infty$ if the electrons carry $U$ [1]; for free electrons, $J_\perp \to \infty$ at fixed $J_K^2/J_\perp$, inferred from the $1/J_\perp$ expansion and verified through third order |
| Hubbard → ancilla (paramagnon Hubbard–Stratonovich) | decouple $U$ in the spin channel; give the paramagnon a rotor dynamics; represent its two lowest multiplets by two spins $\frac{1}{2}$ (Sec. S2B) | the decoupling is an identity; the rest reproduces the Hubbard model to second order in the paramagnon coupling |
| ancilla → gauge–Higgs (spinons and bond Hubbard–Stratonovich) | spinons; decouple every exchange in its spin-singlet channel; fix the modulus of the bond fields; static saddle point (Sec. S2C) | the rewriting is exact; the fixed modulus and the static saddle point are not |
| gauge–Higgs → ancilla (strong coupling) | integrate out $\Phi$ and $B$; expand in $1/g_E$ (Sec. S2D) | $g_E^\ell \to \infty$ at fixed $t_\ell^2/g_E^\ell$ |

## A. Overview

The relations form the chain drawn in Fig. 1(b) of the main text,

$$\text{Hubbard model} \;\rightleftarrows\; \text{ancilla model} \;\rightleftarrows\; SU(2)_f \times SU(2)_g \text{ gauge–Higgs model.} \tag{S27}$$

Table S4 lists its four arrows, the operation that each performs and the limit in which it is exact. None of these limits is the regime of the main text, and at the couplings used there no small parameter controls any of the arrows. Large-$N$ generalizations, in which every field couples to $N$ copies of the fermions while the electric coupling $g_E$ is held fixed, make the static saddle point exact, but they leave the other steps uncontrolled (Sec. S2E). The relations therefore fix the meaning of the fields and motivate the form of the couplings, not their values. As in a Ginzburg–Landau theory, we treat the couplings as phenomenological parameters, and we add, as a probe, the $\kappa_2$ term, which none of the relations produces (Sec. S1G).

*The three models.* All three contain the electrons with their band and chemical potential, $H_c$ of Eq. (S10). The Hubbard model adds an on-site repulsion,

$$H_U = H_c + U \sum_i n_{ci\uparrow} n_{ci\downarrow}, \tag{S28}$$

with $n_{ci\sigma} = c_{i\sigma}^\dagger c_{i\sigma}$ and $n_{ci} = n_{ci\uparrow} + n_{ci\downarrow}$. The ancilla model [1] adds instead two spins $\frac{1}{2}$ per site, in two layers that we name $F$ and $G$ after the spinons that will represent them:

$$H_{\text{anc}} = H_c + J_f \sum_{\langle ij \rangle} \boldsymbol{S}_{Fi} \cdot \boldsymbol{S}_{Fj} + J_g \sum_{\langle ij \rangle} \boldsymbol{S}_{Gi} \cdot \boldsymbol{S}_{Gj} + J_K \sum_i \boldsymbol{S}_{Fi} \cdot \boldsymbol{S}_{Ci} + J_\perp \sum_i \boldsymbol{S}_{Fi} \cdot \boldsymbol{S}_{Gi}, \tag{S29}$$

with the electron spin $\boldsymbol{S}_{Ci} = \frac{1}{4} \operatorname{tr}(C_i^\dagger C_i \boldsymbol{\sigma}^T) = \frac{1}{2} \sum_{\sigma\sigma'} c_{i\sigma}^\dagger \boldsymbol{\sigma}_{\sigma\sigma'} c_{i\sigma'}$, nearest-neighbor pairs $\langle ij \rangle$ counted once, and all exchanges antiferromagnetic. In this paper the electrons are free; in Ref. [1] they carry the Hubbard repulsion, $H_c \to H_U$. The gauge–Higgs model is the Hamiltonian $H$ of Eq. (S9) with the electric term $H_E$ of Eq. (S19); the main text computes its static saddle point (Sec. S1E), without and with the $\kappa_2$ term of Sec. S1G.

*Which term favors what.* In the ancilla model $J_K$ binds the spin of each electron to the spin of the $F$ layer, $J_\perp$ binds the two layers into rung singlets, and $J_f$, $J_g$ correlate the spins within each layer. In the gauge–Higgs model the first two tendencies are carried by the condensates $\Phi$ and $B$, and the hoppings $t_\ell$ take the place of $J_\ell$ (Sec. S1C); the electric coupling $g_E$ sets how strictly the Gauss law binds one spinon to each site (Sec. S1D).

## B. The Hubbard model and the ancilla model

*The ancilla construction.* Zhang and Sachdev [1] add to every site of the Hubbard model two spins $\frac{1}{2}$ (“ancilla qubits”), couple the first to the electron spin and the two to each other, and leave the exchanges within each layer

unspecified: $H_U + J_K \sum_i \boldsymbol{S}_{Fi} \cdot \boldsymbol{S}_{Ci} + J_\perp \sum_i \boldsymbol{S}_{Fi} \cdot \boldsymbol{S}_{Gi} + H(\boldsymbol{S}_F) + H(\boldsymbol{S}_G)$. They develop the theory with the ancillas active, at finite $J_\perp$, and take $J_\perp \to \infty$ at the end, which returns the Hubbard model. The reason is elementary. The rung term $J_\perp \boldsymbol{S}_{Fi} \cdot \boldsymbol{S}_{Gi}$ has a singlet $|s_i\rangle$ at $-\frac{3}{4}J_\perp$ and a triplet at $+\frac{1}{4}J_\perp$; let $\pi_i^s$ and $\pi_i^t$ project on them. Its ground manifold, the product of rung singlets $\Pi_s = \prod_i \pi_i^s$ times the electron Fock space, has the dimension of the Hubbard model and a gap $J_\perp$. A rung singlet has total spin zero, so by the Wigner–Eckart theorem a vector operator of the rung has no matrix element within it,

$$\pi_i^s \, \boldsymbol{S}_{Fi} \, \pi_i^s = \pi_i^s \, \boldsymbol{S}_{Gi} \, \pi_i^s = 0, \tag{S30}$$

and every term of Eq. (S29) that contains an ancilla spin, except the rung term, vanishes in first order: $\Pi_s H_{\rm anc} \Pi_s = \Pi_s H_c \Pi_s + \text{const}$. At $J_\perp = \infty$ with the other couplings fixed, the ancillas freeze into rung singlets and decouple. The electrons are then governed by $H_c$ alone: the Hubbard model if $H_c$ contains $U$ [1], a free band if, as in this paper, it does not.

*Free electrons: the Hubbard repulsion is generated.* With free electrons the leading corrections in $1/J_\perp$ are a Hubbard repulsion and an exchange [3],

$$H_{\rm eff} = H_c + U_{\rm eff} \sum_i n_{ci\uparrow} n_{ci\downarrow} - \frac{U_{\rm eff}}{2} \sum_i n_{ci} + J_{\rm eff} \sum_{\langle ij \rangle} \boldsymbol{S}_{Ci} \cdot \boldsymbol{S}_{Cj} + \text{const}, \tag{S31}$$

$$U_{\rm eff} = \frac{3J_K^2}{8J_\perp} + \frac{3J_K^3}{16J_\perp^2} + \mathcal{O}\Big(\frac{J_K^4}{J_\perp^3}\Big), \qquad J_{\rm eff} = \frac{J_K^2 \, (J_f + J_g)}{4J_\perp^2} + \mathcal{O}\big(J_\perp^{-3}\big). \tag{S32}$$

The leading term follows in two lines. Write $\boldsymbol{S}_{Fi} = \frac{1}{2}(\boldsymbol{S}_{Fi} + \boldsymbol{S}_{Gi}) + \frac{1}{2}\boldsymbol{D}_i$ with $\boldsymbol{D}_i = \boldsymbol{S}_{Fi} - \boldsymbol{S}_{Gi}$. The sum annihilates a rung singlet, and the difference, odd under the exchange of the layers, takes it to the triplet. So the Kondo term $V_i = J_K \boldsymbol{S}_{Fi} \cdot \boldsymbol{S}_{Ci}$ acts on the ground manifold as $\frac{1}{2} J_K \boldsymbol{D}_i \cdot \boldsymbol{S}_{Ci}$, every intermediate state has one rung triplet at energy $J_\perp$, and with $\langle s | S_F^a S_F^b | s \rangle = \frac{1}{4} \delta^{ab}$,

$$-\frac{1}{J_\perp} \Pi_s V_i^2 \Pi_s = -\frac{J_K^2}{4J_\perp} \, \boldsymbol{S}_{Ci}^{\,2} \, \Pi_s = -\frac{3J_K^2}{16J_\perp} \big(n_{ci} - 2n_{ci\uparrow} n_{ci\downarrow}\big) \Pi_s. \tag{S33}$$

A singly occupied site is lowered by $3J_K^2/16J_\perp$ relative to an empty or a doubly occupied one, which is the repulsion $U_{\rm eff} = 3J_K^2/8J_\perp$. On a single site the problem is that of three spins: a site with $n = 0$ or $2$ electrons has the ground energy $\varepsilon_0 = \varepsilon_2 = -\frac{3}{4}J_\perp$, and one with $n = 1$ the energy $\varepsilon_1 = -\frac{1}{4}(J_\perp + J_K) - \frac{1}{2}(J_\perp^2 - J_\perp J_K + J_K^2)^{1/2}$. The exact single-site repulsion is therefore

$$U_{\rm at} \equiv \varepsilon_0 + \varepsilon_2 - 2\varepsilon_1 = \tfrac{1}{2}\big(J_K - 2J_\perp\big) + \big(J_K^2 - J_K J_\perp + J_\perp^2\big)^{1/2}, \tag{S34}$$

and its expansion in $J_K/J_\perp$ gives the two terms of $U_{\rm eff}$ in Eq. (S32). At third order, the Kondo terms of two neighboring sites and one intralayer exchange between them couple the two electron spins through virtual rung triplets, in all time orderings; $J_f$ and $J_g$ contribute with the same amplitude, because $\boldsymbol{S}_G |s\rangle = -\boldsymbol{S}_F |s\rangle$. This is $J_{\rm eff}$.

*A limit in which the ancilla model becomes the Hubbard model.* Let $J_\perp \to \infty$ and $J_K \to \infty$ with $J_K^2/J_\perp$ fixed, all other couplings fixed. Every term of the expansion in $1/J_\perp$ beyond Eq. (S33) carries at least one extra factor $J_K/J_\perp \propto J_\perp^{-1/2}$, $t_{\boldsymbol{r}}/J_\perp$ or $J_\ell/J_\perp$, and vanishes, while $U_{\rm eff} = 3J_K^2/8J_\perp$ stays finite. We therefore expect the ancilla model with free electrons to become the Hubbard model with $U = 3J_K^2/8J_\perp$ in this limit. We have verified this only through third order, Eqs. (S32) and (S34).

*What the ancillas do.* At $J_\perp = \infty$, nothing: they are inert rung singlets, a device that leaves the electron problem unchanged [1, 3]. At large but finite $J_\perp$ they mediate Eq. (S31) and dress the electron: an electron removed from the ground state leaves a rung triplet behind, with an amplitude of order $J_K/J_\perp$, so that part of its spin is carried by the staggered rung spin $\boldsymbol{D}_i$, the paramagnon of Eq. (S38) below. At couplings of order one, the regime of the main text, the enlarged Hilbert space lets simple states describe phases that are hard to reach with the electrons alone [1]. Rung singlets with nearly free electrons ($B \neq 0$, $\Phi = 0$) are the FL. Kondo screening of the electrons by the $F$ layer, with the $G$ layer left as a spin liquid ($\Phi \neq 0$, $B = 0$), is the $\mathrm{FL}^*$: its hole pockets enclose $p/2$ of the Brillouin zone per spin, a Fermi volume that the deconfined gauge sector of the $G$ layer permits [1, 20]. With both condensates the lowest uniform state that we find is the $d$-SC, as in Ref. [5]; that it pairs is an energetic outcome, not a consequence of the Higgs pattern (Sec. S1H).

*The paramagnon route from the Hubbard model to the ancilla model.* The converse arrow was given by Mascot *et al.* [4]. We write their paramagnon field as $\boldsymbol{m}_i$, their couplings as $y$ and $\tilde{y}$, and their rotor constant as $\omega_{\rm r}$, to avoid clashes with the Kondo–Higgs field $\Phi$, the multipliers $\boldsymbol{\lambda}$, the layer $g$ and the electric coupling $g_E$. The route

has one identity and two assumptions. The identity decouples the repulsion in the spin channel: on every site $U(n_{ci\uparrow} - \frac{1}{2})(n_{ci\downarrow} - \frac{1}{2}) = -\frac{2U}{3}\boldsymbol{S}_{Ci}^2 + \frac{U}{4}$, and in the path integral

$$\exp\left(\frac{2U}{3}\int \mathrm{d}\tau \sum_i \boldsymbol{S}_{Ci}^2\right) \propto \int \mathcal{D}\boldsymbol{m}\, \exp\left[-\int \mathrm{d}\tau \sum_i \left(\frac{3}{8U}\,\boldsymbol{m}_i^2 + \boldsymbol{m}_i \cdot \boldsymbol{S}_{Ci}\right)\right]. \tag{S35}$$

The first assumption is that integrating out the electrons far from the Fermi surface gives the paramagnon a dynamics, $\frac{1}{2\omega_{\mathrm{r}}}(\partial_\tau \boldsymbol{m}_i)^2 + V(\boldsymbol{m}_i)$, with a potential minimized at $|\boldsymbol{m}_i| \neq 0$. Freezing the amplitude, $\boldsymbol{m}_i^2 = 1$ after a rescaling (a simplification that the authors note is not essential), leaves a quantum rotor on each site,

$$H_{\mathrm{pm}} = H_c + \frac{\omega_{\mathrm{r}}}{2}\sum_i \boldsymbol{\mathcal{L}}_i^2 + \sum_i \left(y\,\boldsymbol{m}_i + \tilde{y}\,\boldsymbol{\mathcal{L}}_i\right) \cdot \boldsymbol{S}_{Ci}, \tag{S36}$$

with $\boldsymbol{\mathcal{L}}_i$ the angular momentum of the rotor, $[\mathcal{L}_i^a, m_i^b] = \mathrm{i}\epsilon^{abc} m_i^c$, $[m_i^a, m_i^b] = 0$, and levels $\frac{\omega_{\mathrm{r}}}{2} l(l+1)$, $l = 0, 1, 2, \ldots$. For $|y| \ll \omega_{\mathrm{r}}$ the rotor returns the Hubbard model at second order: $\tilde{y}\,\boldsymbol{\mathcal{L}}_i \cdot \boldsymbol{S}_{Ci}$ annihilates the rotor ground state, $\boldsymbol{m}_i$ takes it only to the triplet $l = 1$, at energy $\omega_{\mathrm{r}}$, with $\langle 0|m^a m^b|0\rangle = \frac{1}{3}\delta^{ab}$, and the resulting $-\frac{y^2}{3\omega_{\mathrm{r}}}\boldsymbol{S}_{Ci}^2$ lowers a singly occupied site by $y^2/4\omega_{\mathrm{r}}$. Hence

$$U = \varepsilon_0 + \varepsilon_2 - 2\varepsilon_1 = \frac{y^2}{2\omega_{\mathrm{r}}}. \tag{S37}$$

The second assumption, the new and uncontrolled step, keeps only the levels $l = 0$ and $l = 1$ and represents them by two spins $\frac{1}{2}$ with an antiferromagnetic rung exchange,

$$J_\perp = \omega_{\mathrm{r}}, \qquad \boldsymbol{\mathcal{L}}_i = \boldsymbol{S}_{Fi} + \boldsymbol{S}_{Gi}, \qquad \boldsymbol{m}_i = \tfrac{1}{\sqrt{3}}\left(\boldsymbol{S}_{Fi} - \boldsymbol{S}_{Gi}\right), \tag{S38}$$

which reproduces the splitting $\omega_{\mathrm{r}}$ and the matrix elements of $\boldsymbol{m}_i$ and $\boldsymbol{\mathcal{L}}_i$ within $l \leq 1$. The electron spin then couples to both layers, with $J_K = y/\sqrt{3} + \tilde{y}$ to $\boldsymbol{S}_{Fi}$ and $\tilde{J}_K = -y/\sqrt{3} + \tilde{y}$ to $\boldsymbol{S}_{Gi}$. The ancilla model (S29), with the electrons coupled to one layer only, is the case $\tilde{y} = y/\sqrt{3}$, so that $J_K = 2y/\sqrt{3}$. Two layers rather than one are needed so that the added spins can form a trivial state, the rung singlets, by themselves [4]; the parton representation of both layers is the subject of Sec. S2C.

At second order the truncation is exact: $\boldsymbol{m}_i$ takes the rotor ground state only to $l = 1$, and Eq. (S33) with $J_K \to J_K - \tilde{J}_K = 2y/\sqrt{3}$ and $J_\perp = \omega_{\mathrm{r}}$ gives $U_{\mathrm{eff}} = 3(J_K - \tilde{J}_K)^2/8J_\perp = y^2/2\omega_{\mathrm{r}}$, Eq. (S37), for any $\tilde{y}$. Beyond second order nothing is controlled: the discarded level $l = 2$ lies at $3\omega_{\mathrm{r}}$, only $2\omega_{\mathrm{r}}$ above the kept triplet, so no parameter separates kept from discarded states, and the truncated theory has fewer states than the paramagnon theory [4]. The ancilla model is thus a truncated paramagnon theory, in which the paramagnon $\boldsymbol{m}_i \propto \boldsymbol{S}_{Fi} - \boldsymbol{S}_{Gi}$ becomes a bilinear of the spinons of the two layers. Christos *et al.* summarize these relations as an equivalence, after a canonical transformation, between the Hubbard model and free electrons coupled to two ancilla layers [5]. By the derivations above, the equivalence holds to leading order in $J_K/J_\perp$, Eqs. (S33) and (S37), and we expect it to become exact in the limit with $J_K^2/J_\perp$ fixed.

## C. From the ancilla model to the gauge–Higgs model

*Spinons and the gauge redundancy.* Write the spins of the two layers with fermionic spinons $f_{i\sigma}$ and $g_{i\sigma}$, collected in the matrices $F_i$ and $G_i$ of Eq. (S1). For $(L, \ell) \in \{(F, f), (G, g)\}$ the spin of a layer, $\boldsymbol{S}_{Li} = \frac{1}{4}\operatorname{tr}(L_i^\dagger L_i \boldsymbol{\sigma}^T)$, commutes with its gauge charges $Q_{\ell i}^a = \frac{1}{4}\operatorname{tr}(L_i^\dagger \tau^a L_i)$, which generate $L_i \to V_i L_i$, $V_i \in SU(2)$, independently on every site [Eqs. (S5) and (S6)]. On the four states of a site the two groups split the space as (spin $\frac{1}{2}$, gauge singlet) $\oplus$ (spin singlet, gauge doublet): the singly occupied states carry the spin, and the empty and the doubly occupied state form a gauge doublet. So $\boldsymbol{S}_{Li}$ is unchanged by $L_i \to V_i L_i$, which is the $SU(2)$ gauge redundancy of Affleck, Zou, Hsu and Anderson [7–9], and the states with one spin per site are the gauge singlets, $Q_{\ell i}^a = 0$. For two layers the gauge group is $SU(2)_f \times SU(2)_g$, and spin rotation, $X_i \to X_i R^T$ for $X = C, F, G$, remains a global symmetry (Sec. S1B).

*Each exchange in its spin-singlet channel.* Let $e_0 = \mathbf{1}$ and $e_a = \mathrm{i}\tau^a$ ($a = 1, 2, 3$) be the basis of the real quaternions. For two of the matrices $X_i, Y_j \in \{C, F, G\}$, of different species or on different sites, define the four bilinears

$$O_\nu[X_i, Y_j] = \tfrac{\mathrm{i}}{2}\operatorname{tr}\left(X_i^\dagger e_\nu Y_j\right), \qquad \nu = 0, \ldots, 3, \tag{S39}$$

which are Hermitian by Eq. (S2). By Eq. (S3), those of $F_i$ and $C_i$ are, up to sign, the real and imaginary parts of the hybridization $\sum_\sigma f_{i\sigma}^\dagger c_{i\sigma}$ ($\nu = 3, 0$) and of the singlet pair $f_{i\uparrow}^\dagger c_{i\downarrow}^\dagger - f_{i\downarrow}^\dagger c_{i\uparrow}^\dagger$ ($\nu = 1, 2$); those of $L_i$ and $L_j$ are those of

the singlet hopping $\sum_\sigma \ell^\dagger_{i\sigma}\ell_{j\sigma}$ and pairing $\ell^\dagger_{i\uparrow}\ell^\dagger_{j\downarrow} - \ell^\dagger_{i\downarrow}\ell^\dagger_{j\uparrow}$. The three exchanges of the ancilla model obey the operator identities

$$J_K\, \boldsymbol{S}_{Fi} \cdot \boldsymbol{S}_{Ci} = \frac{J_K}{4} - \frac{J_K}{4} \sum_\nu O_\nu[F_i, C_i]^2, \tag{S40}$$

$$J_\perp\, \boldsymbol{S}_{Fi} \cdot \boldsymbol{S}_{Gi} = \frac{J_\perp}{4} - \frac{J_\perp}{4} \sum_\nu O_\nu[G_i, F_i]^2, \tag{S41}$$

$$J_\ell\, \boldsymbol{S}_{Li} \cdot \boldsymbol{S}_{Lj} = \frac{J_\ell}{4} - \frac{J_\ell}{4} \sum_\nu O_\nu[L_i, L_j]^2. \tag{S42}$$

They hold on the whole Fock space of the two species or sites involved, for every occupation, as we verified, and in particular on the physical states, where each spinon site holds one fermion. There they are the familiar rewritings of an exchange in its spin-singlet channel. Each channel alone also reproduces the exchange on the physical states, for instance $\boldsymbol{S}_{Li} \cdot \boldsymbol{S}_{Lj} = \frac{1}{4} - \frac{1}{2}\hat{\chi}_{ij}\hat{\chi}^\dagger_{ij}$ with $\hat{\chi}_{ij} = \sum_\sigma \ell^\dagger_{i\sigma}\ell_{j\sigma}$ [8]. The sum over all four bilinears is the combination that the gauge group leaves invariant: it rotates the four bilinears into each other.

*Hubbard–Stratonovich fields.* Each sum of squares is decoupled exactly by a real-quaternion field $Z = \sum_\nu z_\nu e_\nu$, with $|Z|^2 \equiv \det Z = \sum_\nu z_\nu^2$. For $J > 0$, completing the square, $|Z|^2/J + \sum_\nu z_\nu O_\nu = \frac{1}{J}\sum_\nu (z_\nu + \frac{J}{2}O_\nu)^2 - \frac{J}{4}\sum_\nu O_\nu^2$, gives at every instant of imaginary time

$$\exp\Big(\frac{J}{4}\int \mathrm{d}\tau \sum_\nu O_\nu^2\Big) \propto \int \mathcal{D}Z\, \exp\Big[-\int \mathrm{d}\tau \Big(\frac{|Z|^2}{J} + \sum_\nu z_\nu O_\nu\Big)\Big] \tag{S43}$$

in the fermion path integral. Since $\sum_\nu z_\nu O_\nu[X_i, Y_j] = \frac{\mathrm{i}}{2}\operatorname{tr}(X_i^\dagger Z Y_j)$, the Kondo exchange becomes $H_\Phi$ with $Z = \Phi_i$, the rung exchange becomes $H_B$ with $Z = B_i$, and the exchange on a bond of layer $\ell$ becomes

$$\frac{|Z^\ell_{ij}|^2}{J_\ell} + \frac{\mathrm{i}}{2}\operatorname{tr}\big(L_i^\dagger Z^\ell_{ij} L_j\big). \tag{S44}$$

The traces are invariant under $SU(2)_f \times SU(2)_g$ and $U(1)_{\mathrm{em}}$ if $\Phi_i \to V_i \Phi_i e^{-\mathrm{i}\gamma\tau^3}$, $B_i \to W_i B_i V_i^\dagger$, $Z^f_{ij} \to V_i Z^f_{ij} V_j^\dagger$ and $Z^g_{ij} \to W_i Z^g_{ij} W_j^\dagger$: these are the transformations of Table S1, so $\Phi$ carries the $f$ gauge index and the charge of the electron, and $B$ both gauge indices and no charge. At the saddle point of the integral over $Z$, $Z = -\frac{J}{2}\sum_\nu \langle O_\nu \rangle e_\nu$; for the Kondo field, in components,

$$(\Phi_i)_{11} = \tfrac{\mathrm{i}}{2} J_K \sum_\sigma \langle c^\dagger_{i\sigma} f_{i\sigma} \rangle, \qquad (\Phi_i)_{21} = \tfrac{\mathrm{i}}{2} J_K \big\langle f^\dagger_{i\uparrow} c^\dagger_{i\downarrow} - f^\dagger_{i\downarrow} c^\dagger_{i\uparrow} \big\rangle, \tag{S45}$$

and the same for $B_i$ with $(c, f, J_K) \to (f, g, J_\perp)$: the first column of $\Phi_i$ is a hybridization of $f$ with $c$ and a singlet pairing of the two. The supplement of Ref. [5] decouples the rung exchange by a Higgs field in the same way, consistently with the $SU(2)$ gauge symmetry of the spin-liquid layer; there the Kondo field is held fixed, and a direct coupling between the electrons and the spin-liquid layer, allowed by symmetry, is added.

*The bond field as a link of fixed modulus.* A real quaternion has a polar decomposition,

$$Z^\ell_{ij} = 2t^\ell_{ij}\, U^\ell_{ij}, \qquad t^\ell_{ij} = \tfrac{1}{2}\big|Z^\ell_{ij}\big| \geq 0, \qquad U^\ell_{ij} \in SU(2), \tag{S46}$$

and Eq. (S44) becomes $4(t^\ell_{ij})^2/J_\ell + \mathrm{i}t^\ell_{ij}\operatorname{tr}(L_i^\dagger U^\ell_{ij} L_j)$: the hopping of Eq. (S11) with a modulus that depends on the bond. The modulus is gauge invariant; the direction transforms as a lattice gauge field, $U^\ell_{ij} \to V_i U^\ell_{ij} V_j^\dagger$. The entries of the block $\mathrm{i}t^\ell_{ij}U^\ell_{ij}$ are a spin-singlet hopping and a spin-singlet pairing amplitude of the spinons [Eq. (S3)], with the sum of their squared moduli fixed by $t^\ell_{ij}$. The gauge–Higgs model takes the bond fields in this form and fixes their modulus, $t^\ell_{ij} = t_\ell$ on every nearest-neighbor bond. This step is a choice, not an identity. It removes the amplitude fluctuations of the bond fields, replaces the exchange $J_\ell$ by the hopping $t_\ell$ as the parameter of the layer, and leaves the links self-consistent in direction only. The Hamiltonian depends on a link $U^\ell_{ij} = \sum_\nu u_\nu e_\nu$, with $\sum_\nu u_\nu^2 = 1$, only through $2t_\ell \sum_\nu u_\nu O_\nu[L_i, L_j]$. By the Hellmann–Feynman theorem, at a stationary point of the free energy each link is therefore parallel or antiparallel to the bond expectation value $\sum_\nu \langle O_\nu[L_i, L_j] \rangle e_\nu$; antiparallel is the direction of the self-consistent bond field $Z^\ell_{ij} = -\frac{J_\ell}{2}\sum_\nu \langle O_\nu[L_i, L_j] \rangle e_\nu$ of the exact rewriting, and it is the direction found in the converged states that we checked. Had the modulus been kept self-consistent, a half-filled layer at $\pi$ flux would have $t_\ell = \frac{1}{2}\bar{\chi}_\pi J_\ell$ with the weight of Eq. (S44), or $t_\ell = \frac{3}{4}\bar{\chi}_\pi J_\ell$ with the exact Gaussian energy discussed below, where $\bar{\chi}_\pi = 0.2395$ is the magnitude of $\langle \ell^\dagger_{i\sigma}\ell_{j\sigma} \rangle$ per spin on a bond of the $\pi$-flux state.

*Multipliers and the static saddle point.* In the path integral the constraints $Q^a_{\ell i} = 0$ are imposed by integrating, along the imaginary axis, over the time components $\boldsymbol{\lambda}_{\ell i}(\tau)$ of the gauge fields, which enter through $H_\lambda = 2\sum_{i,\ell} \boldsymbol{\lambda}_{\ell i} \cdot \boldsymbol{Q}_{\ell i}$ [Eq. (S14) and Sec. S1E]. Up to this point every step is exact: the partition function of the ancilla model equals that of a gauge–Higgs model whose bond fields have a free modulus, with the weight $e^{-\int \mathrm{d}\tau\, 4(t^\ell_{ij})^2/J_\ell}$, and no dynamics of their own. The calculations of the main text take three further steps. They fix the moduli. They make the links, $\Phi$, $B$ and the multipliers static and classical, with real multipliers that impose the constraints on average, site by site,

$$\left\langle \operatorname{tr}\left(L_i^\dagger \tau^a L_i\right)\right\rangle = 0 \qquad (L = F, G;\ a = 1, 2, 3;\ \text{every } i), \tag{S47}$$

that is, one spinon per site and no on-site spinon pair, while one global $\mu_c$ fixes $n_c = 1 - p$. And they put the fermions in the Gaussian (Hartree–Fock–Bogoliubov) state of the resulting quadratic Hamiltonian. The free energy per site is then

$$\mathcal{F}(p,T) = \min_x \max_{\mu_c, \boldsymbol{\lambda}} \mathcal{F}[x; \mu_c, \boldsymbol{\lambda}], \qquad \mathcal{F}[x; \mu_c, \boldsymbol{\lambda}] = \frac{1}{N_s}\sum_i \left(\frac{\det \Phi_i}{J_K} + \frac{\det B_i}{J_\perp}\right) - \frac{T}{N_s N_k}\sum_{k,n} \ln\left(1 + e^{-E_{nk}/T}\right) + \mu_c(n_c - 1), \tag{S48}$$

with $x = (\Phi, B, U^f, U^g)$ and $E_{nk}$ the eigenvalues of the Bloch matrix of the quadratic Hamiltonian on a cell of $N_s$ sites with $N_k$ momenta [Eq. (S74)]. The main text adds the $\kappa_2$ term, $H_2/N_s$, to $\mathcal{F}[x; \mu_c, \boldsymbol{\lambda}]$.

*Two thirds of the exchange energy.* The saddle point (S48) and the expectation value of the ancilla Hamiltonian in the same Gaussian state assign different energies to a condensate. Let $\rho$ be a spin-singlet Gaussian state: no magnetization and no triplet pairing. Every state of this paper is of this kind, because the quadratic Hamiltonian is spin symmetric for every field configuration (Sec. S1B). On site $i$ let $h_i = \langle f^\dagger_{i\sigma} c_{i\sigma}\rangle_\rho$, the same for both $\sigma$, and $p_i = \langle f^\dagger_{i\uparrow} c^\dagger_{i\downarrow}\rangle_\rho = -\langle f^\dagger_{i\downarrow} c^\dagger_{i\uparrow}\rangle_\rho$, so that $\sum_\nu \langle O_\nu[F_i, C_i]\rangle^2_\rho = 4(|h_i|^2 + |p_i|^2)$. With $\sum_a \sigma^a_{\alpha\beta}\sigma^a_{\gamma\delta} = 2\delta_{\alpha\delta}\delta_{\beta\gamma} - \delta_{\alpha\beta}\delta_{\gamma\delta}$, $\boldsymbol{S}_F \cdot \boldsymbol{S}_C = \frac{1}{2}\sum_{\alpha\beta} f^\dagger_\alpha f_\beta c^\dagger_\beta c_\alpha - \frac{1}{4} n_f n_c$, and Wick's theorem contracts each quartic term in three ways. The direct (Hartree) contractions of the two terms cancel in a spin singlet, the exchange contractions give $-\frac{3}{2}|h_i|^2$ and the anomalous ones $-\frac{3}{2}|p_i|^2$:

$$\left\langle \boldsymbol{S}_{Fi} \cdot \boldsymbol{S}_{Ci}\right\rangle_\rho = -\tfrac{3}{2}\left(|h_i|^2 + |p_i|^2\right) = -\frac{3}{8}\sum_\nu \left\langle O_\nu[F_i, C_i]\right\rangle^2_\rho. \tag{S49}$$

The saddle point instead minimizes over the field at fixed state,

$$\min_{\Phi_i}\left[\frac{\det \Phi_i}{J_K} + \left\langle \frac{\mathrm{i}}{2}\operatorname{tr}\left(F_i^\dagger \Phi_i C_i\right)\right\rangle_\rho\right] = -\frac{J_K}{4}\sum_\nu \left\langle O_\nu[F_i, C_i]\right\rangle^2_\rho, \tag{S50}$$

which keeps, of each square in Eq. (S40), only its factorized part $\langle O_\nu\rangle^2$. The ratio is $\frac{1}{4}/\frac{3}{8} = \frac{2}{3}$: a one-channel decoupling gives a condensate two thirds of its exact Gaussian exchange energy. The rung term behaves in the same way, $\langle \boldsymbol{S}_{Fi} \cdot \boldsymbol{S}_{Gi}\rangle_\rho = -\frac{3}{8}\sum_\nu \langle O_\nu[G_i, F_i]\rangle^2_\rho$.

*A common rescaling absorbs the factor.* By Eqs. (S49) and (S50), $J'_K \langle \boldsymbol{S}_{Fi} \cdot \boldsymbol{S}_{Ci}\rangle_\rho$ equals the minimum (S50) when $J_K = \frac{3}{2}J'_K$, and likewise for the rung. Now write the saddle-point free energy as a minimization over Gaussian states: at fixed fields, maximizing over the multipliers and minimizing $\langle H\rangle_\rho - TS_\rho$ over Gaussian states $\rho$ that obey the constraints (S47) and $n_c = 1 - p$ are dual descriptions of the same convex problem in the one-body density matrix, and the minimizing state is the thermal state of a spin-symmetric quadratic Hamiltonian, a spin singlet. The minimization over $\rho$ may therefore be restricted to spin-singlet states, and it may be exchanged with the minimization over the fields. Inserting the equality above, one finds that the saddle-point free energy at couplings $(J_K, J_\perp)$ equals the Hartree–Fock–Bogoliubov free energy, over spin-singlet Gaussian states, of the ancilla Hamiltonian at

$$\left(J'_K,\, J'_\perp\right) = \tfrac{2}{3}\left(J_K,\, J_\perp\right), \tag{S51}$$

with its intralayer exchanges replaced by the same fixed-modulus links and at the same $t_f$, $t_g$ and band. Since both exchanges are decoupled alike, the factor is common: it relabels the couplings, and the ratio $J_K/J_\perp$ is the same in both languages. The statement has two limits. It concerns spin-singlet states only: an exact Gaussian treatment of the ancilla model would add Hartree terms that reward magnetism, which the decoupled functional does not contain. And it holds without the $\kappa_2$ term, which depends on $\Phi$ itself and so changes the minimization (S50). Which of the two energies is the better one is a question of $N$ (Sec. S2E).

## D. From the gauge–Higgs model to the ancilla model: strong electric coupling

*Quantum links.* With the electric term $H_E$ of Eq. (S19) every link is a quantum rotor [16], and the physical states obey the Gauss law (S18), which includes the electric fields of the links [Eqs. (S16) and (S17)]. The Hilbert space and the Gauss law are those of Sec. S1D; here we derive the limit $g_E^\ell \to \infty$.

*Integrating out $\Phi$ and $B$.* $\Phi_i$ and $B_i$ enter $H$ only through their weights and their Yukawa terms, with no time derivative, so the integral over them is Gaussian at every instant. By Eq. (S43) it returns, on every site, $-\frac{J_K}{4}\sum_\nu O_\nu[F_i, C_i]^2 - \frac{J_\perp}{4}\sum_\nu O_\nu[G_i, F_i]^2$, in a Grassmann path integral up to one-body terms from the operator ordering. These are on-site bilinears invariant under both gauge groups, spin rotation and charge, so they can only be constants or a multiple of $n_{ci}$, which shifts $\mu_c$. By Eqs. (S40) and (S41) this is $J_K \boldsymbol{S}_{Fi} \cdot \boldsymbol{S}_{Ci} + J_\perp \boldsymbol{S}_{Fi} \cdot \boldsymbol{S}_{Gi}$ up to a constant. With $\Phi$ and $B$ integrated out, the model is a lattice gauge theory of spinons and links in which the electrons couple to the $f$ spinons through the Kondo exchange and the two layers couple through the rung exchange.

*Strong coupling.* At $g_E^\ell \to \infty$ every link is in its singlet, and the Gauss law leaves one spinon and no spinon pair per site, the spin-$\frac{1}{2}$ space of each layer (Sec. S1D): the constraint that the saddle point imposes on average, Eq. (S47), holds here as an operator identity. A hop $H_t = \mathrm{i}t_\ell \,\mathrm{tr}(L_i^\dagger U_{ij}^\ell L_j)$ takes its link to $l = \frac{1}{2}$, at energy

$$\Delta E = g_E^\ell \cdot \tfrac{1}{2}\left(\tfrac{1}{2} + 1\right) = \tfrac{3}{4}\, g_E^\ell, \tag{S52}$$

and both end sites into the gauge doublet, each empty or doubly occupied. Second-order perturbation theory gives $-\Pi_0 H_t^2 \Pi_0/\Delta E$, with $\Pi_0$ the projector on the strong-coupling ground manifold. Because the link singlet is the constant wave function, the link part of this matrix element is a Haar average: on the spinons, $\Pi_0 H_t^2 \Pi_0$ acts as $\int \mathrm{d}U\, \Pi_1 H_t(U)^2 \Pi_1$, with $H_t(U)$ the hop at a classical link $U$ and $\Pi_1$ the projector on one spinon per site. The integrand does not depend on $U$: the gauge transformation $V_i = U^\dagger$, $V_j = \mathbf{1}$ maps $U$ to $\mathbf{1}$ and acts trivially on the gauge-invariant states kept by $\Pi_1$. At $U = -\mathrm{i}\tau^3$ the hop is ordinary, $H_t = t_\ell \sum_\sigma (\ell_{i\sigma}^\dagger \ell_{j\sigma} + \text{h.c.})$ [Eq. (S11)], and $\Pi_1 H_t^2 \Pi_1 = 4t_\ell^2(\frac{1}{4} - \boldsymbol{S}_{Li} \cdot \boldsymbol{S}_{Lj})\Pi_1$ is the familiar superexchange operator. Hence

$$H_\ell^{(2)} = J_\ell \sum_{\langle ij \rangle} \left(\boldsymbol{S}_{Li} \cdot \boldsymbol{S}_{Lj} - \frac{1}{4}\right), \qquad J_\ell = \frac{4t_\ell^2}{\Delta E} = \frac{16\, t_\ell^2}{3\, g_E^\ell}, \tag{S53}$$

the exchange that stays finite in the limit $g_E \to \infty$ at fixed $t^2/g_E$ of the main text and its Fig. 1(b).

*Higher orders and the limit.* Odd orders vanish: a link that a process crosses an odd number of times carries an odd number of fundamentals of $SU(2)$, which contain no singlet. The fourth-order terms are of order $t_\ell^4/(g_E^\ell)^3$, that is $J_\ell^2/g_E^\ell$; since the model has no plaquette (magnetic) term, a spinon hopping once around a plaquette leaves four links in $l = \frac{1}{2}$, and there is no ring exchange at this order. The Kondo and rung exchanges and the electron band are of order one and change the energy denominators only at relative order $1/g_E^\ell$. Integrating out $\Phi$ and $B$ and expanding in $1/g_E^\ell$ should therefore commute at leading order, although we have not proved it. In this sense

$$\lim_{\substack{g_E^\ell \to \infty \\ t_\ell^2/g_E^\ell \text{ fixed}}} H\Big|_{\Phi, B \text{ integrated out}} = H_{\text{anc}} \qquad \text{with} \quad J_f = \frac{16t_f^2}{3g_E^f}, \quad J_g = \frac{16t_g^2}{3g_E^g}, \tag{S54}$$

the same $J_K$ and $J_\perp$, up to a constant and a shift of $\mu_c$. No factor $\frac{2}{3}$ appears: the rewriting is exact, and the factor of Sec. S2C belongs to the Gaussian saddle point. The same mechanism maps strongly coupled lattice gauge theories with fermions onto quantum antiferromagnets, as for lattice quantum electrodynamics with staggered fermions [24].

## E. Large-$N$ generalizations, and what is controlled

*The four arrows at the couplings of the main text.* None of the arrows of Eq. (S27) is controlled there.

- *Ancilla → Hubbard* is controlled by $J_K/J_\perp \to 0$. The three production sets (Table S2) have $J_K/J_\perp = 0.97$, 0.93 and 0.78. For them the leading term of $U_{\text{eff}}$ in Eq. (S32) gives 75, 75 and 76% of the exact single-site value (S34), and the first two terms exceed it by 11, 10 and 6%. At $J_K = J_\perp = J$, $U_{\text{at}} = J/2$, against $3J/8$ and $9J/16$. These ratios depend only on $J_K/J_\perp$, and so are the same in both languages of Eq. (S51).

- *Hubbard → ancilla* contains one identity, Eq. (S35), and two uncontrolled steps: the rotor dynamics with a potential minimized at $|\boldsymbol{m}_i| \neq 0$, and the truncation to $l \leq 1$. It is exact only to second order in $y/\omega_{\text{r}}$, where the rotor and the pair of ancilla spins give the same $U$.

- *Ancilla → gauge–Higgs.* The spinons and the Hubbard–Stratonovich fields are exact rewritings. Three steps are not: the fixed modulus of the bond fields, the static saddle point with the fermions in a Gaussian state, and the choice of the spin-singlet channel, whose cost within spin-singlet states is the relabeling (S51).

- *Gauge–Higgs → ancilla* is controlled by $g_E \to \infty$, the corner of maximally quantum links, far from the classical links of the saddle point.

*Large-$N$ generalizations.* The static saddle point becomes exact when every field couples to $N$ identical copies of the fermions and the weights of $\Phi$ and $B$ are multiplied by $N$, while the electric coupling $g_E$ is held fixed. Integrating out the fermions then gives $N$ times an $N$-independent functional of the bosonic fields (links, $\Phi$, $B$ and $\boldsymbol{\lambda}$), whose fluctuations are suppressed at large $N$. Two generalizations of the spin symmetry are available, and they are not equivalent here.

- *Symplectic, $Sp(N)$* [25, 26]. Spin rotation is enlarged from $SU(2) = Sp(1)$ to $Sp(N)$, acting on $2N$ fermion flavors per site and species. The on-site bilinears of one species that are $Sp(N)$ singlets are the number and the pair built with the symplectic form, with its conjugate: by Schur's lemma an invariant number-conserving bilinear is proportional to the number, and the symplectic form is the only invariant antisymmetric form. These three operators generate an $SU(2)$ for every $N$, so the gauge group of each layer stays $SU(2)$, and the hopping and pairing parts of the links and both components of $\Phi$ and $B$ survive at $N = \infty$. Arranging the $2N$ flavors into $N$ copies of the matrices $C_i$, $F_i$, $G_i$ coupled to the same fields, one finds a free energy equal to $N$ times Eq. (S48): the saddle point of the main text is the $N = \infty$ limit of this generalization. An $Sp(N)$-invariant Gaussian state has no correlations between different copies, so in the Gaussian expectation value of each exchange, Eqs. (S40)–(S42) summed over copies, the factorized contraction is of order $N$ and the remaining ones are of order one. The decoupled and the exact Gaussian energies of Sec. S2C therefore coincide at $N = \infty$; at $N = 1$ they differ by the factor $\frac{3}{2}$ that Eq. (S51) absorbs.

- *Unitary, $SU(N)$* [1, 3, 19]. For $N > 2$ a pair of fermions is not an $SU(N)$ singlet, so the gauge group of each layer reduces to $U(1)$, and the pairing parts of the links, of $\Phi$ and of $B$ are absent at $N = \infty$. This limit controls at most the hopping and hybridization parts of the states, and none of the paired states of the main text. The randomly coupled ancilla model of Ref. [3], with $SU(M)$ spins and random couplings, is solvable at large $M$ in this sense.

*The electric term at large $N$.* In both generalizations $g_E$ is not scaled with $N$. The electric term contains no fermion and stays of order one, while the fermion action and the weights of $\Phi$ and $B$ are of order $N$. At $N = \infty$ the links are therefore held at the minimum of the fermion free energy, and $g_E$ enters only through their fluctuations, which are suppressed at large $N$: the saddle point is the same for every $g_E$, with the constraints imposed on average by the multipliers, as in every parton mean-field theory [8]. A classical link is not free of electric field: a link whose direction is sharply defined is a superposition of all representations $l$, with a large $\langle (\boldsymbol{E}^{\ell}_{ij})^2 \rangle$, the opposite of the strong-coupling singlet, in which the electric field vanishes and the direction is spread uniformly over $SU(2)$. Its electric energy, the zero-point energy of a link held by a potential of order $N$, is nonzero but grows more slowly than $N$, and so drops out of the saddle point. Scaling $1/g_E$ with $N$ would instead make the electric term part of the saddle point. The saddle point is thus neither of the two limits of the lattice gauge theory: its links are classical, as at weak coupling, while its constraint is that of strong coupling, imposed on average. Accordingly, there is no exact relation between the moduli $t_\ell$ of the main text and the exchanges $J_\ell$ of an ancilla model: Eq. (S53) holds at strong coupling, and $t_\ell = \frac{1}{2}\bar{\chi}_\pi J_\ell$ (decoupled) or $\frac{3}{4}\bar{\chi}_\pi J_\ell$ (exact Gaussian energy) at a self-consistent $\pi$-flux saddle point.

*What large $N$ does not control.* Both limits make the saddle point exact by suppressing, at relative order $1/N$, the fluctuations of all bosonic fields and the contractions of the exchanges other than the factorized one. At the physical value $N = 1$ none of these effects is small. The second alone changes the exchange energy of a condensate by the factor $\frac{3}{2}$ of Eq. (S49). The first is what the saddle point leaves out: the phase fluctuations that would lower the transition temperatures, including the Berezinskii–Kosterlitz–Thouless suppression of $T_c$, and the gauge fluctuations that decide whether the $SU(2)_g$ sector of the starred phases stays deconfined. Neither limit, moreover, controls the following.

(i) The fixed modulus of the links: at $N = \infty$ the modulus of the exact rewriting would be self-consistent, not fixed.

(ii) The truncation of the paramagnon to its two lowest rotor multiplets.

(iii) The omission of the magnetic channels. The quadratic Hamiltonian of the saddle point is spin symmetric for every field configuration (Sec. S1B), so magnetism, antiferromagnetism included, is excluded from the saddle point by construction. It can enter only beyond it, through the confinement of the $SU(2)_g$ sector of the starred phases, which at small $p$ is expected to give Néel order (Sec. S1B).

(iv) The magnitudes of the couplings. With fixed moduli and a one-channel decoupling, the values $J_K = 7$, 6 and 7 and $J_\perp = 7.2$, 6.45 and 9 of the three production sets are not microscopic exchange constants. By Eq. (S51) they correspond to the Hartree–Fock–Bogoliubov exchanges $J'_K = 4.7$, 4 and 4.7 and $J'_\perp = 4.8$, 4.3 and 6. If, in addition, the moduli are read through the $\pi$-flux self-consistency of the exact Gaussian energy, $t_\ell = \frac{3}{4}\bar{\chi}_\pi J_\ell$, which is itself a convention, the moduli $t_g = 1$, 1 and 1.4 correspond to $J_g \approx 5.6$, 5.6 and 7.8, some 16 and 22 times the exchange $J \approx 0.35$ of the cuprates (all in units of $t_c$): the $G$ layer is much stiffer than physical spins.

(v) The $\kappa_2$ term. It is a function of the static field $\Phi$, none of the rewritings of this section produces it, and in its presence $\Phi$ can no longer be integrated out as a Gaussian field. We have not derived an image of it in the ancilla or the Hubbard model. The exchange $J_{\text{eff}} > 0$ of Eq. (S32) attracts nearest-neighbor singlet pairs in Gaussian states, the sign opposite to that of $\kappa_2$ (Sec. S1G); we use $H_2$ as a probe.

These are the reasons why we present the gauge–Higgs model as a phenomenological theory, compared only qualitatively with the phase diagrams of the cuprates, rather than as a controlled approximation to the Hubbard model.

## S3. GAUGE-INVARIANT FLUX AND THE LIEB–MEISSNER MECHANISM

This section defines the gauge flux of the spinon layers without fixing a gauge (Sec. S3A), reads the $f$ links in the frame of the Kondo–Higgs field (Sec. S3B), and derives the mechanism of the main text (Sec. S3C): where $\Phi$ is condensed, a translation-invariant state can hold $f$ flux only through pairing, and an unpaired state only by breaking translation symmetry; if the unpaired state keeps time reversal its flux comes in quanta of $\pi$, and otherwise intermediate flux can enter, which in our states comes with circulating currents. Section S3D discusses where the flux enters and how the resulting flux lattices differ from vortex lattices, and Sec. S3E restates the $\kappa_2$ term in this language and summarizes the routes that the flux can take. The statements are exact for the static fields of the saddle point and hold for every configuration of them, whatever its energy; which route a state takes is a question of energy, answered in Sec. S5. Numbers quoted here are illustrations from the main set $(0.3, 1, 7, 7.2)$ (Sec. S5A). Units are those of Sec. S1: energies in units of $t_c$, $k_B = \hbar = 1$, free energies per site, currents in units of $et_c/\hbar$.

### A. Gauge-invariant flux

*Plaquette holonomy.* For a plaquette $\square$ and its lower-left corner $i$ [Fig. S1(a)], the ordered product of the $f$ links around $\square$, taken counterclockwise, is

$$U_i^f(\square) = U_{i,i+\hat{x}}^f \, U_{i+\hat{x},i+\hat{x}+\hat{y}}^f \, U_{i+\hat{x}+\hat{y},i+\hat{y}}^f \, U_{i+\hat{y},i}^f = \cos\alpha_\square^f + \mathrm{i}\sin\alpha_\square^f \, \hat{\boldsymbol{n}} \cdot \boldsymbol{\tau}, \qquad 0 \leq \alpha_\square^f \leq \pi, \tag{S55}$$

with $U_{ji} = U_{ij}^\dagger$; the factors $\mathrm{i}$ of the hopping blocks $\mathrm{i}t_f U_{ij}^f$ cancel around every closed loop. Its eigenvalues are $e^{\pm\mathrm{i}\alpha_\square^f}$ and its axis is the unit vector $\hat{\boldsymbol{n}}$; on three-vectors it is a rotation by $2\alpha_\square^f$ about $\hat{\boldsymbol{n}}$. A gauge transformation, $U_i^f(\square) \to V_i U_i^f(\square) V_i^\dagger$, turns the axis but never the angle, and moving the base to another corner conjugates the holonomy by a link. We call $\alpha_\square^f$ the $f$ flux through $\square$. The $g$ flux $\alpha_\square^g$ is defined in the same way from the $g$ links.

*Type 1: Wilson loops.* The Wilson loop

$$W_\square^f = \tfrac{1}{2} \operatorname{tr} U_i^f(\square) = \cos\alpha_\square^f \tag{S56}$$

is gauge invariant, independent of the corner, electrically neutral and blind to the sign of the flux. It is even under time reversal, which maps every link to $-U_{ij}^* = -(\mathrm{i}\tau^2)U_{ij}(\mathrm{i}\tau^2)^\dagger$ (Table S1): a global gauge transformation up to one sign per link, and the signs cancel because every closed loop of the square lattice has even length. The links alone therefore cannot break time reversal. Loops based at one site can be compared, since a gauge transformation there rotates their axes together:

$$\tfrac{1}{2}\operatorname{tr}(U_a U_b) = \cos\alpha_a \cos\alpha_b - \sin\alpha_a \sin\alpha_b \, \hat{\boldsymbol{n}}_a \cdot \hat{\boldsymbol{n}}_b, \qquad \tfrac{1}{2}\operatorname{tr}\bigl(U_a U_b U_a^{-1} U_b^{-1}\bigr) = 1 - 2\sin^2\!\alpha_a \sin^2\!\alpha_b \, |\hat{\boldsymbol{n}}_a \times \hat{\boldsymbol{n}}_b|^2. \tag{S57}$$

The second equals 1 exactly when the two holonomies commute; products of three loops measure the chirality $\hat{\boldsymbol{n}}_a \cdot (\hat{\boldsymbol{n}}_b \times \hat{\boldsymbol{n}}_c)$, which mirrors reverse. Whether the holonomies at a site are trivial, collinear or not collinear decides whether the links alone leave $SU(2)$, $U(1)$ or $\mathbb{Z}_2$ unbroken [7], and the Wilson loops of all closed loops determine the links up to a gauge transformation [27]. A state has a *type-1 flux lattice* if some Wilson loop of the $f$ or of the $g$ links breaks a lattice translation; such a lattice is neutral and even under time reversal.

*The frame of $\Phi$.* Where $\Phi_i \neq 0$, $P_i = \Phi_i/|\Phi_i| \in SU(2)$ is a reference frame in the $f$ gauge space of site $i$, with $P_i \to V_i P_i e^{-\mathrm{i}\gamma\tau^3}$. The electromagnetic phase leaves $\Phi_i$ unchanged only together with the gauge rotation $e^{\mathrm{i}\gamma \hat{\boldsymbol{m}}_i\cdot\boldsymbol{\tau}}$, where

$$\hat{\boldsymbol{m}}_i \cdot \boldsymbol{\tau} = P_i\, \tau^3 P_i^\dagger \tag{S58}$$

defines the charge axis $\hat{\boldsymbol{m}}_i$, the direction in $f$ gauge space along which electric charge acts at site $i$. It is the counterpart of the Higgs direction in 't Hooft's gauge-invariant definition of the electromagnetic field of a gauge theory broken by an adjoint Higgs field [28]; here the adjoint unit vector $\hat{\boldsymbol{m}}_i$ is built from the fundamental field $\Phi_i$. Read in this frame, an $f$-covariant object becomes gauge invariant and acquires electric charge: the composite $P_i^\dagger F_i$ transforms as $C_i$ does. Below, a tilde marks a quantity read in the frame of $\Phi$.

*Type 2: the holonomy in the frame of $\Phi$.* For a plaquette based at a corner $i$ with $\Phi_i \neq 0$,

$$\tilde{U}_i(\square) = P_i^\dagger\, U_i^f(\square)\, P_i, \qquad s_\square = \mathrm{Im}\,[\tilde{U}_i(\square)]_{11} = \sin\alpha_\square^f\; \hat{\boldsymbol{n}}\cdot\hat{\boldsymbol{m}}_i, \qquad c_\square = \big|[\tilde{U}_i(\square)]_{12}\big| = \sin\alpha_\square^f\; |\hat{\boldsymbol{n}}\times\hat{\boldsymbol{m}}_i|, \tag{S59}$$

so that $s_\square^2 + c_\square^2 = \sin^2\alpha_\square^f$ [Fig. S1(b)]; $s_\square$ and $c_\square$ are numbers attached to a plaquette and a corner. $\tilde{U}_i(\square)$ is gauge invariant, goes to $e^{\mathrm{i}\gamma\tau^3}\tilde{U}_i(\square)e^{-\mathrm{i}\gamma\tau^3}$ under the electromagnetic phase and to $\tilde{U}_i(\square)^*$ under time reversal. The part along the charge axis, $s_\square$, is therefore neutral and odd under time reversal: orbital flux, like that of a loop current. The part across it, $c_\square$, has charge 2: flux carried by a pair amplitude. Moving the base from $i$ to the next corner $j$ gives $\tilde{U}_j(\square) = \tilde{U}_{ij}^\dagger\, \tilde{U}_i(\square)\, \tilde{U}_{ij}$, with the frame link $\tilde{U}_{ij}$ of Eq. (S62). In an unpaired state the frame links are diagonal (Sec. S3B), so $c_\square = 0$ and $s_\square = \pm\sin\alpha_\square^f$ from every corner (to $6.3\times 10^{-8}$ in the 1,036 stored unpaired states checked); with pairing the sign of $s_\square$ can depend on the corner. A state has a *type-2 flux lattice* if a translation that every Wilson loop and every rung face keeps is broken by $s_\square$ or $c_\square$, or if $s_\square$ breaks any translation; every pattern of $s_\square$ is of this kind, since Wilson loops are even under time reversal. A pattern in the frame links alone, with $\alpha_\square^f$, $s_\square$ and $c_\square$ the same on every plaquette, carries no modulated flux and is not counted as a flux lattice; we call it a frame pattern. It can enclose uniform flux: an unpaired state with $\Phi \neq 0$ and flux $\pi$ on every plaquette would need one (twists $\pi$ on the $x$ bonds of every other row); no $\mathrm{FL}^*$ of this kind was found (Sec. S5D).

*Examples.* Type 1 only: the crystals that keep time reversal ($\alpha_\square^f \in \{0, \pi\}$, so $s_\square = c_\square = 0$). Type 2 only: the $\text{2-PDW}^*$, the $\mathrm{FL}^* + \text{2-DW(j)}$ and the $d$-SC states with bond currents on $2\times 2$ cells (Sec. S5F), whose Wilson loops are uniform. Both: the crystals with currents. Neither: $\mathrm{FL}^*$ ($\alpha_\square^f = 0$), FL ($\alpha_\square^f = \pi$) and the uniform $d$-SC on $1\times 1$ cells, whose staggered flux $\pm 4\beta$ in a fixed gauge [9, 29] is a gauge image: every invariant of both types is translation invariant. The reference for type 2 must therefore be the frame of $\Phi$ itself, not some regular gauge.

*Rung faces.* Where $B \neq 0$, the loop $f_i \to f_j \to g_j \to g_i \to f_i$, with $B$ on its vertical links, has the holonomy

$$U_{ij}^{fg} = U_{ij}^f \left(\hat{B}_i^\dagger U_{ij}^g \hat{B}_j\right)^\dagger, \qquad \hat{B}_i = B_i/|B_i|, \tag{S60}$$

which compares the $f$ link with the $g$ link read in the frame of $B$. It transforms as $V_i U_{ij}^{fg} V_i^\dagger$, so its angle $\alpha_{ij}^{fg} \in [0, \pi]$ is gauge invariant. If $\alpha_{ij}^{fg} = \pi$ on every bond, $f$ and $g$ hop with opposite signs in the frame of $B$ and the two layers carry the same flux; other values measure the mismatch.

*Electric current.* Electromagnetism acts on the electrons and on $\Phi$; the spinons, their links and $B$ are neutral. A vector potential therefore enters every bond term whose two ends carry charge, $c_{i\sigma}^\dagger c_{j\sigma} \to c_{i\sigma}^\dagger c_{j\sigma} e^{-\mathrm{i}A_{ij}}$ and $M_{ij} \to M_{ij} e^{\mathrm{i}A_{ij}\tau^3}$, and the number of electrons that flow from $i$ to $j$ per unit time is

$$J_{ij} = -\left.\frac{\partial(N_s\mathcal{F})}{\partial A_{ij}}\right|_{A=0} = 2\, t_{ij}\, \mathrm{Im}\, \chi_{ij}, \qquad \chi_{ij} = \sum_\sigma \langle c_{i\sigma}^\dagger c_{j\sigma}\rangle, \tag{S61}$$

with $t_{ij}$ the electron hopping of the bond ($t_c$, $t_{c1}$ or $t_{c2}$) and $\mathcal{F}$ the free energy per site of a cell of $N_s$ sites; the electric current is $I_{ij} = -eJ_{ij}$. No other term carries current: the hybridizations are on site, and $H_2$ depends only on $|(M_{ij})_{12}|$. Invariance under a local electromagnetic rotation makes the outflow of every site vanish at a saddle point (at most $1.2\times 10^{-5}$ in the stored states). How the currents are drawn is described in Sec. S4E.

## B. Frame links and a discrete Stokes relation

*Frame links.* Where $\Phi \neq 0$ at both ends of a bond, read its $f$ link in the frames of its two ends:

$$\tilde{U}_{ij} = P_i^\dagger U_{ij}^f P_j \in SU(2), \qquad \tilde{U}_{ji} = \tilde{U}_{ij}^\dagger, \qquad M_{ij} = |\Phi_i||\Phi_j|\, \tilde{U}_{ij}. \tag{S62}$$

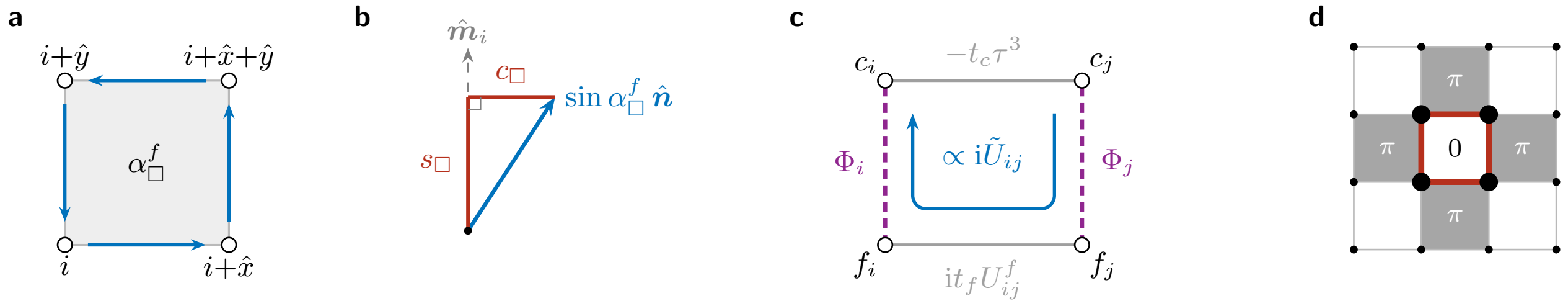


FIG. S1. Gauge-invariant flux. (a) The plaquette holonomy, based at the corner $i$ and taken counterclockwise, Eq. (S55); its angle $\alpha^f_\square$ is type-1 flux. (b) In the frame of $\Phi$ at $i$ its axis splits into a part $s_\square$ along the charge axis $\hat{\boldsymbol{m}}_i$ (neutral, odd under time reversal) and a part $c_\square$ across it (charge 2), Eq. (S59): type-2 flux. (c) The Kondo face of the bond $ij$: the path $c_j \to f_j \to f_i \to c_i$ through the two hybridizations (dashed) and the $f$ link has the amplitude $\frac{t_f}{4}|\Phi_i||\Phi_j|\,\mathrm{i}\tilde{U}_{ij}$, whose hopping part carries the twist $\delta_{ij}$, Eq. (S63). (d) A $2 \times 2$ hole puddle (large dots) in a crystal that keeps time reversal: its four internal frame links are reversed ($\delta_{ij} = \pi$, red), which by Eq. (S65) puts flux $\pi$ on the four plaquettes that share one bond with it (dark) and none inside.

$\tilde{U}_{ij}$ is gauge invariant and goes to $e^{\mathrm{i}\gamma\tau^3}\tilde{U}_{ij}e^{-\mathrm{i}\gamma\tau^3}$ under the electromagnetic phase; time reversal ($U \to -U^*$, $P \to -P^*$) maps $\mathrm{i}\tilde{U}_{ij}$ to $(\mathrm{i}\tilde{U}_{ij})^*$. By Eq. (S24), the path $c_j \to f_j \to f_i \to c_i$ through the Kondo face of the bond [Fig. S1(c)] has the amplitude $\frac{\mathrm{i}t_f}{4}M_{ij} = \frac{t_f}{4}|\Phi_i||\Phi_j|\,\mathrm{i}\tilde{U}_{ij}$, a block of the form (S3): its $(1,1)$ entry is a spin-singlet electron hopping mediated by the $f$ spinons, and its $(1,2)$ entry the spin-singlet pair field that they hand to the electrons. For a positively oriented bond we write

$$\mathrm{i}\tilde{U}_{ij} = \begin{pmatrix} \cos\beta_{ij}\,e^{\mathrm{i}\delta_{ij}} & (\mathrm{i}\tilde{U}_{ij})_{12} \\ (\mathrm{i}\tilde{U}_{ij})^*_{12} & -\cos\beta_{ij}\,e^{-\mathrm{i}\delta_{ij}} \end{pmatrix}, \qquad |(\mathrm{i}\tilde{U}_{ij})_{12}| = \sin\beta_{ij}, \qquad 0 \le \beta_{ij} \le \tfrac{\pi}{2}, \tag{S63}$$

and set $\delta_{ji} = -\delta_{ij}$, the phase of the hop in the opposite direction. The pairing angle $\beta_{ij}$ of Sec. S1G says how far the link, read in the frame of $\Phi$, is turned from hopping into pairing, $|(M_{ij})_{12}| = |\Phi_i||\Phi_j|\sin\beta_{ij}$. The twist $\delta_{ij}$ is a Peierls phase that the $f$-mediated hopping carries and the electrons' own hopping does not; it is neutral. In the uniform $\mathrm{FL}^*$ without currents $\beta = \delta = 0$: in the frame of $\Phi$ the $f$ spinons hop with $+t_f$, a band inverted relative to the electrons' $-t_c$.

*Unpaired states have diagonal frame links.* Call a state unpaired if it keeps the electromagnetic $U(1)_{\mathrm{em}}$, up to a gauge transformation; every gauge-invariant quantity of nonzero charge, the electron pair amplitudes among them, then vanishes. On a bond with $\Phi \neq 0$ at both ends, *in an unpaired state $\beta_{ij} = 0$, that is, $\tilde{U}_{ij} = e^{\mathrm{i}(\delta_{ij}-\pi/2)\tau^3}$.* Proof: invariance of $\Phi_i$ under the phase $e^{\mathrm{i}\gamma}$ combined with a gauge transformation $V_i$ requires $V_i\Phi_i e^{-\mathrm{i}\gamma\tau^3} = \Phi_i$, so $V_i = P_i e^{\mathrm{i}\gamma\tau^3}P_i^\dagger$; invariance of the link, $V_i U^f_{ij} V_j^\dagger = U^f_{ij}$, then reads $e^{\mathrm{i}\gamma\tau^3}\tilde{U}_{ij}e^{-\mathrm{i}\gamma\tau^3} = \tilde{U}_{ij}$ for every $\gamma$, so $\tilde{U}_{ij}$ commutes with $\tau^3$ and is diagonal; by Eq. (S63) a diagonal $\mathrm{i}\tilde{U}_{ij}$ has $\beta_{ij} = 0$. Equivalently, $\beta_{ij} \neq 0$ makes the gauge-invariant field $(M_{ij})_{12}$, of charge 2, nonzero, so the state breaks $U(1)_{\mathrm{em}}$: it is a superconductor. The converse holds only if every other field keeps the combined symmetry as well; where $B \neq 0$, for instance, the $g$ links read in the frame $\hat{B}_i P_i$ must be diagonal too. Hence $H_2 = 0$ on every unpaired state (Sec. S1G).

*A discrete Stokes relation.* Inserting $P_j P_j^\dagger = \mathbf{1}$ at every corner, the frame holonomy is the ordered product of the frame links,

$$\tilde{U}_i(\square) = \tilde{U}_{i,i+\hat{x}}\,\tilde{U}_{i+\hat{x},i+\hat{x}+\hat{y}}\,\tilde{U}_{i+\hat{x}+\hat{y},i+\hat{y}}\,\tilde{U}_{i+\hat{y},i}. \tag{S64}$$

In an unpaired state each factor is $e^{\mathrm{i}(\delta-\pi/2)\tau^3}$ for a bond traversed along its orientation and $e^{\mathrm{i}(\delta+\pi/2)\tau^3}$, with $\delta$ the twist in the direction of traversal, for one traversed against it. The constant phases cancel between the two bonds of each kind, and

$$\tilde{U}_i(\square) = e^{\mathrm{i}\Sigma_\square\tau^3}, \qquad \Sigma_\square = \sum_{ij\in\partial\square}\delta_{ij}, \qquad \pm\alpha^f_\square = \Sigma_\square \pmod{2\pi}, \tag{S65}$$

with the bonds of $\partial\square$ taken counterclockwise and the sign that of $s_\square = \sin\Sigma_\square$: *the $f$ flux of an unpaired state is the circulation of its twists*.

*The vortex count.* With each twist taken in $(-\pi, \pi]$ in the sense in which its bond is traversed, the integer

$$N_\square = \frac{1}{2\pi}\Big(\Sigma_\square - \arg\,[\tilde{U}_i(\square)]_{11}\Big) \tag{S66}$$

is the lattice vorticity of the Kondo–Higgs condensate in the plaquette: in a gauge in which the $f$ links are $U(1)$ phases, $\delta_{ij}$ is the link phase plus the difference of the phases of $\Phi$ at the two ends, and $N_\square$ counts how often the phase of $\Phi$ winds around $\square$ relative to the links. It is gauge invariant and defined where the four frame links are unpaired, $|(\tilde{U}_{ij})_{12}| < 10^{-2}$. It is ambiguous where a twist lies at the branch cut, $\delta_{ij} = \pm\pi$: around a $2 \times 2$ puddle whose four internal twists are $\pi$ [Fig. S1(d)], taking each in $(-\pi, \pi]$ along the traversal gives $\Sigma_\square = 4\pi$ and $N_\square = 2$ for the central plaquette, while the other branch gives $N_\square = 0$. Twists of exactly 0 or $\pi$ are a $\mathbb{Z}_2$ sign texture of the frame links, whose $U(1)$ winding is not defined.

## C. The Lieb–Meissner mechanism

*Lieb's side.* For fermions hopping on a planar bipartite lattice at half filling, flux $\pi$ through every square plaquette minimizes the energy and, at any temperature, the free energy [13–15]. For a decoupled half-filled layer with hopping $t$, per site and for both spins at $T = 0$,

$$E(0) = -\frac{16}{\pi^2}\, t = -1.6211\, t, \qquad E(\pi) = -2t \left\langle (\cos^2 k_x + \cos^2 k_y)^{1/2} \right\rangle_k = -1.9162\, t, \qquad E(0) - E(\pi) = 0.2950\, t, \tag{S67}$$

with $\langle \cdot \rangle_k$ the mean over the Brillouin zone. For $t_f = 0.3$, the main set, the gain is 0.0885 per site (0.074 for $t_f = 0.25$), several times the free-energy differences between the competing states near $p = 1/8$: at $(T, p) = (0.005, 1/8)$ and $\kappa_2 = 0$ the paired states and the best unpaired state lie within $1.36 \times 10^{-2}$ per site of one another in the main set (Sec. S5B). The theorem concerns $U(1)$ hopping phases on a decoupled layer; for $SU(2)$ links we checked two cases. Decoupled layers ($\Phi = B = 0$) started from random $SU(2)$ links on $2 \times 2$ cells end with flux $\pi$ on every plaquette of both layers. In FL, where $\Phi = 0$ but $B$ couples the two layers, the $f$ flux is $\pi$ in every labeled state (all 1,159 FL cells of the production diagrams at $\kappa_2 = 0$ and with pairing muted, and all 5,454 at $\kappa_2 > 0$, Sec. S5D), and the rung faces are at $\pi$, so that $f$ matches $g$, whose flux is $\pi$ (Secs. S1H, S5D). Once $\Phi \neq 0$ the $f$ layer is tied to the electrons, and its preference meets the Meissner effect.

*Meissner's side.* $\Phi$ carries both the $f$ gauge index and electric charge. Once it condenses, it binds the $f$ spinons to the electrons, whose band carries no gauge flux, and flux through an $f$ plaquette with $\Phi \neq 0$ at its corners must twist the Kondo faces of its bonds or, by statement (i) below, turn them partly into pairing. A twist is a Peierls phase on the $f$-mediated electron hopping $\frac{t_f}{4}|\Phi_i||\Phi_j| \cos \beta_{ij}$, so its cost grows with $|\Phi_i||\Phi_j|$: it is the London energy of the Kondo–Higgs condensate, generated by the fermions rather than put in as a stiffness. The flux is expelled, as a magnetic field is expelled from a superconductor.

*Uniform flux needs pairing, and unpaired flux needs a density wave. Let $\Phi_i \neq 0$ on every site. (i) If the frame links are translation invariant, $\tilde{U}_{i,i+\hat{x}} = \tilde{U}_x$ and $\tilde{U}_{i,i+\hat{y}} = \tilde{U}_y$ for every $i$, the $f$ flux is uniform and is the angle of the group commutator $\tilde{U}_x \tilde{U}_y \tilde{U}_x^{-1} \tilde{U}_y^{-1}$; it is nonzero only if $\tilde{U}_x$ and $\tilde{U}_y$ do not commute, which requires a pairing angle $\beta \neq 0$ on at least one of them. (ii) An unpaired state whose neutral gauge-invariant quantities are translation invariant has zero $f$ flux on every plaquette.* Proof: (i) With uniform frame links, Eq. (S64) reads

$$\tilde{U}(\square) = \tilde{U}_x \tilde{U}_y \tilde{U}_x^{-1} \tilde{U}_y^{-1}. \tag{S68}$$

It equals $\mathbf{1}$, and the flux vanishes, exactly when the two links commute. Unpaired links are diagonal and commute with each other, so a nonzero uniform flux requires a frame link with an off-diagonal entry: pairing carried by $\Phi$. (ii) The twists are neutral, and a translation that acts together with an electromagnetic phase leaves them unchanged. If they are translation invariant, Eq. (S65) gives $\Sigma_\square = \delta_x + \delta_y - \delta_x - \delta_y = 0$ on every plaquette.

*The d-wave superconductor.* The uniform $d$-SC is the example of (i). If it keeps time reversal, and the rotation $C_4$ combined with the electromagnetic phase $\pi/2$, its twists are 0 or $\pi$ and its pairing parts carry the $d$-wave sign. For zero twist and after a global phase, $\mathrm{i}\tilde{U}_x = \cos\beta\, \tau^3 + \sin\beta\, \tau^1$ and $\mathrm{i}\tilde{U}_y = \cos\beta\, \tau^3 - \sin\beta\, \tau^1$, and

$$\tilde{U}(\square) = \cos 4\beta - \mathrm{i} \sin 4\beta\, \tau^2, \qquad \alpha^f_\square = 4\beta \quad \left(\beta \leq \tfrac{\pi}{4}\right), \qquad s_\square = 0, \quad c_\square = \sin 4\beta; \tag{S69}$$

a twist of $\pi$ gives the same angle. The flux lies across the charge axis and is carried entirely by the pair amplitude. At given $\beta$ the $d$-wave sign maximizes it, while equal pairing parts on the two axes (extended $s$-wave, $\tilde{U}_x = \tilde{U}_y$) enclose none. The flux $4\beta$ is the gauge-invariant form of the staggered flux $\pm 4\beta$ that the $d$-wave state shows in a fixed gauge [9, 29, 30]. As illustrations: in the main set at $(T, p) = (0.03, 0.12)$ the $d$-SC carries $\alpha^f_\square = 0.26\pi$ at $\kappa_2 = 0.001$, so $\beta = 11.7^\circ$, and at $\kappa_2 = 0.004$ it lowers its flux to $0.11\pi$, $\beta = 4.8^\circ$; at $\kappa_2 = 0$, where it is the label at $(0.005, 0.35)$, it carries $0.84\pi$, $\beta = 38^\circ$ (Secs. S5D, S5E).

*Time reversal quantizes the flux of unpaired states. An unpaired state that keeps time reversal has $\alpha^f_\square \in \{0, \pi\}$ on every plaquette whose corners carry $\Phi \neq 0$.* Proof: time reversal maps $\mathrm{i}\tilde{U}_{ij}$ to its complex conjugate, hence $\delta_{ij} \to -\delta_{ij}$ on the diagonal frame links of an unpaired state; the electromagnetic phase that may accompany it acts on diagonal links trivially. Keeping time reversal therefore requires $\delta_{ij} = -\delta_{ij} \pmod{2\pi}$, every twist is 0 or $\pi$, and by Eq. (S65) every flux is 0 or $\pi$. Conversely, intermediate flux in an unpaired state breaks time reversal. Then $s_\square = \pm \sin \alpha^f_\square \neq 0$ is a neutral invariant odd under time reversal, which generically comes with electric currents; in every stored unpaired state with intermediate flux the folded current (Sec. S4E) circulates in the sense of $s_\square$ around 79–100% of the plaquettes with $|s_\square| \geq 0.05$. The $\mathrm{FL}^* + 2\text{-DW(j)}$, with uniform $\alpha^f_\square$ ($0.40\pi$ in the state of Table S9) and $s_\square$ alternating along one axis, and the crystals with currents, with intermediate flux on the rims of their puddles, are the examples (Sec. S5D).

*The mechanism.* Together:

> *Where the Kondo–Higgs field is condensed, a translation-invariant state can hold $f$ flux only through pairing, and an unpaired state only by breaking translation symmetry. If the unpaired state keeps time reversal, its flux comes in quanta of $\pi$; if it breaks time reversal, intermediate flux can enter, odd under time reversal like the flux of a loop current.*

Energetically, the quanta bind to places where $|\Phi|$ is weak (Sec. S3D), and in every stored unpaired state the intermediate flux comes with circulating currents. This is the Lieb–Meissner mechanism for intertwined orders: the frustration between Lieb's $\pi$ flux and its expulsion by $\Phi$ is relieved either by pairing ($d$-SC, $\mathrm{SC}^*$, $2\text{-PDW}^*$) or by breaking translation (crystals of hole puddles, current density waves). The argument uses only $\Phi \neq 0$ at the corners of the plaquettes and holds for any field configuration; which route wins is a question of energy, which the calculations of Sec. S5 decide.

*Across the rung faces.* The same holds for the $g$ layer once $B$ condenses. In an unpaired state with both condensates every $f$ and $g$ link commutes with $\tau^3$ in the unitary gauge $\Phi_i \propto B_i \propto \mathbf{1}$, so a translation-invariant one would have zero flux in both layers, and the $g$ layer would lose its Lieb gain, $0.295\,t_g$ per site for a decoupled layer. Accordingly, every unpaired state with both condensates found so far is modulated ($\mathrm{FL} + n\text{-DW}$, Sec. S4D); the uniform unpaired state with $B \neq 0$ is the FL, with $\Phi = 0$; and the uniform state with both condensates is paired: the $d$-SC, whose mismatch is shared among the $f$ plaquettes, the rung faces and, slightly, the $g$ plaquettes (Table S3; numbers in Sec. S5D).

## D. Where the flux enters: flux lattices

*Weak $|\Phi|$ is where flux is cheap.* At a given flux the twists are cheapest where $|\Phi_i||\Phi_j|$ is small, as in the core of a vortex. Since $|\Phi_i|^2$ follows the local electron density (Sec. S1G), these are the hole-rich sites. In the brick drawn in the main text [$(T, p) = (0.06, 0.13)$, $\kappa_2 = 0.004$; an unpaired state, the same at every $\kappa_2$; Table S9], the plaquettes with $\alpha^f_\square > \pi/2$ have a mean corner amplitude $|\Phi| = 2.36$, against 2.59 for the others.

*Hole puddles that keep time reversal.* In the crystals that keep time reversal the mechanism takes its simplest form [Fig. S1(d)]. Each $2 \times 2$ hole puddle reverses the four frame links inside it ($\delta_{ij} = \pi$ where $|\Phi|$ is weakest), which by Eq. (S65) puts flux $\pi$ on the four plaquettes that share one bond with the puddle and none inside. In the brick drawn in the main text [$(T, p) = (0.06, 0.13)$, $\kappa_2 = 0.004$, on an $8 \times 8$ cell; as a state with $B = 0$ it depends on $t_f$ and $J_K$ only], flux $\pi$ sits on 16 of the 64 plaquettes, four around each of the four puddles, and zero on the others, to $3.4 \times 10^{-5}\pi$, with $|\Phi| = 2.05$ on the puddle sites against 2.67–2.73 between them. Near 1/8 the crystals hold one puddle per about two doped holes: 2.0 in the brick at $p = 1/8$ and 2.1 in the one at 0.13. In these bricks about 1.24 of the holes sit on the four sites of a puddle and the rest in the depleted halo around it; we interpret the pair as one emptied localized level per spin. The puddles therefore lie about $\sqrt{2/p}$ apart, four lattice spacings at $p = 1/8$, where they form the brick, one puddle per 16 sites. The same counting gives the mean flux of a crystal,

$$\langle \alpha^f_\square \rangle / \pi \approx 4 \times \frac{p}{2} = 2p, \tag{S70}$$

four plaquettes of flux $\pi$ for each puddle and $p/2$ puddles per site; Sec. S5D tests it. At larger doping the $8 \times 8$ cell still holds four puddles, with 3.2 holes each in the pairing-muted crystals drawn at $p = 0.20$, and their mean flux, $\langle \alpha^f_\square \rangle / \pi = 0.33\text{–}0.34$, lies below $2p = 0.40$.

*Why quanta of $\pi$.* A heuristic reason why the flux gathers into quanta of $\pi$ is that the energy of a free half-filled layer at uniform flux lies above the straight line between zero and $\pi$ flux (we checked fluxes $2\pi P/Q$ with $Q \leq 16$): plaquette by plaquette, quanta of $\pi$ gain more than the same flux spread out. It is only a heuristic, since the energy of a flux lattice is not a sum over plaquettes. The holes bound to the puddles keep the quanta apart.

TABLE S5. The routes of the $f$ flux. Where $\Phi \neq 0$ at the corners of the plaquettes, the statements of Sec. S3C leave the routes listed here; where $\Phi = 0$ the $f$ layer keeps the flux $\pi$ of Lieb's theorem. For each route: what carries the flux, the parts $s_\square$ and $c_\square$ of the holonomy in the frame of $\Phi$ [Eq. (S59)], what the state breaks besides the gauge symmetry, the type of flux lattice (Sec. S3A; thresholds in Sec. S4D), and the phases that take it. $\mathcal{T}$: time reversal. The fluxes of every phase, with those of the $g$ layer and of the rung faces, are listed in Table S3.

| route | flux carried by | $s_\square$, $c_\square$ | broken | flux lattice | phases |
| --- | --- | --- | --- | --- | --- |
| Meissner | nothing: $\alpha^f_\square = 0$ | 0, 0 | nothing; with bond currents, $\mathcal{T}$, inversion and $C_4$ | none | $\mathrm{FL}^*$, with or without bond currents |
| pairing, uniform | frame links that do not commute: a pair amplitude | $s_\square = 0$ if $\mathcal{T}$ is kept; $c_\square \neq 0$ | $U(1)_{\mathrm{em}}$ | none | $d$-SC ($\alpha^f_\square = 4\beta$), $\mathrm{SC}^*$ |
| pairing, modulated | a pair amplitude | both, depending on the corner | $U(1)_{\mathrm{em}}$, translation, $\mathcal{T}$ | type 2 where the pattern exceeds the threshold (in the $d$-SC + 2-PDW, $\lvert s_\square\rvert$ up to 0.22) | 2-$\mathrm{PDW}^*$, $d$-SC + 2-PDW |
| quanta of $\pi$ | reversed frame links around weak-$\lvert\Phi\rvert$ puddles | 0, 0 | translation | type 1 | crystals without currents, such as the $\mathrm{FL}^*$ + brick of Sec. S3D |
| circulation | twists of intermediate circulation, with currents | $s_\square = \pm \sin \alpha^f_\square$, $c_\square = 0$ | translation, $\mathcal{T}$ | type 2 (and 1) | $\mathrm{FL}^*$ + 2-DW(j); crystals with currents |

*Crystals with currents.* Many stored crystals break time reversal with weak bond currents. Their twists then move off 0 and $\pi$, and the flux on the rims of the puddles becomes intermediate. In the pairing-muted brick at $(T, p) = (0.03, 0.20)$, drawn in Fig. S6, 48 of the 64 plaquettes of its $8 \times 8$ cell carry intermediate flux, 16 of them, four per puddle, above $\pi/2$, and deviate from 0 and $\pi$ by up to $0.37\pi$; the other 16 carry none. $|s_\square|$ reaches 0.92 and the folded currents $1.1 \times 10^{-2}$; the mean flux is $\langle \alpha^f_\square \rangle/\pi = 0.334$, against $2p = 0.40$.

*Flux lattices, not vortex lattices.* The crystals resemble the Abrikosov lattice of a type-II superconductor [31], where flux enters as vortices, around which the phase of the condensate winds by $2\pi$ and in whose cores the condensate vanishes. Here $|\Phi|$ is depressed in the puddles but stays finite on every site (2.05 against 2.67–2.73 in the brick drawn in the main text). In the crystals that keep time reversal the $\pi$ flux is carried by reversed frame links, a $\mathbb{Z}_2$ sign texture without a well-defined winding of the phase of $\Phi$: there the vortex count (S66) is ambiguous and says nothing. The flux quantum is $\pi$, the center element $-\mathbf{1}$ of $SU(2)$, and each quantum is pinned by the holes it binds. An $h/2e$ vortex of a superconductor whose fundamental Higgs field carries charge $e$ binds the same center flux, with a half winding of the Higgs phase and a supercurrent; the flux quanta here sit in an unpaired state, with no supercurrent and no well-defined winding. They are lattices of flux bound to depressions of $|\Phi|$, not the vortices of a superconductor, such as those dressed with charge order in the thermal lattice gauge theory of Ref. [17].

## E. The $\kappa_2$ term, and the routes of the flux

*The $\kappa_2$ term in this language.* By Eq. (S25), the probe $H_2 = \kappa_2 \sum_{\langle ij \rangle} |\Phi_i|^2 |\Phi_j|^2 \sin^2 \beta_{ij}$ prices exactly the pairing parts of the frame links, which a uniform flux requires [statement (i) above], and vanishes on every unpaired state: it raises the pairing route to the flux and leaves the route through broken translation untouched. Its cost per unit $\kappa_2$ differs widely between the paired states: in the main set at $(T, p) = (0.03, 0.12)$ the slopes of their free energies in $\kappa_2$ over the first step are 17.9 for the 2-$\mathrm{PDW}^*$, 8.2 for the $d$-SC + 2-PDW and 6.0 for the $d$-SC. Its costs and the states it produces are in Sec. S5E.

*The bookkeeping.* Table S5 lists the routes, and Table S3 how each phase disposes of the flux. In every phase without $B$ the $g$ layer is decoupled and sits at flux $\pi$, as Lieb's theorem requires. Where $B$ condenses, the rung faces tie the two layers together: in FL both carry $\pi$; in the $d$-SC the $f$ flux is intermediate, and the mismatch is shared with the rung faces and, by a few percent at most, with the $g$ plaquettes. The unpaired states with both condensates, FL + $n$-DW, must take the route through translation in both layers. Section S5D gives the numbers over all stored states.

# S4. METHOD

This section states how the phase diagrams are computed (Secs. S4A and S4B), how they are read (Sec. S4C), how a converged state is labeled (Sec. S4D), how the observables of the main text are defined, among them the electron spectral function of Fig. 3(c) (Sec. S4E), and how the code was checked (Sec. S4F). It describes the protocol by which the diagrams of this paper were computed: restricted families of states at three coupling sets, joined point by point, with checks with every field free at selected points of the main set (Sec. S5A). Units are those of Sec. S1.

## A. The saddle-point free energy

*Fermions in static fields.* At the saddle point (Sec. S1E) the Higgs fields, the links and the multipliers are static and classical, and the fermions occupy the thermal Gaussian (Hartree–Fock–Bogoliubov) state of the quadratic Hamiltonian (S9). With $\Psi_{xi} = (x_{i\uparrow}, x^\dagger_{i\downarrow})^T$ the first column of $X_i$ ($x = c, f, g$) and $\Psi_i = (\Psi_{ci}, \Psi_{fi}, \Psi_{gi})^T$, the trace identities (S2) and (S4), which have no ordering constants, give

$$H = \sum_i \Psi_i^\dagger h_{ii} \Psi_i + \sum_{i,\boldsymbol{r}} \big( \Psi_i^\dagger h_{i,i+\boldsymbol{r}} \Psi_{i+\boldsymbol{r}} + \text{h.c.} \big) + \sum_i \Big( \frac{\det \Phi_i}{J_K} + \frac{\det B_i}{J_\perp} \Big), \tag{S71}$$

$$h_{ii} = \begin{pmatrix} -\mu_c \tau^3 & -\frac{\mathrm{i}}{2} \Phi_i^\dagger & 0 \\ \frac{\mathrm{i}}{2} \Phi_i & \boldsymbol{\lambda}_{fi} \cdot \boldsymbol{\tau} & -\frac{\mathrm{i}}{2} B_i^\dagger \\ 0 & \frac{\mathrm{i}}{2} B_i & \boldsymbol{\lambda}_{gi} \cdot \boldsymbol{\tau} \end{pmatrix}, \qquad h_{i,i+\hat{\mu}} = \begin{pmatrix} -t_c \tau^3 & 0 & 0 \\ 0 & \mathrm{i} t_f U^f_{i,i+\hat{\mu}} & 0 \\ 0 & 0 & \mathrm{i} t_g U^g_{i,i+\hat{\mu}} \end{pmatrix}; \tag{S72}$$

the diagonal and distance-2 bonds carry $-t_{c1}\tau^3$ and $-t_{c2}\tau^3$ in the electron entry alone. For a cell of $N_s$ sites repeated periodically, Eq. (S71) defines a $6N_s \times 6N_s$ Bloch matrix $h(k)$ with eigenvalues $E_{nk}$; $H_2$, which contains no fermion operator, is added to the free energy as it stands.

*The functional.* At doping $p$ and temperature $T$ the free energy per site is

$$\mathcal{F}(p, T) = \min_x \max_{\mu_c, \boldsymbol{\lambda}} \mathcal{F}[x; \mu_c, \boldsymbol{\lambda}], \qquad x = (\Phi, B, U^f, U^g), \tag{S73}$$

$$\mathcal{F}[x; \mu_c, \boldsymbol{\lambda}] = \frac{1}{N_s} \sum_i \Big( \frac{\det \Phi_i}{J_K} + \frac{\det B_i}{J_\perp} \Big) + \frac{H_2}{N_s} - \frac{T}{N_s N_k} \sum_k \sum_{n=1}^{6N_s} \ln\big( 1 + e^{-E_{nk}/T} \big) + \mu_c \, (n_c - 1), \tag{S74}$$

with $N_k$ Bloch momenta, $n_c = 1 - p$, and $H_2$ of Eq. (S23) summed over the nearest bonds of the cell: this is Eq. (S48) with the $\kappa_2$ term. The logarithm is the exact grand potential of the quadratic form, whose six components per site are independent fermion modes; the last term turns it into the free energy at the mean density $n_c$, its $-1$ compensating the constant in $-\mu_c \Psi^\dagger_{ci} \tau^3 \Psi_{ci} = -\mu_c (n_{ci} - 1)$.

*Constraints.* The multipliers enter $h(k)$ linearly, so $\mathcal{F}$ is concave in them, and its maximum imposes

$$\big\langle \Psi^\dagger_{\ell i} \tau^a \Psi_{\ell i} \big\rangle = 0 \quad (\ell = f, g;\ a = 1, 2, 3;\ \text{every } i), \qquad \frac{1}{N_s} \sum_i \langle n_{ci} \rangle = 1 - p : \tag{S75}$$

the Gauss laws of $SU(2)_f \times SU(2)_g$ on average, site by site (one spinon per site, $a = 3$; no on-site spinon pair, $a = 1, 2$), and the mean electron density. There is one $\mu_c$ per cell, so the local density is free: density waves are allowed, and so is phase separation within a cell. At $\kappa_2 = 0$ stationarity makes $\Phi_i$ the on-site hybridization and singlet pairing of $c$ and $f$, Eq. (S45), and likewise $B_i$; a link of fixed modulus is stationary when parallel or antiparallel to the spinon bond expectation value (Sec. S2C; antiparallel, with overlap $-1.00000000$, in the stored states checked), so the links are self-consistent in direction only.

*Multipliers.* For given fields the multipliers are found by Newton's method on the concave dual, whose gradient is the residual of Eq. (S75) and whose Hessian is minus the static susceptibility of the constraint operators. Each Newton step is solved by conjugate gradients, with Hessian–vector products built from the eigenvectors of $h(k)$ and the Lindhard kernel, preconditioned by a dense Hessian that is computed once and rebuilt only when the preconditioned solve fails to converge within 30 products; on cells of fewer than 16 sites the dense Hessian is used directly. The multipliers are solved at every evaluation of $\mathcal{F}$, to a residual below $10^{-11}$ per site at every recorded state. The dense Hessian limits the size of the cells (Sec. S4B).

*Fields.* The fields are minimized by the limited-memory Broyden–Fletcher–Goldfarb–Shanno quasi-Newton method of the SciPy library, with 30 stored corrections, a tolerance of $10^{-8}$ per site on the largest component of the gradient, a tolerance of $10^{-14}$ on the relative decrease of $\mathcal{F}$ per iteration, and at most 6,000 iterations (24,000 evaluations). The gradient comes from the Hellmann–Feynman theorem at the solved multipliers, where their response drops out because $\mathcal{F}$ is stationary in them, plus the analytic gradient of $H_2$. Each Higgs field enters through its four real quaternion components, Eq. (S7), and each link through a real four-vector $u$, with $U = (u_0 + \mathrm{i}\boldsymbol{u} \cdot \boldsymbol{\tau})/|u|$, so the minimization is unconstrained. No gauge is fixed: the gauge redundancy appears as flat directions of $\mathcal{F}$, and every quantity we report is gauge invariant.

*What the functional leaves out.* Spin rotation symmetry is exact for every field configuration, so no state carries a magnetic moment, a spin-density wave or triplet pairing (Sec. S1B). The Kondo and rung exchanges are decoupled in their spin-singlet channels alone, which within spin-singlet states relabels $(J_K, J_\perp)$ by a common factor, the links have fixed moduli, and the saddle point is static (Sec. S2); the band and the mean density are fixed, and there is no long-range Coulomb repulsion. Section S5L lists what each of these affects.

## B. Restricted families, grids and joins

*Why restricted families.* On a cell that can hold two phases, a saddle point at fixed mean density can turn a first-order boundary into a texture of the two phases inside the cell. Searches with every field free on $8 \times 8$ cells (Sec. S5K) end in such irregular states near many boundaries, and their free energy depends on how the cell happens to fit the two phases. The diagrams of this paper therefore take, at every point, the lowest state of several restricted families of states, each of which holds one class of regular states and is searched with many starts; the states with every field free are computed at selected points and reported beside the labels, not in them (Sec. S5K). The price is stated in each family's description: a family cannot find a state outside it.

*Momentum mesh.* For an $L_x \times L_y$ cell the momenta are $k = 2\pi(m_x + \frac{1}{2}, m_y + \frac{1}{2})/48$ with integers $0 \le m_x < 48/L_x$ and $0 \le m_y < 48/L_y$, so that $N_s N_k = 48^2$: every minimization of the diagrams is a $48 \times 48$ torus with antiperiodic boundary conditions ($8 \times 6$ and $12 \times 12$ cells included). Two errors of this mesh are corrected in closed form: a state with $B = 0$ (root-mean-square $|B_i| < 10^{-3}$) receives the correction $\mathcal{F}_g(768^2) - \mathcal{F}_g(48^2)$ of its decoupled $\pi$-flux $g$ layer, and an FL with $\Phi = 0$ (root-mean-square $|\Phi_i| < 10^{-3}$) that of its free electrons against a $2048 \times 2048$ mesh. What remains sets the resolution of Sec. S4C. A converged unpaired state carries no net current on an infinite mesh; the small net currents of the $48 \times 48$ mesh are errors of the mesh. At the 17 $\mathrm{FL}^*$ points of Fig. 3(a) of the main text minimized again on finer meshes they are below $3.1 \times 10^{-8}$, and the bond currents of the $\mathrm{FL}^*$ there do not change on meshes up to $384 \times 384$ (Sec. S5G).

*The families.* In every family the functional is that of Sec. S4A, on the $48 \times 48$ mesh.

- *F2: every field free on $1 \times 1$ and $2 \times 2$ cells.* At every point the reference states are computed afresh: the uniform $\mathrm{FL}^*$ with and without bond currents; the metal with $\Phi = 0$; the uniform $d$-SC, also from two strong starts ($|\Phi| : |B| = 4 : 3$ and $4 : 5$); the uniform $\mathrm{SC}^*$; two pair-density waves with $B = 0$, with $SU(2)$ and with $U(1)$ links; a $2 \times 2$ state with both condensates; and the staggered-flux state. The $g$ links are free in the four competitors with $B$ (the two $d$-SC starts, the $2 \times 2$ state and the staggered state) and frozen at $\pi$ flux elsewhere, which is exact where $B = 0$. Each competitor is followed along the rows of the grid, every point warm-started from its neighbor. F2 holds the $d$-SC, FL, $d$-SC + 2-PDW, the $\text{2-PDW}^*$ and every state of period at most 2.

- *The d-SC re-trace.* At every $\kappa_2$ the $d$-SC branch is followed along each row once more, from every stored $d$-SC of the row in both directions; a state replaces the stored one if it is more than $10^{-9}$ lower, and the passes are repeated until one adds nothing.

- *F1n: $B = 0$ on $8 \times 8$, unpaired.* $B \equiv 0$, the $g$ links frozen at $\pi$ flux, $\Phi$ and the $f$ links free on every site and bond, the pairing parts masked. With $B = 0$ the $g$ layer decouples into a closed-form constant $\mathcal{F}_g(t_g, T)$, and $J_\perp$ drops out, since it enters only through $\det B/J_\perp$; $\kappa_2$ vanishes on unpaired states. F1n therefore depends on $(t_f, J_K)$ alone and is computed once for each of the pairs $(0.3, 7)$, $(0.25, 6)$ and $(0.25, 7)$, with $t_g$ entering exactly through $\mathcal{F}_g$. It holds the uniform $\mathrm{FL}^*$ and the crystals of hole puddles ($\mathrm{FL}^* + n$-DW). Its starts at each point are regular packings of the puddle composite (below), random starts, and the crystal chains of earlier searches, continued in temperature until they melt; every start is followed as a chain in $T$, with fresh starts at $T = 0.005$ and $0.105$.

- *F1p: $B = 0$ on $8 \times 8$, paired.* The same restriction with the pairing parts free. It does not depend on $J_\perp$ but does depend on $\kappa_2$. It holds the $\mathrm{SC}^*$, the $\text{2-PDW}^*$ and the paired crystals. At the anchors $\kappa_2 = 0.0025$ and $0.005$ (and $0.006$ for the pair $(0.25, 6)$) each point receives three random starts, an analytic pair modulation of

period 4, the lowest stored crystal near the point and a regular packing, both with pairing noise of 0.05, the lowest reference state of the point and the 2-PDW$^*$ tiled onto the cell, and the crystal with the pairing of the SC$^*$ imprinted in phase (four of these at $T \geq 0.2$). At $\kappa_2 = 0$ the packing and the crystal with the SC$^*$ pairing are added to the stored $B = 0$ states of the earlier searches (below).

- *F1p walks in $\kappa_2$.* The other rungs are reached by walks in steps of $5 \times 10^{-4}$, each step minimized from the fields of the previous one, from at most six distinct paired minima per point of each anchor, upward and downward.

- *F3: larger cells, unpaired.* $12 \times 12$ cells with the square lattices of puddles $(4,0),(0,4)$, $(6,0),(3,3)$, $(4,0),(2,3)$ and $(6,0),(2,4)$, and $8 \times 6$ cells with $(4,0),(2,3)$ and $(8,0),(4,3)$, each at the grid dopings within 0.03 of its nominal one, on the rows up to $T = 0.09$ (and in the brick window of the refined grid below). These cells hold periods 3, 6 and 12, which $8 \times 8$ cannot; paired $12 \times 12$ cells are out of reach (the dense Hessian of the multipliers needs about 31 GB). F3 states never label a point and are not drawn; the points where one lies below the label are counted in Secs. S5C and S5F (64 points of Fig. 2(c) and 62 of Fig. 3(a) of the main text; at $\kappa_2 = 0$ none, but 136 lie below the best unpaired state, Sec. S5B).

- *Shared states.* Every $B = 0$ end state of the earlier searches with every field free at the couplings $(0.3, 1, 7, 7)$, $(0.25, 1, 6, 6)$ and $(0.25, 1.4, 7, 9)$ is exactly a state of F1n or F1p for the production set with the same $(t_f, J_K)$ and $t_g$ at the same $\kappa_2$, and enters as such. These include $16 \times 4$ and $4 \times 16$ cells at $(T, p) = (0.005, 0.125)$.

- *F2n: pairing muted on $2 \times 2$ cells.* For the pairing-muted diagrams, 17 starts on $2 \times 2$ cells with every pairing component masked (below); with F1n and the unpaired states of F2 they form the pairing-muted diagram, with which F3 is compared (it never labels).

No family holds a state with $B \neq 0$ and a period longer than 2: no $d$-SC + DW or FL + DW of long period. Such states are what the checks with every field free find, regular and irregular, at large doping (Sec. S5K). A family's minimum can be unstable in a direction the family excludes ($B$ for F1n and F1p, long periods for F2); the label is the lowest over the families, so such a state labels a point only if no family finds a lower one.

*Seeds of the crystals.* Every crystal found in the earlier searches is a packing of one composite: a $2 \times 2$ hole puddle whose four internal $f$ bonds carry phase $\pi$ (Sec. S3D). The packings on $8 \times 8$ were enumerated up to translations and the point group; with at least one site between puddles there are 1, 9, 24, 59 and 2 arrangements of $n = 1$–$5$ puddles and none for $n \geq 6$. The seeds of F1n use $n_0 - 1$, $n_0$ and $n_0 + 1$ puddles, $n_0 = \mathrm{round}(32p)$ (one puddle per two holes), two arrangements each, the most regular first, and the most regular touching arrangements for $n \geq 6$. Each seed builds the motif with $|\Phi| = 2.6$ outside the puddles and 2.0 on their sites, phase $\pi$ on the four internal bonds, and small noise.

*Pairing muted.* In F1n, F2n and the pairing-muted diagrams the components of $\Phi$ and $B$ that do not commute with $\tau^3$ ($a_1$, $a_2$ in Eq. (S7)) and the components $u_1$, $u_2$ of the $f$ and $g$ links are set to zero and kept there. Electric charge is then conserved, $(M_{ij})_{12} = 0$ and $H_2 = 0$, so the pairing-muted diagram holds at every $\kappa_2$. Where $\Phi \neq 0$ this restriction is the set of unpaired states in a fixed gauge (Sec. S3B). Where $\Phi = 0$, electric charge does not act on the spinons, and an unpaired state may have neutral links that are not collinear; the restriction excludes them, which is no loss in the uniform FL, at flux $\pi$, but biases states where $\Phi$ vanishes on part of the cell. Every pairing-muted state is also a candidate of the paired diagrams, so the gain of a paired diagram over its pairing-muted one is never negative.

*Continuation in $\kappa_2$.* $H_2$ contains no fermion operator, so at fixed fields the multipliers do not depend on $\kappa_2$, and with $\mathcal{F}[x; \kappa_2]$ the maximum over the multipliers at fixed $x$, exactly,

$$\mathcal{F}[x; \kappa_2'] = \mathcal{F}[x; \kappa_2] + (\kappa_2' - \kappa_2)\, \mathcal{Q}_2(x), \qquad \mathcal{Q}_2(x) = \frac{1}{N_s} \sum_{\langle ij \rangle} \left| (M_{ij})_{12} \right|^2 \geq 0. \tag{S76}$$

An unpaired state has $\mathcal{Q}_2 = 0$, so its free energy is the same at every $\kappa_2$; a paired minimum lies on a branch with $d\mathcal{F}/d\kappa_2 = \mathcal{Q}_2$, and the lowest $\mathcal{F}(\kappa_2)$, a minimum of linear functions, is concave. F2 is computed at every rung; the paired $8 \times 8$ states are computed at the anchors and carried to the other rungs by the walks. A paired state that is a local minimum only between the anchors, and is reached from neither, can be missed.

*Grid.* Every diagram has the coarse grid of 406 points, 14 temperatures and 29 dopings,

$$\begin{gathered} T \in \{0.005;\ 0.015, 0.030, \ldots, 0.105;\ 0.12, 0.14, 0.16, 0.2, 0.25, 0.3\}, \\ p \in \{0.01;\ 0.02, 0.04, \ldots, 0.50;\ 0.125, 0.145, 0.155\}. \end{gathered} \tag{S77}$$

F2, F2n and F1n cover all of it; F1p covers 288 of its points, fewer at high $p$ and $T$. For the main set $(0.3, 1, 7, 7.2)$ at $\kappa_2 = 0$, 0.001 and 0.004 the grid is refined to 25 temperatures (the rows above and 0.0225, 0.0375, 0.0525, 0.0675,

0.0825, 0.0975, 0.1125, 0.13, 0.15, 0.18 and 0.225) and dopings in steps of 0.01, with steps of 0.005 within 0.0125 of every first-order boundary of the coarse diagram; at $\kappa_2 = 0.004$ the window $p = 0.12$–$0.20$, $T \leq 0.12$ around the brick is added in steps of 0.005, and the dopings 0.005–0.035 on the rows up to 0.045. These diagrams have 1,448, 1,434 and 1,499 points. At the new points F2 (with the re-trace), F1n (with regular seeds at $p = 0.06$–$0.28$) and, in the brick window, F3 are computed; F1p is computed at 20 points of the brick window at $\kappa_2 = 0.004$ only, so the paired $8 \times 8$ family is absent from most new points (Sec. S5A).

*Acceptance.* Records of F2, F1n and F3 are accepted with a largest gradient component of at most $10^{-6}$ per site on $1 \times 1$ and $2 \times 2$ cells, and $10^{-7}$ with a constraint residual of at most $10^{-10}$ on larger cells; F2n with $10^{-6}$ and a residual of $10^{-7}$, its pairing exactly zero. F1p records need a gradient of at most $10^{-8}$ and a residual of $10^{-11}$, link four-vectors with norms between 0.1 and 10, and pass an audit that evaluates them again from their stored fields. Two end states are the same if their gauge-invariant fields agree up to a lattice operation, time reversal and an electromagnetic phase; a lowest state reached by a single start is flagged.

*The join.* At every point the accepted records of all families are pooled, with the corrections of the momentum mesh, and the lowest record of each category is kept; records of one category within $10^{-7}$ of each other are merged, keeping the smallest cell. The label of the point is the lowest state at fixed mean density. The paper uses the *regular* variant of the join, which refuses irregular $8 \times 8$ states. A state is regular if every map of it (the density, $|\Phi_i|$, $|B_i|$ and the fluxes) varies by less than $10^{-3}$ over the cell, or if a group $G$ of translations of the cell leaves $|\Phi_i|$ and $\alpha^f_\square$ invariant, and the holonomy part $s_\square$ invariant up to a character, to a relative residual below 0.1, with $|G|$ at least 2, at least the number of hole puddles and at least the number of puddle sites divided by 8. The *standard* variant keeps the irregular states; the points where the two differ are listed in Sec. S5H.

*Textures inside the cell.* A lowest state whose $8 \times 8$ cell splits into a hole-rich and a hole-poor region, each with a site in its interior, with a density contrast above $\Delta n^* = 0.34$, would be read as two phases and its point shaded. The threshold was fixed before the diagrams were built. No point's lowest state is such a candidate (Sec. S5A), so nothing is shaded.

*Checks with every field free.* At 132 points of the main set the search with every field free on $8 \times 8$ cells of the earlier calculations was run. The points are: those where the lowest state of another phase class lies within $5 \times 10^{-4}$ of the label across a first-order boundary (pairs that are continuously connected, such as $d$-SC and $d$-SC + 2-PDW, not counted); at $\kappa_2 = 0.004$, those where a state of the earlier unrestricted runs at $(0.3, 1, 7, 7)$, carried to $J_\perp = 7.2$, lay below the label; and the window $p = 0.125$–$0.14$, $T = 0.03$–$0.06$ around the brick. Each point receives at least 16 starts, every random choice fixed by the name of the task ($\xi$ an independent standard normal variable): (i) six random starts, with Haar-random $f$ and $g$ links and $\Phi_i$, $B_i$ with directions uniform on the three-sphere of real quaternions and amplitudes $|\Phi|(1 + 0.2\xi_i)$ and $|B|(1 + 0.2\xi_i)$, three with $(|\Phi|, |B|) = (2, 1)$ and three with $(4, 3)$; (ii) pair modulations of period 4 and 8 along $x$, with a random phase and $B = 0$, plus noise of 0.01 on every component; a current-carrying $\mathrm{FL}^*$ modulated with period 4; and a strong $d$-SC at $(4, 3)$ with noise 0.01; (iii) the lowest reference state of the point tiled onto the cell, and the lowest one of another category, each with noise 0.02 on every real parameter (the directions odd under time reversal included); (iv) a stored crystal with pairing noise, with the $B$, the $g$ links and the pairing angles of the uniform $d$-SC imprinted in phase and in antiphase, and the $d$-SC with the crystal's $|\Phi|$ profile imprinted, which approach a paired crystal from the paired side; (v) random starts at $(3, 2)$ up to 16 where a reference is missing. Records are accepted as F1p records are. Unlike the earlier calculations, these runs had no refinement, no restarts from perturbations and no long cells. A point is marked where the lowest unrestricted state that is regular (by the rule of the join) and single-phase (by the texture test) lies more than $10^{-7}$ below the label; irregular lower states are counted but not marked.

*A finer mesh at close points.* For the main set, at $\kappa_2 = 0$, 0.001 and 0.004 and in the pairing-muted diagram, the points where the label and the lowest state of another category lie within $2 \times 10^{-4}$ (in either variant of the join; continuously connected pairs excepted) were evaluated again on a $96 \times 96$ mesh, together with the column $p = 1/8$ at every $T \leq 0.0675$ and the window $p = 0.12$–$0.145$, $T = 0.03$–$0.06$ at $\kappa_2 = 0.004$: 344 points. At each point every category within $10^{-3}$ of the label enters through its lowest records, 2,170 states in all. Each state's functional is rebuilt on the finer mesh with its fields held fixed and its multipliers solved again, and the two closed-form corrections above are recomputed for that mesh; every state first reproduces its stored $48 \times 48$ free energy exactly. A point takes $96 \times 96$ values only if every category within $10^{-3}$ of its label has one, so no comparison mixes the two meshes, and a lead below $10^{-5}$ on the finer mesh counts as undecided. This rule was fixed before the evaluation, and the figures keep their $48 \times 48$ labels, except at nine cells of the lowest row at low doping, where a continuously connected pair decides the label: there the states were also minimized again on the finer mesh, the modulated label relaxes into the uniform $d$-SC, and the figures draw the $d$-SC (Sec. S5F). Biases: the fields are not minimized again on the finer mesh (in earlier tests fixed-field values reproduced minimized ones to $2.5 \times 10^{-6}$); $96 \times 96$ is not the converged limit for metallic states (in an earlier benchmark a metal's free energy still changed by $4.5 \times 10^{-5}$ between $96 \times 96$ and $192 \times 192$); and points farther than $2 \times 10^{-4}$ from a boundary were not evaluated again. The shifts from $48 \times 48$ to $96 \times 96$ of the states evaluated lie between $-5.2 \times 10^{-5}$ and $3.5 \times 10^{-5}$, so those of any two states differ by less than

$10^{-4}$, half of $2 \times 10^{-4}$: a point not evaluated again would need a relative shift more than twice as large to change its label. Results in Sec. S5F.

*Not done.* Apart from the 17 FL$^*$ points minimized again on meshes up to $384 \times 384$ to test their currents (Sec. S5G), the states at twelve points minimized again on $96 \times 96$ (Sec. S5F), and the uniform $d$-SC states recomputed on meshes up to $192 \times 192$ for their stiffness and gaps (Sec. S5M), no state of these diagrams was minimized on a finer mesh (the $96 \times 96$ check above otherwise holds the fields fixed), and no state was restarted from perturbations to test its local stability, so “metastable” in this Supplemental Material means only a converged stationary state that is not the lowest at its point; every margin of this paper is a $48 \times 48$ value unless it is stated as a $96 \times 96$ value. For the main set, the rungs $\kappa_2 = 0.0055$ and $0.006$ were computed but not joined, so the series of the main set ends at 0.005.

## C. Labels, resolution and transition temperatures

*Labels at fixed density.* Every point is labeled, and colored in the figures, by its lowest state at fixed mean density. No convex hull is taken and no two-phase window is drawn: where the label changes at a first-order boundary, a grand-canonical system without long-range Coulomb repulsion would separate into the two phases over some range of density, and a Coulomb repulsion would frustrate this into mesoscale domains [32]; neither is tracked here. Read with the lower convex hull of $\mathcal{F}(p)$ along each row, much more than the boundaries would give way to coexistence. With pairing muted, in the main set, 7 of the 82 crystal labels, all bricks at $p = 0.125$–$0.145$, lie on the hull, and 75 lie above it, by $1.0 \times 10^{-5}$ to $1.3 \times 10^{-2}$ (median $2.4 \times 10^{-3}$); at $T = 0.005$ the hull runs from FL$^*$ at $p = 0.04$ through the brick at $1/8$ to FL at $p = 0.36$. At $\kappa_2 = 0.004$, 13 of the 59 brick cells lie on the hull, all at $p = 0.125$–$0.145$, among them the column at $1/8$ for $T \leq 0.03$, which lies $5.8$–$8.3 \times 10^{-5}$ below the hull of the other states of its row; no paired label at $p > 0.17$ lies on it, since for $T \leq 0.045$ the hull runs straight from the $d$-SC at $p = 0.155$–$0.17$ to FL at $p = 0.37$. At $\kappa_2 = 0$ the corresponding stretch runs from the paired states at $p = 0.26$–$0.35$ to FL at $p = 0.41$–$0.46$ for $T \leq 0.105$. The diagrams are drawn on true axes, each point on the cell of its own row; the leftmost cell of each row reaches $p = 0$.

*Resolution.* Free-energy differences are read against a resolution $\eta_0$ that estimates the residual error of the $48 \times 48$ mesh in a difference of free energies after the corrections above: $\eta_0 = 6 \times 10^{-5}$ for $T \leq 0.015$, falling log-linearly to $10^{-5}$ at $T \geq 0.03$. A difference smaller than $\eta_0$ is undecided. A label whose margin over the next category is below $\eta_0$ is drawn but should be read as a tie.

*Leads.* The lead of a class $X$ of categories at a point is $s_X = \min_{c \notin X} \mathcal{F}_c - \min_{c \in X} \mathcal{F}_c$ at that point, positive where a member of $X$ is the label; a lead below $\eta_0$ in magnitude is undecided.

*Transition temperatures.* Let the window be the dopings $p = 0.10$–$0.155$ at which a crystal of period 4 or 8 is the label on some row $T \leq 0.14$. $T_X$ is the highest temperature at which a crystal is the label somewhere in the window; $T_c$ on the left (right) is the highest temperature at which a member of the $d$-SC class ($d$-SC or $d$-SC + 2-PDW) is the label at a doping below (above) every doping of the window. Each is quoted as the last such row and as the zero of the linear interpolation of the class’s best lead on that row and the next; shifting the leads by $\pm\eta_0$ brackets each zero. $T_X$ is not the melting temperature of the crystal at $p = 1/8$, $T_{\mathrm{CO}}(1/8)$, which we quote separately as the last row on which the crystal is the label there.

## D. Phase identification

*Higgs pattern.* A local gauge symmetry cannot break spontaneously [18]: “condensed” refers to the static saddle point, and every quantity used to classify a state is gauge invariant. Condensation is read from the root-mean-square amplitudes over the cell, $(N_s^{-1} \sum_i |\Phi_i|^2)^{1/2}$ and $(N_s^{-1} \sum_i |B_i|^2)^{1/2}$, with the threshold $10^{-3}$. The four Higgs patterns, $\Phi$ only, $\Phi$ and $B$, $B$ only, and neither, with the gauge group that each leaves unbroken and the names of their phases, are in Table S3; a state whose condensate vanishes on part of the cell is called mixed.

*Pairing.* The electrons are paired if a component of $\Delta_{ij} = \langle c_{i\uparrow} c_{j\downarrow} - c_{i\downarrow} c_{j\uparrow} \rangle$ on the nearest, diagonal or distance-2 bonds exceeds $10^{-4}$. Its uniform parts, $\Delta_d = \frac{1}{2}(\bar{\Delta}_x - \bar{\Delta}_y)$ and $\Delta_s = \frac{1}{2}(\bar{\Delta}_x + \bar{\Delta}_y)$ with $\bar{\Delta}_x$, $\bar{\Delta}_y$ the means over the nearest bonds of each direction, and its Fourier components at every momentum of the cell, with $Q$ and $-Q$ kept apart, separate uniform pairing from pair-density waves. With both condensates, uniform pairing makes a $d$-SC if its $d$-wave part exceeds $10^{-4}$ and dominates, and an SC otherwise (uniform pairing dominated by an extended-$s$ part); with $\Phi$ alone, uniform pairing of any form makes an SC$^*$. Pairing only at nonzero momenta makes a pair-density wave, named with its period (2-PDW$^*$ with $\Phi$ alone).

*Density waves and symmetries.* A density wave is a modulation of a gauge-invariant observable that breaks a lattice translation: of the electron density (threshold $10^{-3}$); of $\chi_{ij} = \sum_\sigma \langle c_{i\sigma}^\dagger c_{j\sigma} \rangle$ and the currents on the three kinds of bonds (currents $10^{-4}$); of the pairing, $|\Phi_i|$ and $|B_i|$; or of the Wilson loops of both layers, the quantities read in

the frame of $\Phi$ (Sec. S3A; the $g$ links also in the frame of $B$) and the Polyakov loops, the traced products of the links once around the cell ($10^{-2}$). A state keeps a lattice operation, or time reversal, if the operation maps every neutral invariant to itself and every charged one to itself up to one global electromagnetic phase; an accompanying gauge transformation makes the symmetry projective [7]. Since the Wilson loops of all closed loops determine the links up to gauge [27], the classifier tests the plaquettes, the $2 \times 1$ and $1 \times 2$ rectangles, and the products and commutators of the four plaquette loops based at each site.

*Names.* Names follow Sec. S1H; the classifier uses these thresholds. Crystals are told apart by the Fourier weights of their density: the brick has one axial period-4 weight of at least 0.02, the other at most 0.002, and an oblique one of at least 0.2 of the first ($C_4$ broken to $C_2$); the square 4-DW has both axial period-4 weights at least 0.02, within 10%; and the stripe has period 4 or 8 along one axis; an $8 \times 8$ crystal of period 8 is named $\mathrm{FL}^* + 8\text{-DW}$. The classifier names an unpaired state with $B \neq 0$ FL even where it is modulated and $\Phi$ is nonzero on part of the cell (an $\mathrm{FL} + n\text{-DW}$ or a mixed state); no label of the production diagrams is such a state (every labeled unpaired state has $\Phi$ or $B$ below its threshold), but some lower states of the checks with every field free are (Sec. S5K). A condensate or pairing of one of the two lowest states of a point that lies within a factor of 10 of its threshold is removed, the multipliers are solved again, and if $\mathcal{F}$ changes by at most $10^{-10}$ it does not count. A state within $10^{-7}$ of a simpler one (a crystal of the uniform $\mathrm{FL}^*$, a modulated $d$-SC of the uniform $d$-SC, a paired crystal with $B = 0$ of the $2\text{-PDW}^*$, the $\mathrm{SC}^*$, the $\mathrm{FL}^*$ or a crystal) is a copy of it.

## E. Observables

*Currents in the figures.* The electric currents of Eq. (S61) live on the nearest, diagonal and distance-2 bonds. For drawing they are folded onto the nearest bonds: each diagonal bond is replaced by its two two-step paths along nearest bonds, with half of its current on each, and each distance-2 bond by its straight two-step path. The folded currents have the same outflow at every site as the bond currents, and the folded current of a nearest bond is the total current through the dual edge that crosses it. Their mean over the cell, an error of the momentum mesh of at most $1.2 \times 10^{-3}$ at $T = 0.005$, is subtracted.

*Electron spectral function.* For a uniform unpaired state, on a $1 \times 1$ cell in the gauge $\Phi_i = |\Phi|\mathbf{1}$, the Bloch matrix keeps the particle components apart from the hole components, and the $\uparrow$-particle components of $c$ and $f$ form a $2 \times 2$ block $h_{cf}(k)$ (with $B = 0$ the $g$ layer decouples). Let $E_n(k)$, $n = 1, 2$, be its eigenvalues, measured from the chemical potential, and $Z_n(k) = |\langle c|n, k\rangle|^2$ the electron weight of its eigenvectors. The electron spectral function, per spin, is

$$A_c(k, \omega) = \sum_{n=1,2} Z_n(k) \frac{\gamma/\pi}{\left(\omega - E_n(k)\right)^2 + \gamma^2}, \tag{S78}$$

with a broadening $\gamma$. Figure 3(c) of the main text shows $A_c(k, 0)$ of the $\mathrm{FL}^*$ at $(T, p) = (0.0675, 0.10)$, just above the dome, with $\gamma = 0.02$ on a $480 \times 480$ mesh, on a linear color scale normalized to its maximum. The Fermi contour is the zero line of the lower band $E_1(k)$, and the hole pocket the region where $E_1(k) > 0$; its area, as a fraction of the Brillouin zone, is per spin, so the Luttinger count of an $\mathrm{FL}^*$ with $p$ holes per site is $p/2$. The quasiparticle weight $Z_c$ is $Z_1(k)$ on the Fermi contour, quoted as medians on the side of the pocket that faces the zone center and on the far side, split at the median of $|k_x| + |k_y|$ over the pocket. Where the band does not cross the Fermi level, $Z_c$ is read along the contour $E_1 = E_{\text{top}} - T$ below the band maximum $E_{\text{top}}$ and split at the maximum. Weights and areas are computed on a $96 \times 96$ mesh at the temperature of the state and on a $240 \times 240$ mesh at $T = 0.001$.

*Continuation to low temperature.* To see the pockets without thermal broadening, an $\mathrm{FL}^*$ is followed at fixed $p$ as a metastable unpaired state with $B = 0$, minimized successively at $T = 0.08$, 0.05, 0.03, 0.015, 0.008, 0.005, 0.003, 0.002 and 0.001 (those below its own temperature), each from the fields of the previous one. A current-free $\mathrm{FL}^*$ can become a saddle point at low temperature that such a chain cannot leave by symmetry, so a second chain starts with a small diagonal twist (0.05 added with opposite signs to the $f$ bond phases along $x$ and $y$, and added again at every temperature at which it has decayed below $10^{-3}$), and the lower end state at $T = 0.001$ is kept. Both chains are minimized on the $48 \times 48$ mesh of the stored state; only the pockets and weights at $T = 0.001$ are read on the $240 \times 240$ mesh of the previous paragraph.

*Current domains.* An $\mathrm{FL}^*$ with uniform bond currents breaks $C_4$ and time reversal. Its four domains, related by rotations of $90^\circ$, have the same free energy. Figure 3(c) averages $A_c(k, 0)$ over the four rotations, that is, over the four domains with equal weight; a state symmetric under $C_4$ is unchanged by the average.

*Not computed.* Spectral functions of the crystals, which would need an unfolding of the bands of $8 \times 8$ cells, of the paired states, which would need the Nambu structure, and of the modulated unpaired states were not computed. The FL, with $\Phi = 0$, has the large Fermi surface of the bare band at density $1 - p$, since its electrons are decoupled.

TABLE S6. Records that enter the production diagrams, by family (Sec. S4B): accepted by the regular join used in this paper, and refused by it as irregular $8 \times 8$ states (the standard variant accepts these; Sec. S5H). Other refusals: 1,890 F2 and 10 re-trace records at a $\kappa_2$ off the ladder of their set, 11,414 F1n records at points of no diagram, 6 F1p records by the audit of the link norms (60 more skipped), one F2n record by its gradient, one F3 record without a usable period, and 7 shared states with a $g$ flux further than $10^{-3}$ from $\pi$.

| family | cells | states it holds | accepted | refused as irregular |
| --- | --- | --- | --- | --- |
| F2 | $1 \times 1$, $2 \times 2$ | uniform and period-2 states, every field free | 194,240 | — |
| F2 re-trace | $1 \times 1$, $2 \times 2$ | $d$-SC, $d$-SC + 2-PDW | 905 | — |
| F2n | $2 \times 2$ | unpaired, pairing muted | 20,705 | — |
| F1n | $8 \times 8$ | $B = 0$, unpaired: $\mathrm{FL}^*$ and its crystals | 40,203 | 21,785 |
| F1p | $8 \times 8$ | $B = 0$, paired | 5,060 | 8,056 |
| F1p walks | $8 \times 8$ | $B = 0$, paired, other rungs | 2,435 | 7,407 |
| F3 | $12 \times 12$, $8 \times 6$ | $B = 0$, unpaired (marks only) | 3,025 | — |
| shared | $8 \times 8$, $16 \times 4$ | $B = 0$ states of earlier searches | 2,006 | 2,942 |

## F. Checks of the code

*Internal checks.* Before production the solver was checked against finite differences to second order; against random $SU(2)_f \times SU(2)_g$ gauge transformations, electromagnetic phases, lattice operations and time reversal ($|\Delta\mathcal{F}| < 10^{-12}$); against tilings of states of smaller cells; and against an independent real-space Bogoliubov–de Gennes code, written from the formulas, which reproduces $\mathcal{F}$, the constraints and the electron observables of the $8 \times 8$ solver to about $10^{-15}$. Decoupled layers started from random $SU(2)$ links end at flux $\pi$, as Lieb's theorem requires.

*An independent calculation.* An independent implementation of the uniform and period-2 saddle points of the same functional, written by one of us, is reproduced to all digits that it quotes: free energies to $10^{-9}$, order parameters to about $10^{-6}$, and phase boundaries to its doping step of 0.005, at three coupling sets.

# S5. ADDITIONAL RESULTS

This section collects the numerical results on which the main text rests, with the numbers behind each statement and an assessment of how firm each is. Section S5A defines the data and the coupling sets. Sections S5B–D give the diagrams without the $\kappa_2$ term and with pairing muted, and the flux lattices; Secs. S5E–G the $\kappa_2$ term, the diagram of Fig. 3 of the main text and the electron spectral function; Sec. S5H the two corroborating coupling sets and the two variants of the join; Secs. S5I–K the near-degeneracy of arrangements, the transitions and the checks with every field free; Sec. S5L the limits of the method; and Secs. S5M and S5N the $d$-SC of Figs. 2(b) and 3(d) of the main text, with the energies and entropies of the competing states, and a test of the pairing-muted crystals by cross-seeding. Free energies are per site, in units of $t_c$; $\kappa_2$ is in units of $t_c^{-3}$; temperatures are in units of $t_c$. Every number is computed by a script, from the production diagrams or from the checks stored with them (Sec. S6).

## A. Data and coupling sets

*Coupling sets.* The main text uses the set $(t_f, t_g, J_K, J_\perp) = (0.3, 1, 7, 7.2)$; on the lowest row of its pairing-muted diagram $\Phi$ vanishes and $B$ condenses at $p^* \approx 0.25$ (Sec. S5C). Two sets corroborate it here: $(0.25, 1, 6, 6.45)$ and $(0.25, 1.4, 7, 9)$ ($p^* \approx 0.23$ and 0.25). Table S2 lists them. We quote the sets by their couplings and call the first the main set.

*Calculations.* For each set the diagrams at $\kappa_2 = 0$ to 0.005 in steps of 0.0005 (to 0.006 for $(0.25, 1, 6, 6.45)$) and the pairing-muted diagram are computed with the restricted families of Sec. S4B, on the grid of 406 points, and for the main set at $\kappa_2 = 0$, 0.001 and 0.004 on the refined grid of 1,448, 1,434 and 1,499 points: 38 diagrams and 18,591 points in all. Table S6 lists the records of each family that enter them. The figures show $p = 0$–$0.40$ and $T \leq 0.25$, each point on the cell of its own row, the leftmost reaching $p = 0$: 1,170, 1,165 and 1,230 cells of the refined diagrams and 312 of the others.

*Coverage.* F2 covers every point of every diagram, and F1n the dopings of the crystals (Secs. S5B and S5C list the cells without a crystal state). The regular paired $8 \times 8$ family does not: in the main diagram at $\kappa_2 = 0.004$ no regular F1p state exists at 1,197 of the 1,230 cells drawn (most F1p records are irregular, and F1p ran at only 20 points of

TABLE S7. The lowest row, $T = 0.005$, inside $p = 0$–$0.40$: the lowest state in order of doping, with the dopings of the grid at which it is the label. Main set at $\kappa_2 = 0$ and $0.004$ on the refined grid; the other rows on the grid of 406 points. “Brick”, “8-DW” and “4-DW” are the crystals $FL^* + \text{brick}$, $FL^* + \text{8-DW}$ and $FL^* + \text{4-DW}$; like every density wave labeled $FL^* + \ldots$, they have $B = 0$ and keep the residual gauge sector of $FL^*$.

| diagram | lowest row, $T = 0.005$ |
| --- | --- |
| $(0.3, 1, 7, 7.2)$, $\kappa_2 = 0$ | 2-$PDW^*$ 0.01–0.20 \| *d*-SC + 2-PDW 0.205–0.34 \| *d*-SC 0.35–0.40 |
| $\kappa_2 = 0.004$ | *d*-SC 0.005–0.12 \| brick 0.125 \| *d*-SC 0.13–0.305 \| FL 0.31–0.40 |
| pairing muted | $FL^*$ 0.01–0.04 \| 8-DW 0.06–0.10 \| brick 0.12–0.155 \| 4-DW 0.16 \| 8-DW 0.18 \| brick 0.20 \| 8-DW 0.22 \| 4-DW 0.24 \| FL 0.26–0.40 |
| $(0.25, 1, 6, 6.45)$, $\kappa_2 = 0$ | 2-$PDW^*$ 0.01–0.24 \| *d*-SC + 2-PDW 0.26–0.36 \| *d*-SC 0.38 \| FL 0.40 |
| $\kappa_2 = 0.0035$ | 2-$PDW^*$ 0.01–0.04 \| *d*-SC 0.06–0.12 \| brick 0.125 \| *d*-SC 0.14–0.30 \| FL 0.32–0.40 |
| pairing muted | $FL^*$ 0.01–0.08 \| 8-DW 0.10 \| brick 0.12–0.16 \| 8-DW 0.18 \| brick 0.20 \| 8-DW 0.22 \| FL 0.24–0.40 |
| $(0.25, 1.4, 7, 9)$, $\kappa_2 = 0$ | 2-$PDW^*$ 0.01–0.18 \| *d*-SC + 2-PDW 0.20–0.26 \| *d*-SC 0.28–0.38 \| FL 0.40 |
| $\kappa_2 = 0.0025$ | $FL^*$ 0.01–0.06 \| *d*-SC 0.08–0.12 \| brick 0.125 \| *d*-SC 0.14–0.32 \| FL 0.34–0.40 |
| pairing muted | $FL^*$ 0.01–0.08 \| 8-DW 0.10 \| brick 0.12–0.16 \| 8-DW 0.18–0.22 \| 4-DW 0.24 \| FL 0.26–0.40 |

the refined grid), and at 1,057 of the 1,170 cells at $\kappa_2 = 0$. Where F1p ran, it never gives a label of the main set; at $(T, p) = (0.005, 1/8)$ and $\kappa_2 = 0$ its lowest state, a $PDW^*$ + 16-DW, lies $9.4 \times 10^{-4}$ above the 2-$PDW^*$ (Table S8). The lowest state of 57 of the 1,230 cells at $\kappa_2 = 0.004$ was reached by a single start.

*Textures inside the cell.* No point’s lowest state is a two-phase texture by the test of Sec. S4B, so nothing is shaded. The largest density contrast of any point’s lowest state is 0.255, and of any family’s lowest state 0.319 (also the largest of the stored regular crystals), below the threshold $\Delta n^* = 0.34$; the states that split into two regions with interior sites reach a contrast of only 0.058.

*Reading the diagrams.* Every point carries the lowest state at fixed density (Sec. S4C); differences below the resolution $\eta_0$ ($6 \times 10^{-5}$ at $T \leq 0.015$, $10^{-5}$ at $T \geq 0.03$) are undecided. Names follow Secs. S1H and S4D. “The crystal” is an unpaired crystal of hole puddles of period 4 or 8: $FL^*$ + brick, the square $FL^*$ + 4-DW, a stripe, or $FL^*$ + 8-DW; the period-2 current density wave $FL^*$ + 2-DW(j) is not a crystal. An open triangle marks a point where a regular, single-phase state with every field free lies more than $10^{-7}$ below the label (Sec. S5K); such marks are drawn for the main set only. The set $(0.25, 1.4, 7, 9)$ was checked at 319 points (Sec. S5K), and $(0.25, 1, 6, 6.45)$ was not checked.

*Shape of the dome.* We call “the crystal” an unpaired crystal of period 4 or 8 that is the label at some $p = 0.10$–$0.155$ on a row $T \leq 0.14$. From the labels alone, we call the dome *cut* when on the lowest row, $T_{\text{low}} = 0.005$, the crystal is the label at $p = 1/8$, its run of cells adjoined by the *d*-SC on both sides, and *dipped* when no crystal is a label on that row but one is on a higher row, directly above a *d*-SC cell. The transition temperatures $T_X$ and $T_c$ and the melting temperature $T_{\text{CO}}(1/8)$ of the crystal at $1/8$ are defined in Sec. S4C. Figure S2 shows the diagrams of the two corroborating sets and the main diagram of the main text.

## B. The model without added terms, $\kappa_2 = 0$

*The diagrams.* Without the $\kappa_2$ term all three sets have the same sequence [Fig. 2(a) of the main text and Fig. S2(a), (b)]: $FL^*$ at high temperature and low doping, the 2-$PDW^*$ below it over most of the underdoped range, the *d*-SC + 2-PDW and the *d*-SC toward optimal doping, and FL beyond (Table S7). In the main set, of the 1,170 cells drawn, 511 are 2-$PDW^*$, 279 *d*-SC + 2-PDW, 111 *d*-SC, 116 $FL^*$ and 153 FL. The 2-$PDW^*$ covers $p = 0.01$–$0.295$ and reaches the top of the window; at $1/8$ it is the label up to $T = 0.18$ (0.14 in both corroborating sets). No crystal is the lowest state anywhere in the three diagrams; the 2-$PDW^*$, not $FL^*$, is the label at the lowest doping, and FL at the largest.

*The 2-$PDW^*$.* The 2-$PDW^*$ is paired, with a pair field of period 2, and keeps a residual gauge sector: $B = 0$, so the $g$ spinons remain deconfined. Our saddle point excludes magnetic order and cannot confine the $g$ spinons; their confinement is expected to turn such a state into an antiferromagnet [5, 10, 11] (Sec. S1B). We therefore regard the 2-$PDW^*$ as an avatar of antiferromagnetism, not as a counterpart of the pair-density waves of the cuprates, which have period 4 or 8 [33, 34]. A weak probe removes most of it: at $\kappa_2 = 0.001$ it keeps 31 cells, all at $p \leq 0.06$ (Sec. S5M).

*The competition near* $1/8$. At $(0.005, 1/8)$ the 2-$PDW^*$ lies below the *d*-SC by $4.8$–$6.8 \times 10^{-3}$ and below the best unpaired state, the brick, by $1.2$–$1.4 \times 10^{-2}$ in the three sets (Table S8). In the main set the same holds at all 80 points with $p = 0.10$–$0.16$ and $T \leq 0.06$: the 2-$PDW^*$ is the label everywhere there, $3.7$–$5.4 \times 10^{-3}$ below the *d*-SC, and the best unpaired state lies $6.4$–$15.2 \times 10^{-3}$ above the *d*-SC. All these differences are a small fraction of the Lieb

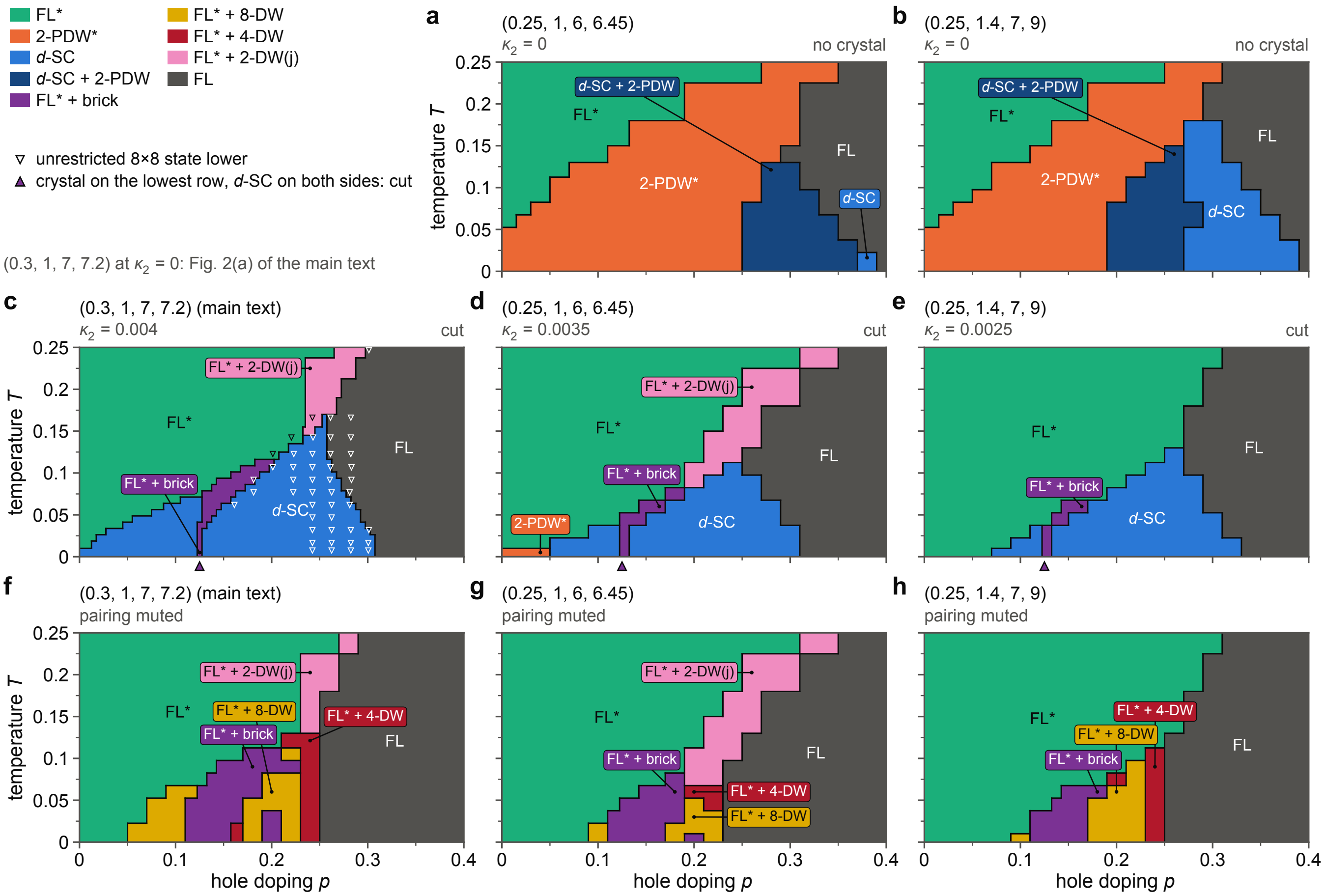


FIG. S2. The three coupling sets. Lowest state at each $(p, T)$ of $(t_f, t_g, J_K, J_\perp) = (0.25, 1, 6, 6.45)$ and $(0.25, 1.4, 7, 9)$ at $\kappa_2 = 0$ [(a), (b); the main set $(0.3, 1, 7, 7.2)$ at $\kappa_2 = 0$ is Fig. 2(a) of the main text]; the main set at $\kappa_2 = 0.004$ [(c), Fig. 3(a) of the main text, whose 41 $2 \times 2$ $d$-SC states with bond currents, drawn there as $d$-SC + 2-DW(j), are drawn here as the $d$-SC]; the two corroborating sets at the first rung at which a crystal cuts the dome at $p = 1/8$, $\kappa_2 = 0.0035$ and $0.0025$ [(d), (e)]; and the pairing-muted diagrams of the three sets [(f)–(h)]. Above each panel: the shape of the dome (Sec. S5A); a filled triangle under the axis marks the crystal on the lowest row, $T = 0.005$, with the $d$-SC on both sides (a cut dome). Open triangles in (c): a regular, single-phase state with every field free lies more than $10^{-7}$ below the label (Sec. S5K); such marks are not drawn for the corroborating sets, of which only $(0.25, 1.4, 7, 9)$ was checked. Each point is drawn on the cell of its own row: panel (c) on the refined grid (25 rows, dopings in steps of 0.005 and 0.01), the others on the grid of 406 points (Sec. S4B); only $p = 0$–$0.40$ and $T \leq 0.25$ are shown, the leftmost cell of each row reaching $p = 0$. Small regions are named in boxes. Regular variant of the join (Sec. S4B).

gain of a decoupled $f$ layer, 0.0885 per site for $t_f = 0.3$; the condensation energy of the $d$-SC at 1/8 is 16% of it. The paired modulated $8 \times 8$ states found by F1p and the shared states lie at least $8 \times 10^{-4}$ above the 2-PDW$^*$ at this point.

*No crystal of period 4 or 8 at $\kappa_2 = 0$.* The crystals exist as metastable states at $\kappa_2 = 0$, since they are unpaired and their free energy does not depend on $\kappa_2$, but the paired states lie below them everywhere. Figure S3 maps the margin $\Delta\mathcal{F} = \mathcal{F}_{\text{best unpaired}} - \mathcal{F}_{\text{lowest}}$ for the main set. Inside the window the best unpaired state lies above the label by up to $2.50 \times 10^{-2}$ (at $(0.005, 0.215)$), by $1.36 \times 10^{-2}$ at $(0.005, 1/8)$, and is itself the label at 269 of the 1,170 cells, all of them uniform FL$^*$ or FL. The larger cells of F3 lie below the best unpaired state of the table at 136 points ($p = 0.06$–$0.24$, $T \leq 0.105$), by $3.8 \times 10^{-5}$ to $7.6 \times 10^{-3}$, so that $\Delta\mathcal{F}$ of Fig. S3 is an upper bound there too; they never lie below the label. The table holds no crystal at 292 cells, where $\Delta\mathcal{F}$ is therefore an upper bound: at 207 of them (the 185 with $p \geq 0.31$, 15 at $p = 0.05$ and 7 at $p \leq 0.04$) every crystal that the unpaired $8 \times 8$ family found was irregular and is refused by the regular join; at 28 (one at $p = 0.05$, $T = 0.14$, and 27 at $p \leq 0.04$) it found no crystal; and at 57 (8 at $p = 0.05$, $T \geq 0.1125$, and 49 at $p \leq 0.04$) it has no record. None of this can matter for a crystal near 1/8.

TABLE S8. Energy scales at $(T, p) = (0.005, 1/8)$ and $\kappa_2 = 0$, per site in units of $t_c$, for the three sets. The label is the 2-PDW$^*$ in all three; “above” gives $\mathcal{F} - \mathcal{F}_{\text{label}}$. Last two rows: the secant slope $[\mathcal{F}(\kappa_2 = 0.0005) - \mathcal{F}(0)]/0.0005$, an estimate of $\mathcal{Q}_2$ of Eq. (S76), computed for the main set only; and the $\kappa_2$ at which the brick overtakes the $d$-SC at this point (Table S10).

| | $(0.3, 1, 7, 7.2)$ | $(0.25, 1, 6, 6.45)$ | $(0.25, 1.4, 7, 9)$ |
| --- | --- | --- | --- |
| Lieb gain of a decoupled $f$ layer, $0.2950\,t_f$ | 0.0885 | 0.0738 | 0.0738 |
| lowest paired modulated state (a PDW$^*$ + 16-DW), above | $9.4 \times 10^{-4}$ | $8.4 \times 10^{-4}$ | $8.2 \times 10^{-4}$ |
| $d$-SC + 2-PDW, above | $4.06 \times 10^{-3}$ | $5.00 \times 10^{-3}$ | $3.93 \times 10^{-3}$ |
| $d$-SC, above | $5.20 \times 10^{-3}$ | $6.75 \times 10^{-3}$ | $4.84 \times 10^{-3}$ |
| brick (the lowest unpaired state), above | $1.36 \times 10^{-2}$ | $1.27 \times 10^{-2}$ | $1.20 \times 10^{-2}$ |
| uniform FL$^*$, above | $1.94 \times 10^{-2}$ | $1.59 \times 10^{-2}$ | $1.45 \times 10^{-2}$ |
| condensation energy of the $d$-SC, $\mathcal{F}_{\text{FL}^*} - \mathcal{F}_{d\text{-SC}}$ | $1.42 \times 10^{-2}$ | $9.10 \times 10^{-3}$ | $9.69 \times 10^{-3}$ |
| gain of the brick over the uniform FL$^*$ | $5.72 \times 10^{-3}$ | $3.13 \times 10^{-3}$ | $2.55 \times 10^{-3}$ |
| next crystal above the brick | $3.2 \times 10^{-4}$ (4-DW) | $5.8 \times 10^{-5}$ (16-DW) | $1.1 \times 10^{-4}$ (16-DW) |
| secant slope: 2-PDW$^*$, $d$-SC + 2-PDW, $d$-SC | 18.5, 8.3, 6.1 | — | — |
| $\kappa_2$ at which the brick overtakes the $d$-SC | 0.0039 | 0.0032 | 0.0021 |

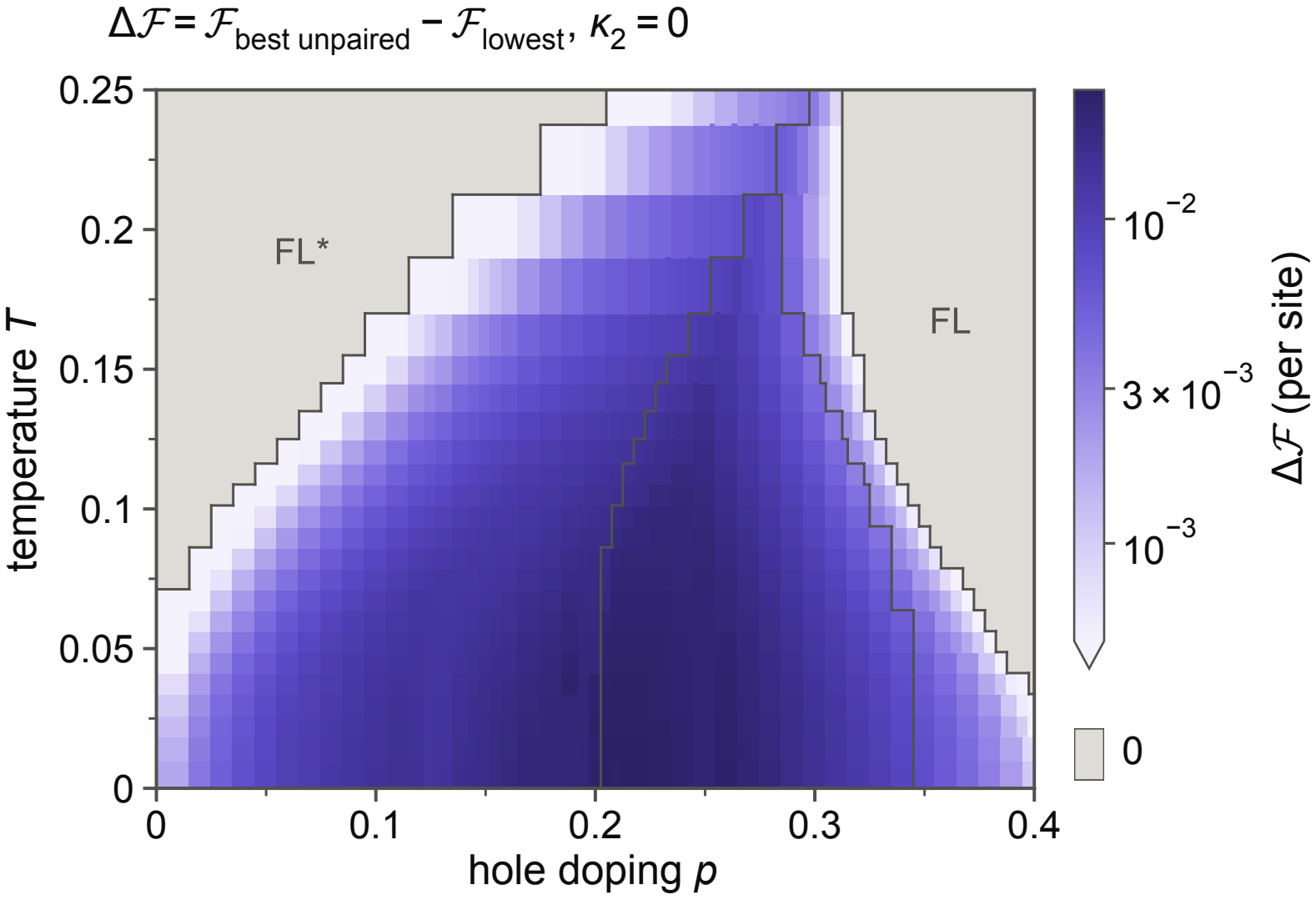


FIG. S3. How close the unpaired states come at $\kappa_2 = 0$, main set $(0.3, 1, 7, 7.2)$: the margin $\Delta\mathcal{F} = \mathcal{F}_{\text{best unpaired}} - \mathcal{F}_{\text{lowest}}$ per site, on a logarithmic color scale; gray, zero, where an unpaired state (FL$^*$ or FL) is the lowest. Lines: the phase boundaries of Fig. 2(a) of the main text. $\Delta\mathcal{F}$ is an upper bound where the table holds no regular crystal (at $p \geq 0.31$ and $p \leq 0.05$) and at the 136 points with $p = 0.06$–$0.24$ where crystals on larger cells lie lower, by up to $7.6 \times 10^{-3}$ (Sec. S5B).

### C. Pairing-muted diagrams

*Definition.* A pairing-muted diagram keeps only the unpaired states of the families that label points (Sec. S4B; F3 is compared with it but never labels); it holds at every $\kappa_2$, since $H_2$ vanishes on unpaired states. Figure 2(c) of the main text shows that of the main set, and Fig. S2(f)–(h) those of all three.

FL$^*$*, crystals, FL.* In all three sets FL$^*$ covers the high temperatures at low doping, FL the large dopings, and crystals of hole puddles the region between them at low temperature (Table S7). In the main set, of the 312 cells drawn, 124 are FL$^*$, 44 FL$^*$ + brick, 26 FL$^*$ + 8-DW, 12 FL$^*$ + 4-DW, 5 FL$^*$ + 2-DW(j) and 101 FL. The 82 crystal cells reach $T = 0.12$; on the lowest row they span $p = 0.06$–$0.24$, with the brick at $p = 0.12$–$0.155$ and at 0.20, and at 1/8 the brick is the label up to $T = 0.06$. The corroborating sets have 44 (31 brick) and 52 (26 brick) crystal cells. All three thus show FL$^*$ at the lowest doping, a crystal near 1/8 and FL when overdoped, and no dome.

*Symmetry and currents of the crystals.* Of the 82 crystal cells of the main set, 66 break the fourfold rotation symmetry in their pattern of $f$ flux: all 44 bricks, 19 of the 26 FL$^*$ + 8-DW and 3 of the 12 FL$^*$ + 4-DW. None is modulated along one axis only, as a stripe would be: every pattern is modulated along both axes. And 55 carry bond

currents (largest bond current above $10^{-3}$): 20 bricks, 23 FL$^*$ + 8-DW and all 12 FL$^*$ + 4-DW. The 5 FL$^*$ + 2-DW(j) cells have uniform charge density and flux and carry currents that alternate along one axis (Sec. S5F), not in the checkerboard of the $d$-density wave [35]. With magnetism excluded these crystals are lattices of hole puddles; a large-$N$ theory of doped antiferromagnets gives instead superconducting bond-centered stripes of period 4 near 1/8 [36].

*Where FL begins.* We take as the critical doping $p^*$ the point of the lowest row, $T = 0.005$, of the pairing-muted diagram where $\Phi$ vanishes and $B$ condenses: the midpoint between the last doping whose lowest state has $\Phi \neq 0$ and $B = 0$ and the first whose lowest state is an FL with $\Phi = 0$ and $B \neq 0$. In the main set these are the FL$^*$ + 4-DW at $p = 0.24$ (root-mean-square $|\Phi_i| = 2.41$) and the uniform FL at 0.26 (root-mean-square $|B_i| = 2.62$), so $p^* \approx 0.25$, the value marked in Fig. 2(c) of the main text. The lowest state other than FL, which has $\Phi \neq 0$, lies $5.5 \times 10^{-3}$ below FL at $p = 0.24$ and $2.2 \times 10^{-4}$ above it at 0.26; interpolated linearly, they cross at $p = 0.259$. In the corroborating sets $p^* \approx 0.23$ for $(0.25, 1, 6, 6.45)$ (between 0.22 and 0.24; crossing at 0.234) and $p^* \approx 0.25$ for $(0.25, 1.4, 7, 9)$ (between 0.24 and 0.26; crossing at 0.260). Two earlier readings left out the crystals. The lowest FL$^*$ and FL states of the production table cross at $p = 0.205$, 0.213 and 0.235 in the three sets (in the main set FL$^*$ lies below FL by $4.8 \times 10^{-4}$ at $p = 0.20$ and above it by $1.45 \times 10^{-3}$ at 0.22); and the uniform FL$^*$ crosses the uniform metal with $\Phi = 0$ at 0.226 in the main set and at 0.236 in $(0.25, 1.4, 7, 9)$. At $p = 0.14$–$0.22$ the table holds an FL below that metal: a $2 \times 2$ state in which both $\Phi$ and $B$ are condensed; at $p = 0.20$ its density is nearly uniform (modulation $3.5 \times 10^{-3}$), with root-mean-square $|\Phi_i| = 2.37$ and $|B_i| = 0.48$ and $\alpha^g_\square \approx \pi$, so that $\Phi$ does not vanish at the crossing at 0.205. From $p = 0.24$ the lowest FL is the uniform metal. Neither earlier reading is a transition of the diagram: on the lowest row of the main set FL is the label from $p = 0.26$, beyond the crystals, which lie below both up to $p = 0.24$.

*Larger cells and long periods.* The F3 states on $12 \times 12$ and $8 \times 6$ cells lie below the label at 64 of the 312 cells of the main set, by $3.8 \times 10^{-5}$ to $7.6 \times 10^{-3}$, at $p = 0.06$–$0.24$ and $T \leq 0.09$, below 28 bricks, 24 FL$^*$ + 8-DW, 9 FL$^*$ + 4-DW and 3 FL$^*$; the largest gaps are periods 3 and 12 at $p = 0.20$–$0.22$ (a period-3 state $7.6 \times 10^{-3}$ below the FL$^*$ + 8-DW at $(0.005, 0.22)$). These states never label a point and are not drawn in the figures. The crystals of the pairing-muted diagrams are therefore upper bounds, cell-dependent, and the period of the lowest crystal away from 1/8 is not determined by this calculation. At $p = 1/8$ the F3 states lie at least $3.05 \times 10^{-4}$ above the brick for $T \leq 0.045$; at $T = 0.06$ a $12 \times 12$ state lies $2.8 \times 10^{-4}$ below it. At 42 FL cells with $p = 0.32$–$0.40$ the unpaired $8 \times 8$ family found only irregular crystals, which the regular join refuses; at 34 of them the table holds a period-4 crystal from the records of the paired $8 \times 8$ family, $2.5$–$6.1 \times 10^{-2}$ above FL. FL leads every other state there by at least $2.5 \times 10^{-2}$.

## D. Flux lattices, and the two routes of the flux

The statements of Sec. S3 hold for every configuration; this subsection says which route the lowest states take. Table S9 and Fig. S6 give the flux lattices of representative lowest states, Fig. S4 the fluxes along the lowest row of the main set. Every flux lattice drawn in this paper is that of a label at its own point, with its computational cell, plaquette fluxes, hole densities and folded currents read from the stored fields (Sec. S4E).

*The brick.* The brick at $p = 1/8$, the label of the main set at low temperature for $\kappa_2 \geq 0.004$ and in the pairing-muted diagram, is the cleanest flux lattice; Fig. 2(d) of the main text draws the same pattern at $(T, p) = (0.06, 0.13)$, from the diagram at $\kappa_2 = 0.004$. Its $8 \times 8$ cell holds four $2 \times 2$ hole puddles, on whose 16 sites $|\Phi_i| = 2.05$ against 2.68–2.75 elsewhere; 16 of the 64 plaquettes, the four around each puddle, carry flux $\pi$ and the other 48 flux 0, both to within $5 \times 10^{-6}\pi$, so that $\langle \alpha^f_\square \rangle/\pi = 0.250 = 2p$ exactly. Each puddle binds 2.0 doped holes, 1.24 of them on its four sites and the rest in the depleted halo around it. $|\Phi_i|^2$ follows the local electron density, with a correlation coefficient of 0.9997 over the cell, and the plaquettes at $\pi$ have a mean corner amplitude $|\Phi| = 2.36$ against 2.60 for the others: the flux sits where $|\Phi|$ is weak. The largest folded current, $2.8 \times 10^{-7}$, is zero within the accuracy of the minimization, so this brick keeps time reversal. Of the 59 brick cells of the main diagram at $\kappa_2 = 0.004$, 57 keep time reversal (bond currents at most $3.4 \times 10^{-6}$); the two at the top of the region carry currents. In the pairing-muted diagram 24 of the 44 bricks keep time reversal.

*The two routes of the flux.* Along the lowest row of the main set (Fig. S4) the two routes of Sec. S3E are both visible. At $\kappa_2 = 0$ every state is paired and the flux enters uniformly through the pair amplitude: the 2-PDW$^*$ carries $\langle \alpha^f_\square \rangle/\pi$ from 0.14 at $p = 0.01$ to 0.63 at 0.20, the $d$-SC + 2-PDW 0.62–0.83, and the $d$-SC 0.84–0.90 at $p = 0.35$–$0.40$, growing with $p$, with steps of at most 0.013 at the boundaries. At $\kappa_2 = 0.004$ the $d$-SC carries only 0.006–0.11 at $p = 0.005$–$0.12$ and 0.12–0.66 at $p = 0.13$–$0.305$: the $\kappa_2$ term has priced most of the pairing route away. The brick at 1/8 takes the other route, flux $\pi$ in quanta at $\langle \alpha^f \rangle/\pi = 2p$, and so do the crystals of the pairing-muted diagram, which carry $\langle \alpha^f \rangle/\pi$ between 0.74 and 1.08 times $2p$ on this row; FL carries $\pi$. At the 15 dopings $p \geq 0.06$ of this row where the label at $\kappa_2 = 0.004$ is a $d$-SC and the pairing-muted diagram has a point, the $d$-SC lies $0.9$–$9.0 \times 10^{-3}$ below the pairing-muted label and carries less flux than it. At $p = 0.01$, 0.02 and 0.04 the pairing-muted label is FL$^*$, which carries none; there the $d$-SC lies $2.0 \times 10^{-4}$, $5.1 \times 10^{-4}$ and $1.4 \times 10^{-3}$ below it, with $\langle \alpha^f \rangle/\pi = 0.010$, 0.017

TABLE S9. Flux lattices of representative lowest states (the states of Fig. S6 and of Fig. 2(d) of the main text, and the $2 \times 2$ $d$-SC with bond currents of Sec. S5F, which is not drawn). Diagram: set and $\kappa_2$ (“muted”: pairing muted); cell: computational cell; $\langle \alpha^f \rangle$: mean plaquette flux of the $f$ links; plaquettes: the distribution of $\alpha^f_\square/\pi$ over the cell, “at $\pi$” meaning within the stated tolerance of $\pi$ and the others within it of 0; $|I|_{\max}$: largest folded current (units of $et_c/\hbar$; $^\dagger$the largest nearest-neighbor bond current, since the folded currents of that state are not stored); puddles: number of hole puddles (connected sites on which $|\Phi_i|$ lies below the middle of its range), holes per puddle, and in parentheses the holes on the puddle’s own sites.

| state | diagram | $(p, T)$ | cell | $\langle \alpha^f \rangle/\pi$ | plaquettes | $\lvert I \rvert_{\max}$ | puddles |
|---|---|---|---|---|---|---|---|
| $FL^*$ | main, any | | $1 \times 1$ | 0 | uniform | 0 | — |
| 2-$PDW^*$ | main, 0 | (0.09, 0.015) | $2 \times 2$ | 0.415 | uniform; $s_\square = \pm 0.33$ in a checkerboard | $1.9 \times 10^{-8}$ | — |
| $d$-SC + 2-PDW | main, 0 | (0.21, 0.0825) | $2 \times 2$ | 0.620 | uniform; $s_\square = \pm 0.22$, period 2 along one axis | $5.4 \times 10^{-8}$ | — |
| $d$-SC | main, 0 | (0.35, 0.005) | $1 \times 1$ | 0.843 | uniform, $s_\square = 0$ | 0 | — |
| $d$-SC | main, 0.004 | (0.21, 0.015) | $1 \times 1$ | 0.259 | uniform, $s_\square = 0$ | 0 | — |
| $d$-SC with currents | main, 0.004 | (0.22, 0.0975) | $2 \times 2$ | 0.293 | uniform; $s_\square = \pm 0.42$, period 2 along one axis; uniform density | $5.1 \times 10^{-3\,\dagger}$ | — |
| $FL^*$ + brick | main, 0.004 | (0.125, 0.005) | $8 \times 8$ | 0.250 | 16 at $\pi$, 48 at 0 (to $5 \times 10^{-6}\pi$) | $2.8 \times 10^{-7}$ | 4; 2.0 (1.24) |
| $FL^*$ + brick | main, 0.004 | (0.13, 0.06) | $8 \times 8$ | 0.250 | 16 at $\pi$, 48 at 0 (to $3.4 \times 10^{-5}\pi$) | $7.3 \times 10^{-7}$ | 4; 2.08 (1.24) |
| $FL^*$ + 2-DW(j) | main, 0.004 | (0.265, 0.18) | $2 \times 2$ | 0.401 | uniform; $s_\square = \pm 0.95$; uniform density | $1.3 \times 10^{-2}$ | — |
| $FL^*$ + brick with currents | main, muted | (0.20, 0.03) | $8 \times 8$ | 0.334 | 16 near 0, 48 intermediate (to $0.92\pi$); $\lvert s_\square \rvert \leq 0.92$ | $1.1 \times 10^{-2}$ | 4; 3.2 (1.38) |
| $FL^*$ + 8-DW | main, muted | (0.20, 0.045) | $8 \times 8$ | 0.345 | 16 near 0, 48 intermediate (to $0.975\pi$) | $5.4 \times 10^{-3}$ | 4; 3.2 (1.41) |
| $FL^*$ + 4-DW | main, muted | (0.24, 0.12) | $8 \times 8$ | 0.407 | all intermediate (0.18–$0.64\pi$); $\lvert \Phi_i \rvert$ takes two values | $2.1 \times 10^{-2}$ | no $2 \times 2$ puddle |
| FL | main, any | | $1 \times 1$ | 1 | uniform | 0 | — |
| $FL^*$ + brick | $(0.25, 1, 6, 6.45)$, 0.0035 | (0.125, 0.015) | $8 \times 8$ | 0.250 | 16 at $\pi$, 48 at 0 | $1.2 \times 10^{-16}$ | — |
| $FL^*$ + brick | $(0.25, 1.4, 7, 9)$, 0.0025 | (0.125, 0.015) | $8 \times 8$ | 0.249 | 16 above $0.9\pi$ | $8.2 \times 10^{-4}$ | — |

and 0.033.

*Mean flux of the crystals close to $2p$.* Over all 82 crystal cells of the pairing-muted diagram of the main set, $\langle \alpha^f_\square \rangle/\pi$ lies between 0.61 and 1.08 times $2p$, with median 0.86: 0.69–1.07 for the bricks (median 0.89), 0.61–0.99 for the $FL^*$ + 8-DW (0.82) and 0.64–1.08 for the $FL^*$ + 4-DW (0.96). Equation (S70) counts four plaquettes of flux $\pi$ for each puddle and one puddle per two doped holes; the deviations come from crystals whose puddles hold more holes (3.2 per puddle in the brick and the $FL^*$ + 8-DW at $p = 0.20$ of Table S9) and from the intermediate fluxes of crystals with currents.

*The flux of the $d$-SC grows with $p$.* On $1 \times 1$ cells, which hold 3,249 of the 3,322 $d$-SC labels of the production diagrams and 360 of the 401 of Fig. 3(a) of the main text, the $d$-SC carries its flux uniformly, $\alpha^f_\square = 4\beta$ [Eq. (S69)], with $s_\square = 0$ and no bond current; the other 73, all at $\kappa_2 \geq 0.003$, are $2 \times 2$ states with bond currents (Sec. S5F). Its flux grows with $p$ along every row of the 35 paired diagrams, except for four drops of at most $0.006\pi$ in Fig. 3(a), at $T = 0.0975$–$0.1125$, each next to a $2 \times 2$ state with currents; and it falls with $\kappa_2$: at $(T, p) = (0.03, 0.12)$ it is $0.260\pi$ at $\kappa_2 = 0.001$ ($\beta = 11.7^\circ$) and $0.107\pi$ at $0.004$ ($\beta = 4.8^\circ$). On the underdoped flank at $\kappa_2 = 0.004$ it is 0.40–0.45 times the $2p$ of a crystal at the same doping, which is why the crystal wins at $1/8$ once the pairing route is expensive enough.

*The fluxes of all labels.* Over every labeled cell of the 38 production diagrams: FL has $\alpha^f_\square = \alpha^g_\square = \pi$ to $10^{-6}$ in all 1,159 FL cells at $\kappa_2 = 0$ and with pairing muted and in all 5,454 at $\kappa_2 > 0$; the $d$-SC has $\alpha^g_\square/\pi = 0.978$–$1.000$ (3,322 cells), its mismatch shared with the rung faces; the $d$-SC + 2-PDW (534 cells) has uniform $\alpha^f_\square$ and $c_\square$, $\alpha^g_\square/\pi = 0.989$–$1.000$, and an $s_\square$ that alternates with period 2 along one axis in every cell, up to $|s_\square| = 0.22$, a flux lattice of type 2 where it exceeds the threshold of Sec. S4D. No labeled unpaired state has both condensates. The $FL^*$ carries uniform bond currents at 161 cells of the main diagram at $\kappa_2 = 0.004$, 97 at $\kappa_2 = 0.001$ and 48 of the pairing-muted one, none

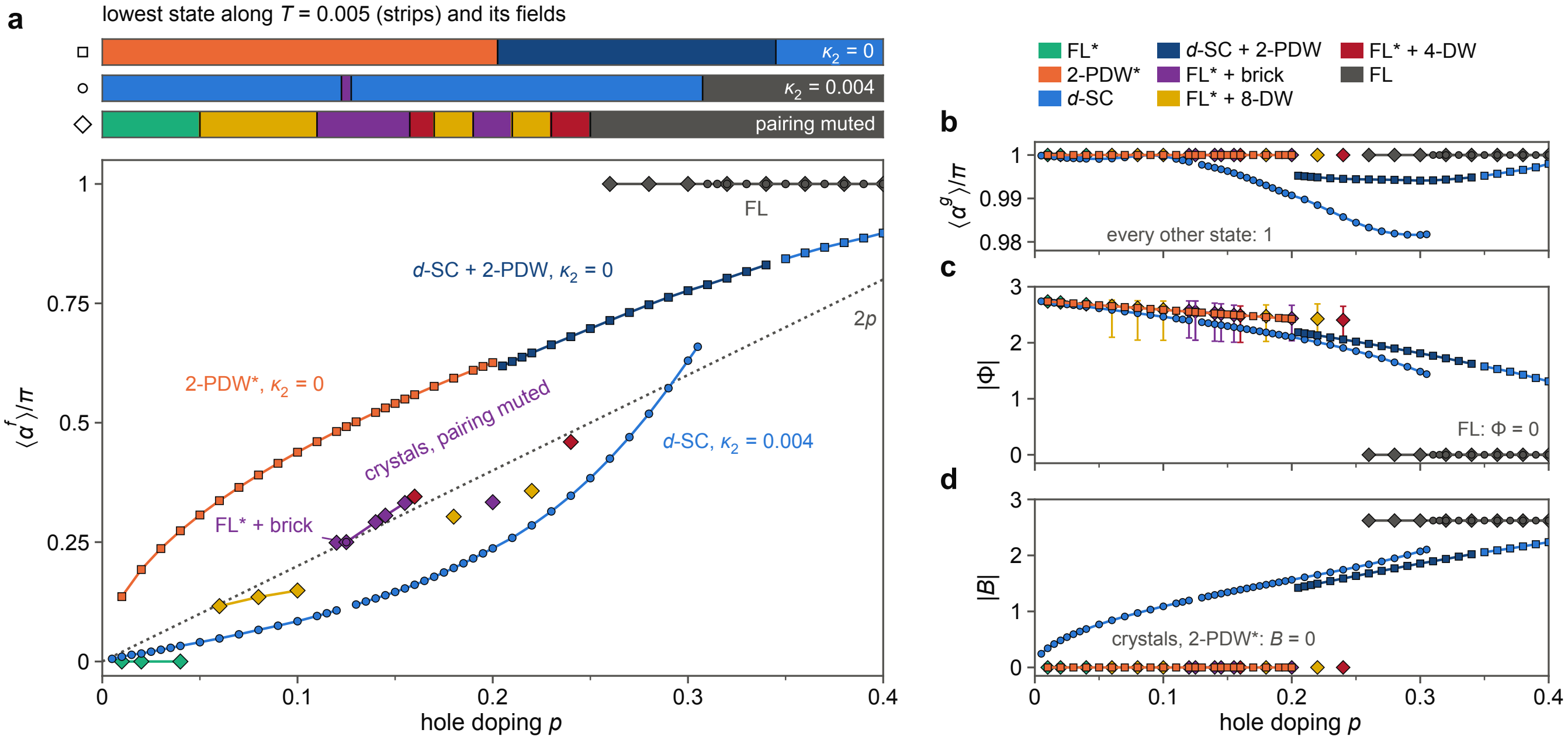


FIG. S4. The routes of the $f$ flux in the main set $(0.3, 1, 7, 7.2)$ along the lowest row, $T = 0.005$. Strips at the top: the lowest state at each doping at $\kappa_2 = 0$ (squares), at $\kappa_2 = 0.004$ (circles) and with pairing muted (diamonds), in the colors of Fig. S2. (a) Mean $f$ flux $\langle\alpha^f_\square\rangle/\pi$ of the lowest state; dotted, $2p$ [Eq. (S70)]. (b) Mean $g$ flux $\langle\alpha^g_\square\rangle/\pi$. (c) $|\Phi|$, root mean square over the cell, with bars from the smallest to the largest site value. (d) Root-mean-square $|B|$. With pairing allowed at $\kappa_2 = 0$ the flux enters through the pair amplitude and grows with $p$; at $\kappa_2 = 0.004$ the $d$-SC carries little flux, and the $\mathrm{FL}^*$ + brick at $p = 1/8$ carries $2p$ in quanta of $\pi$, as the crystals of the pairing-muted row do; FL carries $\pi$ in both layers.

at $\kappa_2 = 0$; Figs. 2 and 3 of the main text do not mark these, and Fig. 3(a) draws the $2 \times 2$ $d$-SC states with currents as $d$-SC + 2-DW(j) (Sec. S5F).

## E. The $\kappa_2$ term

*What the term does.* $H_2$ prices the pairing parts of the frame links and vanishes on every unpaired state, so at fixed fields it adds $\kappa_2 \mathcal{Q}_2$ to a paired state [Eq. (S76)] and nothing to the brick, the other crystals, $\mathrm{FL}^*$ and FL. The states with the largest pairing angles pay most: at $(T, p) = (0.03, 0.12)$ in the main set the secant slopes over the first rung, estimates of $\mathcal{Q}_2$, are 17.9 for the $\text{2-PDW}^*$, 8.2 for the $d$-SC + 2-PDW and 6.0 for the $d$-SC (18.5, 8.3 and 6.1 at $(0.005, 1/8)$, Table S8). The term therefore first removes the $\text{2-PDW}^*$: at $(0.005, 1/8)$ the $d$-SC overtakes it at $\kappa_2 \approx 0.0004$, and by $\kappa_2 = 0.001$ the $\text{2-PDW}^*$ is the label at only 31 cells, all at $p \leq 0.06$. The $d$-SC then lowers its pairing angle (Sec. S5D) and pays with its condensation energy, which at $(0.005, 1/8)$ falls from $1.42 \times 10^{-2}$ at $\kappa_2 = 0$ to $5.66 \times 10^{-3}$ at 0.004 and $5.24 \times 10^{-3}$ at 0.005; at 0.004 the $d$-SC is metastable there (the brick is the label), and at $p = 0.12$ and 0.13 on the same row, where it is the label, its condensation energy is $5.37 \times 10^{-3}$ and $5.99 \times 10^{-3}$, 6.1% and 6.8% of the Lieb gain of the $f$ layer. At the 16 points with $T \leq 0.015$ and $p = 0.12$–$0.16$, the rise of the $d$-SC's free energy from $\kappa_2 = 0$ to 0.004 is 58–61% of its condensation energy and 75–101% of its lead over the best unpaired state at $\kappa_2 = 0$. Since the unpaired states do not move, the crystal becomes the label where the rise exceeds that lead, first at 1/8. There, at $\kappa_2 = 0.004$, the rise, $8.5 \times 10^{-3}$ per site, is a tenth of the Lieb gain of the $f$ layer and 0.2% of the free energy per site, $|\mathcal{F}| = 4.38$.

*The ladder at 1/8.* At $(0.005, 1/8)$ the brick overtakes the $d$-SC at $\kappa_2 = 0.00388$ in the main set, 0.00324 and 0.00214 in the corroborating sets (Table S10). In the main set the brick is the label at $\kappa_2 = 0.004$ by only $6.5 \times 10^{-5}$, about $\eta_0$; its lead grows to $3.0 \times 10^{-4}$ at 0.0045 and $4.9 \times 10^{-4}$ at 0.005. The gap closes ever more slowly, by $0.81 \times 10^{-3}$ per rung between 0.0015 and 0.002 and by $0.19 \times 10^{-3}$ between 0.0045 and 0.005, because the $d$-SC lowers its pairing, and with it $\mathcal{Q}_2$, as $\kappa_2$ grows: the lowest $\mathcal{F}(\kappa_2)$ is concave [Eq. (S76)].

*The $\kappa_2$ series of the main set.* Figure S5 shows the main set from $\kappa_2 = 0$ to 0.005. At 0.0005 the $d$-SC + 2-PDW is the label at 1/8; from 0.001 to 0.0025 the dome is whole, with $\mathrm{FL}^*$ above it; at 0.003 and 0.0035 a brick is the label

TABLE S10. The ladder in $\kappa_2$ at $(T, p) = (0.005, 1/8)$: the lowest state and $\Delta\mathcal{F} = \mathcal{F}_{\text{brick}} - \mathcal{F}_{d\text{-SC}}$ in units of $10^{-3}t_c$ per site, for the three sets. The brick, unpaired, has the same free energy at every $\kappa_2$; the $d$-SC rises. Last row: the zero of $\Delta\mathcal{F}$ by linear interpolation between rungs.

| | $(0.3, 1, 7, 7.2)$ | | $(0.25, 1, 6, 6.45)$ | | $(0.25, 1.4, 7, 9)$ | |
|---|---|---|---|---|---|---|
| $\kappa_2$ | label | $\Delta\mathcal{F}$ | label | $\Delta\mathcal{F}$ | label | $\Delta\mathcal{F}$ |
| 0 | 2-PDW$^*$ | $+8.44$ | 2-PDW$^*$ | $+5.97$ | 2-PDW$^*$ | $+7.13$ |
| 0.0005 | $d$-SC + 2-PDW | $+5.38$ | 2-PDW$^*$ | $+4.32$ | $d$-SC + 2-PDW | $+3.90$ |
| 0.001 | $d$-SC | $+3.59$ | 2-PDW$^*$ | $+3.08$ | $d$-SC | $+2.09$ |
| 0.0015 | $d$-SC | $+2.42$ | 2-PDW$^*$ | $+2.12$ | $d$-SC | $+0.94$ |
| 0.002 | $d$-SC | $+1.61$ | $d$-SC | $+1.35$ | $d$-SC | $+0.16$ |
| 0.0025 | $d$-SC | $+1.02$ | $d$-SC | $+0.73$ | brick | $-0.41$ |
| 0.003 | $d$-SC | $+0.57$ | $d$-SC | $+0.21$ | brick | $-0.84$ |
| 0.0035 | $d$-SC | $+0.22$ | brick | $-0.22$ | brick | $-1.17$ |
| 0.004 | brick | $-0.065$ | brick | $-0.59$ | brick | $-1.44$ |
| 0.0045 | brick | $-0.30$ | brick | $-0.91$ | brick | $-1.66$ |
| 0.005 | brick | $-0.49$ | brick | $-1.18$ | brick | $-1.84$ |
| 0.0055 | | | brick | $-1.42$ | | |
| 0.006 | | | brick | $-1.63$ | | |
| zero | 0.00388 | | 0.00324 | | 0.00214 | |

above the dome near $p = 0.14$–$0.155$ but not on the lowest row, a dipped dome (at $(0.005, 1/8)$ the brick lies $5.7 \times 10^{-4}$ and $2.2 \times 10^{-4}$ above the $d$-SC, Table S10); from 0.004 the brick cuts the dome at 1/8 on the lowest row. At 1/8 the brick is the label up to $T = 0.0375$ at $\kappa_2 = 0.004$ and up to 0.06 at 0.0045 and 0.005 (on their coarser rows). The series of the main set ends at 0.005 (Sec. S4B). The carried states of Eq. (S76) lie above the label at every point of the main set; at three points of $(0.25, 1.4, 7, 9)$ a state carried from another rung lies below the lowest candidate.

## F. The diagram of Fig. 3 of the main text: the main set at $\kappa_2 = 0.004$

*Lowest states.* Of the 1,230 cells drawn in Fig. 3(a) of the main text, 401 are $d$-SC (41 of them drawn as $d$-SC + 2-DW(j)), 408 FL$^*$, 59 FL$^*$ + brick, 26 FL$^*$ + 2-DW(j) and 336 FL; two cells of the lowest row at low doping are drawn as the $d$-SC after a check on a finer mesh (below). The $d$-SC forms two regions, cut apart by the brick at 1/8: an underdoped one of 93 cells at $p = 0.005$–$0.125$ up to $T = 0.0675$, and an overdoped one of 308 cells at $p = 0.13$–$0.305$ up to $T = 0.16$, reached at $p = 0.255$. FL$^*$ lies above both at $p \leq 0.26$, the FL$^*$ + 2-DW(j) at $p = 0.235$–$0.295$ and $T \geq 0.15$, and FL beyond $p = 0.26$–$0.31$. Along the rows: $T = 0.005$: $d$-SC 0.005–0.12 | brick 0.125 | $d$-SC 0.13–0.305 | FL; $T = 0.06$: FL$^*$ 0.01–0.085 | $d$-SC 0.09–0.125 | brick 0.13–0.145 | $d$-SC 0.15–0.285 | FL; $T = 0.09$: FL$^*$ 0.01–0.14 | brick 0.145–0.18 | $d$-SC 0.185–0.27 | FL.

*Variants with bond currents.* Two uniform labels of Figs. 2 and 3 of the main text, FL$^*$ and $d$-SC, include states with bond currents. The figures do not mark those of the FL$^*$; Fig. 3(a) draws those of the $d$-SC as $d$-SC + 2-DW(j). The FL$^*$ carries uniform bond currents, which break time reversal, inversion and $C_4$, at 161 of its 408 cells in Fig. 3(a), 97 of its 327 in Fig. 2(b) and 48 of its 124 in Fig. 2(c), with largest nearest-neighbor currents of $1.9 \times 10^{-4}$ to $1.2 \times 10^{-2}$, and at none of its 116 in Fig. 2(a) (Sec. S5G). And 41 of the 401 $d$-SC cells of Fig. 3(a), near the top of the overdoped dome at $T = 0.0975$–$0.16$ and $p = 0.19$–$0.255$, are $2 \times 2$ states with $B \neq 0$ whose nearest-neighbor bond currents reach $3.4 \times 10^{-3}$ to $1.5 \times 10^{-2}$. Their $\alpha^f_\square$ ($0.21\pi$–$0.47\pi$), $c_\square$, $|\Phi_i|$, $|B_i|$ and electron density are uniform to $10^{-5}$, while $s_\square$ alternates in sign with period 2 along one axis, with $|s_\square| = 0.33$–$0.96$: a type-2 flux lattice (Sec. S3A) that breaks time reversal and $C_4$, as that of the FL$^*$ + 2-DW(j) does, on top of the uniform $d$-wave pairing. They lie below the next state, always an unpaired one, by $3.6 \times 10^{-5}$ to $4.7 \times 10^{-3}$. The production rule labels them $d$-SC, and the counts keep that label, while Fig. 3(a) of the main text draws them as $d$-SC + 2-DW(j); the stored fields hold only the largest nearest-neighbor current of these states, so the pattern of their bond currents is known only through its period-2 flux lattice. One more such state, at the underdoped end of the window at $(T, p) = (0.005, 0.015)$, with currents of only $4.0 \times 10^{-4}$, lies $9.7 \times 10^{-7}$ below the uniform $d$-SC on the $48 \times 48$ mesh but relaxes into it on a finer mesh, and is drawn as the $d$-SC (below); 32 more lie at other values of $\kappa_2$: 3, 4, 10 and 14 in the main set at 0.003, 0.0035, 0.0045 and 0.005, and one in $(0.25, 1, 6, 6.45)$ at 0.006. No $d$-SC on a $1 \times 1$ cell carries a current (Sec. S5D).

*The brick region and its neck.* The brick is the label in one connected region of 59 cells, $T = 0.005$–$0.1125$ and $p = 0.125$–$0.20$: a column at $p = 1/8$ on the rows $T \leq 0.0375$, and above it a band that widens to $p = 0.145$–$0.18$ at

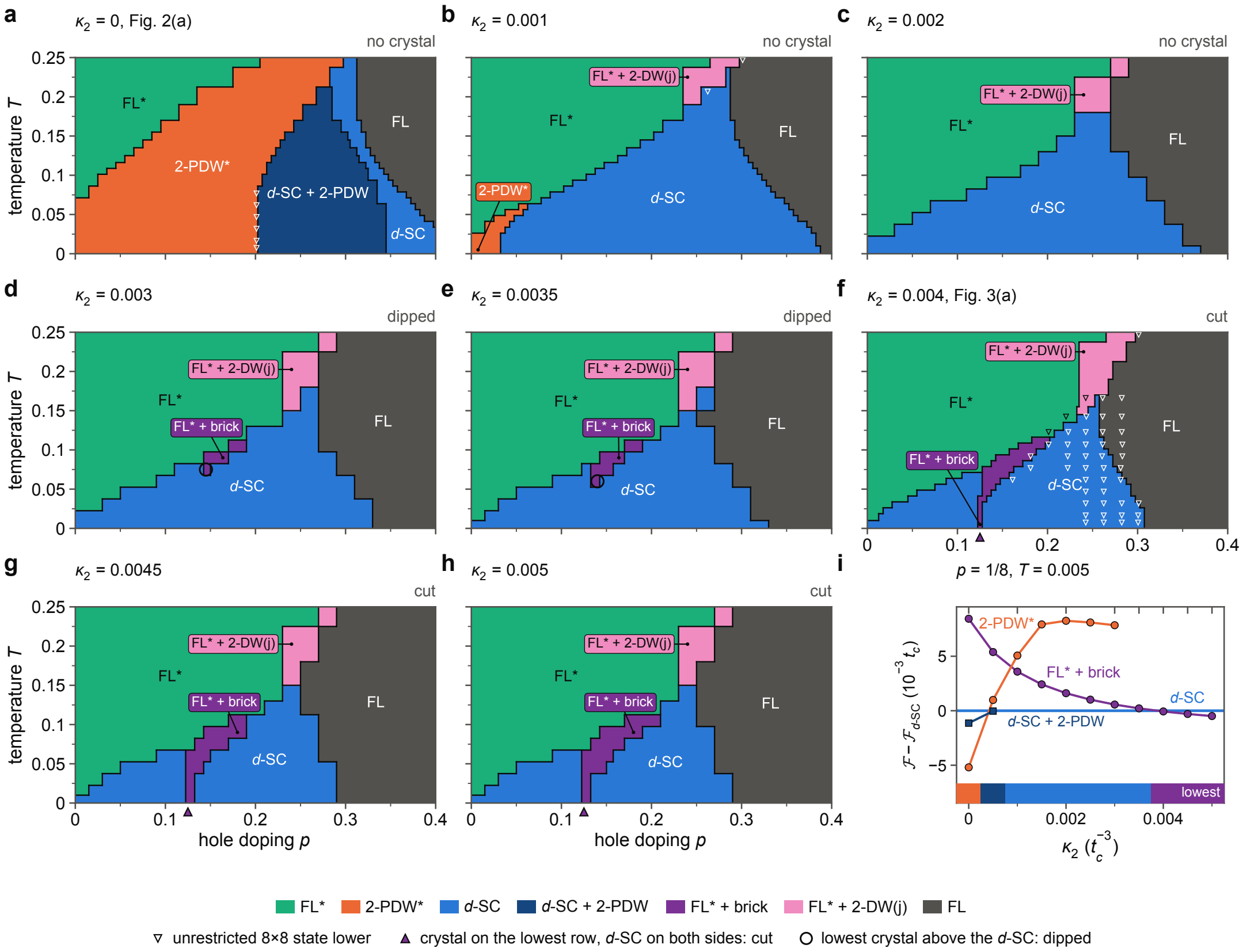


FIG. S5. The $\kappa_2$ series of the main set $(0.3, 1, 7, 7.2)$. (a)–(h) Lowest state at each $(p, T)$ at $\kappa_2 = 0$, 0.001, 0.002, 0.003, 0.0035, 0.004, 0.0045 and 0.005; (a) is Fig. 2(a), (b) Fig. 2(b) and (f) Fig. 3(a) of the main text (whose 41 $2 \times 2$ $d$-SC states with bond currents, drawn there as $d$-SC + 2-DW(j), are drawn here as the $d$-SC), and (a), (b) and (f) are on the refined grid. The shape of the dome as in Fig. S2; a ring marks the crystal above an unbroken dome (dipped), a filled triangle the crystal on the lowest row (cut). (i) The ladder at $(T, p) = (0.005, 1/8)$: $\mathcal{F} - \mathcal{F}_{d\text{-SC}}$ of the 2-PDW$^*$, the FL$^*$ + brick and the $d$-SC + 2-PDW, per site in units of $10^{-3} t_c$, with a bar for the lowest state at each rung (Table S10).

$T = 0.09$ and ends at $T = 0.1125$, $p = 0.185$–$0.20$. The column joins the band through a neck at $T = 0.0375$, the cells $(T, p) = (0.0375, 0.125)$ and $(0.0375, 0.13)$, where the brick leads the $d$-SC by $1.1 \times 10^{-5}$ and $8.3 \times 10^{-5}$. Along the column the brick leads the $d$-SC by $6.5 \times 10^{-5}$ ($T = 0.005$ and $0.015$), $5.8 \times 10^{-5}$ (0.0225), $4.1 \times 10^{-5}$ (0.03) and $1.1 \times 10^{-5}$ (0.0375); at $p = 1/8$ the $d$-SC is lower at $T = 0.045$–$0.0675$ (by $3.3 \times 10^{-5}$ to $3.4 \times 10^{-4}$) and FL$^*$ from 0.075. The smallest lead anywhere in the region is $3.0 \times 10^{-7}$, at $(0.105, 0.195)$. These margins are of the order of the resolution: $1.1\eta_0$ at the neck, where $\eta_0 = 10^{-5}$, and $1.1\eta_0$ at the bottom of the column, where $\eta_0 = 6 \times 10^{-5}$. Whether the region is connected, and whether the column reaches $T \to 0$, are therefore not decided on the $48 \times 48$ mesh. On the $96 \times 96$ mesh (Sec. S4B) every cell of the column and of the neck stays brick. Along the column ($T = 0.005$ to $0.0375$) the leads over the $d$-SC grow slightly, to $7.4 \times 10^{-5}$, $7.1 \times 10^{-5}$, $6.2 \times 10^{-5}$, $4.3 \times 10^{-5}$ and $1.2 \times 10^{-5}$; at $(0.0375, 0.13)$ the lead is $8.3 \times 10^{-5}$ on both meshes. The region stays one connected component. It needs both cells of the neck (without either it falls into two pieces), and the weaker, $(0.0375, 0.125)$, leads by $1.23 \times 10^{-5}$, just above the threshold of $10^{-5}$ below which a $96 \times 96$ lead counts as undecided. With the biases of the finer mesh (fields held fixed; a residual error for metallic states that is not known to be small), the connection is supported but narrow. The checks with every field free return the label's own state at both cells of the neck and at the four cells of the column that were checked (all but $T = 0.0225$), to $3 \times 10^{-12}$ (Sec. S5K).

*The rest of the $96 \times 96$ check.* Of the 344 points evaluated again, one changes its label: at $\kappa_2 = 0.004$ and $(T, p) = (0.0225, 0.305)$ the FL lies below the $d$-SC by $6.2 \times 10^{-6}$ on the finer mesh, where the $d$-SC led by $7.8 \times 10^{-7}$ on $48 \times 48$. The point is undecided on both meshes, and the figure keeps the $d$-SC. Inside the displayed window, leads below $10^{-5}$ on the finer mesh occur at four more points at $\kappa_2 = 0.004$: $(0.015, 0.01)$, FL$^*$ over the $d$-SC by $2.6 \times 10^{-7}$; $(0.06, 0.15)$, $d$-SC over the brick by $6.3 \times 10^{-6}$; $(0.105, 0.195)$, brick over the $d$-SC by $2.9 \times 10^{-7}$; and $(0.225, 0.24)$, FL$^*$ + 2-DW(j) over FL$^*$ by $1.6 \times 10^{-6}$. They also occur at $(0.015, 0.16)$ of the pairing-muted diagram, FL$^*$ + 4-DW over the brick by $7.2 \times 10^{-7}$, and at five points at $\kappa_2 = 0.001$; there are none at $\kappa_2 = 0$. Outside the window they

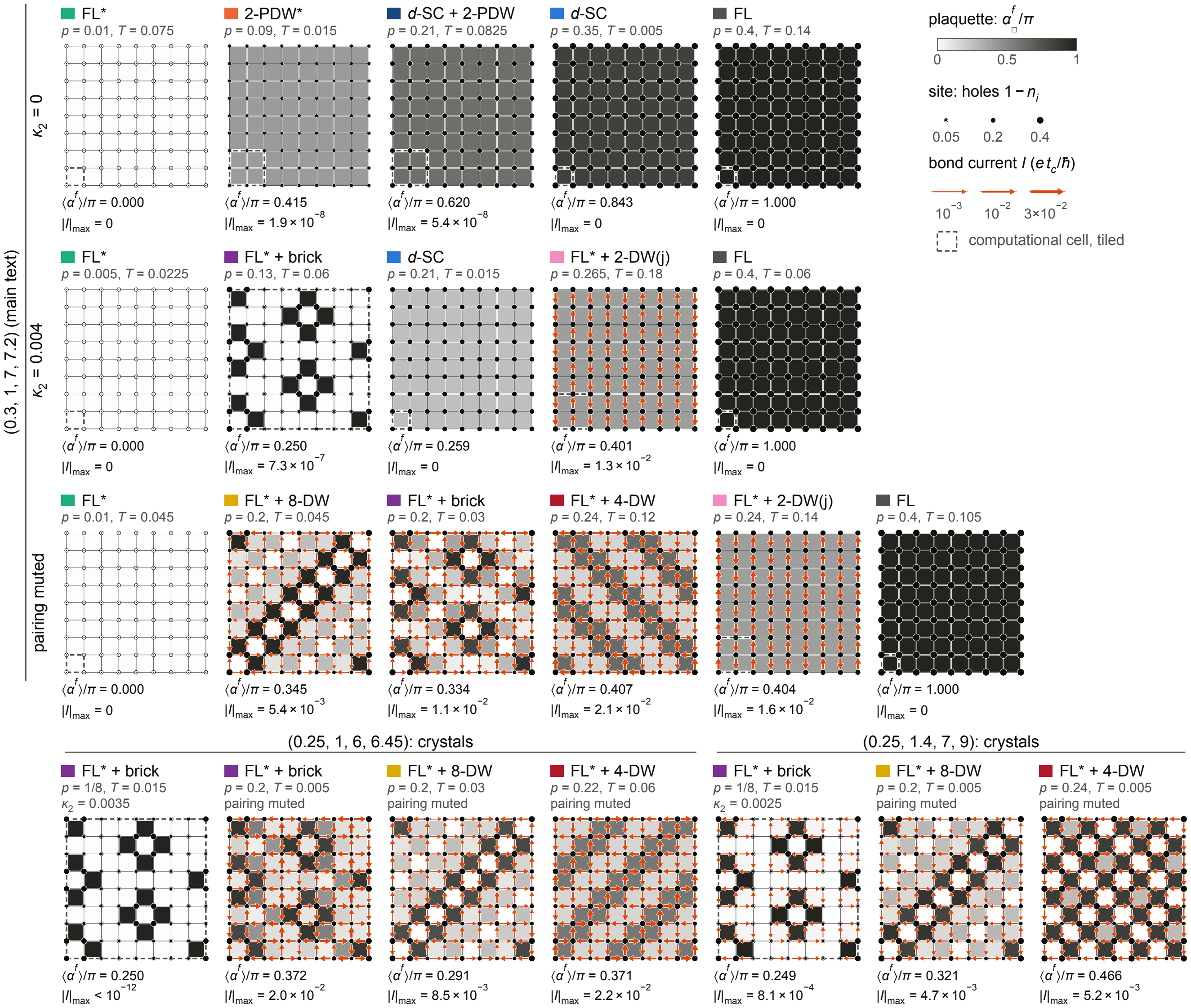


FIG. S6. Flux lattices of lowest states, drawn as in Fig. 2(d) of the main text. Sites are points with area proportional to the hole density $1 - n_i$; plaquettes are shaded by $\alpha^f_\square/\pi$ from white (0) to black (1); arrows give the folded electric current on the nearest bonds (Sec. S4E; scale in the key). Each tile shows a window of the lattice tiled from the computational cell, which is dashed. Above each tile: the state and $(p, T)$; below it: $\langle\alpha^f_\square\rangle/\pi$ and the largest folded current $|I|_{\max}$. Rows: the main set $(0.3, 1, 7, 7.2)$ at $\kappa_2 = 0$ and at 0.004, one tile per phase of Figs. 2(a) and 3(a) of the main text; the main set with pairing muted; the crystals of $(0.25, 1, 6, 6.45)$ (the brick at $\kappa_2 = 0.0035$, and three crystals with pairing muted); and those of $(0.25, 1.4, 7, 9)$ (the brick at $\kappa_2 = 0.0025$, and two with pairing muted). Table S9 gives the numbers. The *d*-SC tiles are $1 \times 1$ states; the $2 \times 2$ *d*-SC with bond currents of Sec. S5F is not drawn, since its folded currents are not stored.

occur at three more points, one in each of these diagrams, all at $(0.3, 0.32)$. All but one of these leads (at $\kappa_2 = 0.001$) were already below $10^{-5}$ on $48 \times 48$: they are ties on boundaries that the finer mesh does not separate. Between the meshes, the lead of each label over the next category changes by less than $\eta_0$ (Sec. S4C) at 333 of the 335 points where that category lies within $10^{-3}$ of the label, and so has a $96 \times 96$ value; at $(0.0225, 0.38)$ and $(0.03, 0.375)$ at $\kappa_2 = 0.001$ the lead of the *d*-SC over FL grows by $1.2\eta_0$ and $1.9\eta_0$. The points where a state on a $12 \times 12$ or $8 \times 6$ cell lies below the label (counted, not drawn) and the marks of the checks with every field free are the same on both meshes. In the standard variant the brick region is again connected (52 cells), through the same neck, which stays brick on the finer mesh.

*The lowest row at low doping.* That evaluation excepted continuously connected pairs, so the cells of the lowest row at low doping where a modulated *d*-SC is lowest were evaluated separately. At $(T, p) = (0.005, 0.02)$ the lowest state on the $48 \times 48$ mesh is a *d*-SC+2-PDW at every $\kappa_2$ from 0.0015 to 0.005 (at 0.001 and below it is the 2-PDW$^*$): a

$2 \times 2$ state whose period-2 pair amplitude, $1.5$–$5.4 \times 10^{-3}$, rides on the uniform $d$-SC, below which it lies by $1.8 \times 10^{-5}$ at $\kappa_2 = 0.0015$, falling smoothly to $6.3 \times 10^{-7}$ at 0.005. At $(0.005, 0.015)$ and $\kappa_2 = 0.004$ the lowest state is the $2 \times 2$ $d$-SC with currents of $4.0 \times 10^{-4}$, $9.7 \times 10^{-7}$ below the uniform $d$-SC. On the $96 \times 96$ mesh with the fields held fixed, each of these nine states lies above the uniform $d$-SC, by $1.5$–$2.8 \times 10^{-5}$. Minimized again on that mesh from its own fields, each relaxes into the uniform $d$-SC, likewise minimized again: the free energies agree to $10^{-13}$, the pair modulation falls below $3.3 \times 10^{-7}$ and the currents below $6 \times 10^{-8}$. The modulation is an artifact of the $48 \times 48$ mesh. Figure 3(a) of the main text and the figures and counts of this Supplemental Material therefore take these nine cells as the uniform $d$-SC, with the margin of the uniform $d$-SC over the lowest state of any other category. Three cells of the $d$-SC + 2-PDW region at $\kappa_2 = 0$, $(T, p) = (0.06, 0.34)$, $(0.03, 0.27)$ and $(0.0825, 0.205)$, which lie $2.2 \times 10^{-7}$, $1.8 \times 10^{-4}$ and $5.3 \times 10^{-4}$ below the uniform $d$-SC on the $48 \times 48$ mesh, keep their leads on the finer mesh, with fixed and with minimized fields, to $2.3 \times 10^{-6}$, and keep their pair modulation: that region is not an artifact of the mesh.

*Temperature scales.* At $T = 0.005$ a weak $d$-SC lies below $\mathrm{FL}^*$ at the lowest dopings, by $7.9 \times 10^{-5}$ at $p = 0.005$, $2.0 \times 10^{-4}$ at 0.01 and $5.1 \times 10^{-4}$ at 0.02, so $\mathrm{FL}^*$ is the label at $p \leq 0.04$ only from $T = 0.015$–$0.0375$ up, and at $p \geq 0.05$ only above $T \approx 0.045$. At $1/8$ the brick leads the $d$-SC by $6.5 \times 10^{-5}$ on the lowest row. The crystal is the label in the window $p = 0.125$–$0.155$ up to $T_X = 0.0974$, the underdoped $d$-SC up to $T_c = 0.0728$, below $T_X$, and the overdoped $d$-SC up to $T_c = 0.165$, above it (rows 0.09–0.0975, 0.0675–0.075 and 0.16–0.18). The crystal at $1/8$ itself melts between $T = 0.0375$ and 0.045.

*Larger cells.* F3 states on $12 \times 12$ and $8 \times 6$ cells lie below the label at 62 cells of the window, by $5.3 \times 10^{-6}$ to $8.4 \times 10^{-4}$, at $p = 0.12$–$0.195$ and $T \leq 0.1125$: below the $d$-SC at 50, the brick at 9 and $\mathrm{FL}^*$ at 3. The largest gap is an $8 \times 6$ crystal $8.4 \times 10^{-4}$ below the $d$-SC at $(0.0975, 0.19)$. They are not drawn; the brick's band above the dome, and the underdoped edge of the overdoped $d$-SC, could therefore move to crystals of other periods on larger cells. At $(0.005, 1/8)$ the lowest F3 state, a square crystal of period 4 on $12 \times 12$, lies $3.2 \times 10^{-4}$ above the brick.

*What does not depend on $\kappa_2$.* The unpaired states, the brick among them, are the same at every $\kappa_2$ and in the pairing-muted diagram [Fig. 2(c) of the main text]; only the paired states move. The bricks in Figs. 2(c), 2(d) and 3(a) of the main text (at $1/8$, and at $p = 0.13$ in 2(d), a point of the refined grid of Fig. 3(a)) are therefore unpaired states of the family of the pairing-muted diagram, and their flux lattices do not depend on the value of $\kappa_2$ at which they become the label.

## G. Electron spectral function of $\mathrm{FL}^*$

*The state of Fig. 3(c), and a state deep in* $\mathrm{FL}^*$*.* The spectral function and the quasiparticle weight $Z_c$ are defined in Sec. S4E. Figure 3(c) of the main text shows the $\mathrm{FL}^*$ just above the dome; we compare it here with one deep in $\mathrm{FL}^*$. Both states are labels of the main diagram at $\kappa_2 = 0.004$ at $p = 0.10$. Deep in $\mathrm{FL}^*$, at $T = 0.15$ (an $\mathrm{FL}^*$ without currents, leading the $\mathrm{FL}^*$ + 8-DW by $7.9 \times 10^{-3}$), the band maximum lies $0.96\,T$ below the Fermi level: there is no Fermi crossing, and along the contour $T$ below the maximum, $Z_c = 0.42$ on the side facing $\Gamma$ and 0.14 on the far side. Above the dome, at $T = 0.0675$ (an $\mathrm{FL}^*$ with uniform bond currents, leading by $2.2 \times 10^{-4}$), one current domain has a single pocket near $(\pm 0.58\pi, \pm 0.58\pi)$, with the band maximum $2.5\,T$ above the Fermi level and $Z_c = 0.42$ on the side facing $\Gamma$ and 0.11 on the far side. On the $480 \times 480$ mesh of Fig. 3(c), the mean of $Z_c$ over the points of the contour within 0.01 of the Fermi level is 0.40 on the side facing $\Gamma$ and 0.15 on the far side, a ratio of 2.7 per point of the contour; the far side holds more such points (781 against 287), so that the weight summed over each side is about the same. Followed to $T = 0.001$, both end in the same state, with currents: one pocket per current domain, of area $1.03 \times p/2$ per spin on the $240 \times 240$ and $480 \times 480$ meshes (1.007 on the $48 \times 48$ mesh of the minimization, where its hole count is $p/2$ to $10^{-10}$), and $Z_c = 0.47$ and 0.092. The quasiparticles on the side of the pocket that faces the zone center thus carry more electron weight than those on its far side, so that the pocket is brightest there and looks like an arc; its back is less suppressed than in Refs. [1, 4], where it nearly vanishes.

*Bond currents and the single pocket.* The single pocket comes with uniform bond currents, which break $C_4$ and time reversal; a state symmetric under $C_4$ would have its band maximum at four equivalent momenta. Since a domain has no pocket at the opposite momentum, the currents break inversion too. In the main diagram at $\kappa_2 = 0.004$, 161 of the 408 $\mathrm{FL}^*$ cells of Fig. 3(a) of the main text carry such currents; along $p = 0.10$ the $\mathrm{FL}^*$ carries them from the top of the dome, $T = 0.0675$, to $T = 0.105$, and is current-free from 0.1125 up. Of the two continuations of the deep state to $T = 0.001$, the stored one stays free of currents, and the one started with a small twist ends with currents, $6.2 \times 10^{-3}$ lower, and is kept; both continuations of the state above the dome end in that same state. The pockets at $T = 0.001$ are resolved by the $240 \times 240$ mesh but come from a state minimized on $48 \times 48$.

*The currents on finer meshes.* On the $48 \times 48$ mesh a uniform shift of the $f$ bond phases is a symmetry only in steps of $2\pi/48$, and stored states at $T = 0.005$ keep net currents of up to $1.2 \times 10^{-3}$ (Sec. S4E), more than the smallest bond currents of the $\mathrm{FL}^*$ labels, $1.9 \times 10^{-4}$. To test whether the currents of the $\mathrm{FL}^*$ are errors of the mesh, 17 $\mathrm{FL}^*$ points of Fig. 3(a) of the main text were minimized again with the solver of the diagrams on $48 \times 48$, $96 \times 96$,

TABLE S11. The shape of the dome in every production diagram, from the labels (cut and dipped as in Sec. S5A; ends: a crystal is the label on the lowest row but its run is not adjoined by the $d$-SC on both sides; none: no crystal is a label). Dash: not computed.

| $\kappa_2$ | $(0.3, 1, 7, 7.2)$ | $(0.25, 1, 6, 6.45)$ | $(0.25, 1.4, 7, 9)$ |
| --- | --- | --- | --- |
| 0–0.0015 | none | none | none |
| 0.002 | none | none | dipped |
| 0.0025 | none | none | cut |
| 0.003 | dipped | dipped | cut |
| 0.0035 | dipped | cut | cut |
| 0.004 | cut | cut | cut |
| 0.0045 | cut | ends | ends |
| 0.005 | cut | ends | ends |
| 0.0055, 0.006 | — | ends | — |
| pairing muted | crystal, no dome | crystal, no dome | crystal, no dome |

$192 \times 192$ and $384 \times 384$ meshes: the 8 with the smallest bond currents at $p \geq 0.05$ and the 4 with the largest bond currents, the point above the dome of Fig. 3(c), and the 4 current-free points nearest to current-carrying ones. On the $48 \times 48$ mesh every point was started from every stored $FL^*$ state of the set, the current-free ones also with their $f$ bond phases shifted by 0.05 along $x$ and $-0.05$ along $y$; on each finer mesh, from the lowest state of the previous mesh, from that state with its $f$ bond phases set to zero, and from this current-free state with its $f$ bond phases shifted by $\pm 0.05$ along $x$ and $\mp 0.05$ along $y$. On the $48 \times 48$ mesh all 17 reproduce the table, to $4 \times 10^{-15}$. At the 13 current-carrying points ($T = 0.045$–$0.14$) the lowest state keeps its currents on every mesh: from $48 \times 48$ to $384 \times 384$ its gain over the current-free state, $1.3 \times 10^{-7}$ to $6.5 \times 10^{-3}$, changes by at most $1.5 \times 10^{-9}$, its $f$ bond phases, up to the sign that labels the current domain, by at most $2.3 \times 10^{-7}$, and its largest bond current, $5.6 \times 10^{-4}$ to $1.16 \times 10^{-2}$, by at most a relative $1.5 \times 10^{-5}$. Its net current is below $3.1 \times 10^{-8}$ on the $48 \times 48$ mesh and $2.8 \times 10^{-9}$ on the finer ones. The 4 current-free points stay free of currents from every start. The currents of these $FL^*$ states, among them the eight smallest at $p \geq 0.05$, are therefore properties of the saddle point, not errors of the mesh; the four current-carrying $FL^*$ labels at $p < 0.05$, with currents down to $1.9 \times 10^{-4}$, and 144 others were not recomputed. The gains are smallest where the currents are smallest: at the 8 points with the smallest currents, 7 of which are the warmest current-carrying $FL^*$ points of their dopings, they are $1.3 \times 10^{-7}$ to $1.6 \times 10^{-4}$ (below $2 \times 10^{-6}$ at four), against $1.6 \times 10^{-3}$ to $6.5 \times 10^{-3}$ at the other five, as for currents that set in continuously on cooling. In the state above the dome, minimized on the $384 \times 384$ mesh, and in its stored continuation to $T = 0.001$ (minimized on $48 \times 48$), the particle bands at $\boldsymbol{k}$ and $-\boldsymbol{k}$ differ by up to 0.49 and $0.64\,t_c$ (on a $192 \times 192$ mesh); at $T = 0.0675$ the band maximum of the current domain lies $2.5\,T$ above the Fermi level, and the band at the opposite momentum $0.30\,t_c$ below it. A current domain thus breaks inversion as well as time reversal. Second-harmonic generation detects inversion breaking in the pseudogap regime of $YBa_2Cu_3O_y$ [37]; we have not computed that response.

*Comparison with published work.* Published mean-field studies of ancilla models [1, 3–5] decouple the exchanges in other channels or keep the moduli of the bond fields self-consistent, so their numbers cannot be compared with ours directly. The closest comparison is with the pockets of $FL^*$: those studies find hole pockets with the Luttinger count of the small Fermi surface and weight concentrated on the side facing $\Gamma$, which appear as arcs [1, 4]. Our pockets share the Luttinger count and the larger weight per quasiparticle on the side facing $\Gamma$, but not the near-absence of the back: summed over each side, their weight is about the same. The spectra that were not computed are listed in Sec. S4E.

## H. Robustness across coupling sets, variants and $\kappa_2$

*The corroborating sets.* Both corroborating sets repeat the sequence of the main set (Table S11, Fig. S2). At $\kappa_2 = 0$ the 2-$PDW^*$ covers the underdoped side and no crystal is a label. The $\kappa_2$ term removes the 2-$PDW^*$ first (at 1/8 by $\kappa_2 = 0.002$ in $(0.25, 1, 6, 6.45)$ and by 0.0005 in $(0.25, 1.4, 7, 9)$, as in the main set) and then lets the brick cut the dome at 1/8, from $\kappa_2 = 0.0035$ and 0.0025, against 0.004 in the main set (Table S10). The brick at 1/8 is the same flux lattice in all three sets (Table S9). At larger $\kappa_2$ the crystal's run on the lowest row is no longer adjoined by the $d$-SC on both sides, from 0.0045 in both sets: in $(0.25, 1, 6, 6.45)$ a paired brick (an $SC^*$ with a pair-density wave and the brick) takes $p = 0.14$–$0.145$ on its overdoped side, and in $(0.25, 1.4, 7, 9)$ an $FL^*$ + 8-DW takes $p = 0.10$ on its underdoped side and the underdoped $d$-SC disappears below the crystal's dopings. In all 38 diagrams, wherever a crystal and a dome coexist, the overdoped flank outlasts the crystal. The static margin at the first cut rung is

TABLE S12. Points of the main set at which the label of the standard variant (irregular $8 \times 8$ states kept) differs from that of the regular variant (this paper): the two labels, the number $n$ of points of each kind, their temperatures and dopings, and $\Delta\mathcal{F} = \mathcal{F}_{\text{regular}} - \mathcal{F}_{\text{standard}}$ per site. There are no differences at $\kappa_2 = 0$–$0.003$.

| diagram | points | standard | regular | $n$ | $T$ | $p$ | $\Delta\mathcal{F}$ $(t_c)$ |
|---|---|---|---|---|---|---|---|
| $\kappa_2 = 0.0035$ | 1 | $FL^* + $ 8-DW | $d$-SC | 1 | 0.075 | 0.125 | $1.4 \times 10^{-4}$ |
| $\kappa_2 = 0.004$ | 17 | $FL^* + $ 8-DW | $d$-SC | 8 | 0.0675–0.105 | 0.115–0.2 | $2.3 \times 10^{-5}$–$2.6 \times 10^{-4}$ |
| | | $FL^* + $ 8-DW | $FL^* + $ brick | 7 | 0.075–0.1125 | 0.13–0.2 | $4.7 \times 10^{-6}$–$2.9 \times 10^{-4}$ |
| | | $FL^* + $ 8-DW | $FL^*$ | 1 | 0.075 | 0.125 | $3.4 \times 10^{-4}$ |
| | | $FL^* + $ 2-DW | $FL^* + $ 2-DW(j) | 1 | 0.18 | 0.25 | $3.6 \times 10^{-13}$ |
| $\kappa_2 = 0.0045$ | 7 | $FL^* + $ 8-DW | $d$-SC | 5 | 0.03–0.105 | 0.16–0.2 | $6.0 \times 10^{-6}$–$3.5 \times 10^{-4}$ |
| | | $FL^* + $ 8-DW | $FL^*$ | 1 | 0.075 | 0.125 | $3.4 \times 10^{-4}$ |
| | | $FL^* + $ 8-DW | $FL^* + $ brick | 1 | 0.09 | 0.18 | $2.8 \times 10^{-4}$ |
| $\kappa_2 = 0.005$ | 15 | $FL^* + $ 8-DW | $d$-SC | 10 | 0.005–0.075 | 0.12–0.18 | $4.9 \times 10^{-5}$–$5.7 \times 10^{-4}$ |
| | | $FL^* + $ 8-DW | $FL^*$ | 2 | 0.075 | 0.12–0.125 | $1.3 \times 10^{-5}$–$3.4 \times 10^{-4}$ |
| | | $FL^* + $ 8-DW | $FL^* + $ brick | 2 | 0.09–0.105 | 0.18–0.2 | $2.8 \times 10^{-4}$–$5.3 \times 10^{-4}$ |
| | | $FL^* + $ brick | $d$-SC | 1 | 0.075 | 0.2 | $1.3 \times 10^{-6}$ |
| pairing muted | 40 | $FL^* + $ 8-DW | $FL^* + $ brick | 24 | 0.005–0.105 | 0.12–0.22 | $1.4 \times 10^{-5}$–$5.4 \times 10^{-3}$ |
| | | $FL^* + $ 8-DW | $FL^* + $ 4-DW | 11 | 0.005–0.12 | 0.16–0.24 | $3.5 \times 10^{-5}$–$3.0 \times 10^{-3}$ |
| | | $FL^* + $ 8-DW | $FL^*$ | 2 | 0.075 | 0.12–0.125 | $1.3 \times 10^{-5}$–$3.4 \times 10^{-4}$ |
| | | $FL^* + $ brick | $FL^* + $ 8-DW | 1 | 0.105 | 0.22 | $1.3 \times 10^{-3}$ |
| | | $FL^* + $ brick | $FL^* + $ 4-DW | 1 | 0.12 | 0.22 | $4.7 \times 10^{-4}$ |
| | | $FL^* + $ 8-DW | $FL^* + $ 2-DW(j) | 1 | 0.14 | 0.24 | $9.5 \times 10^{-5}$ |

$6.5 \times 10^{-5}$ over the $d$-SC in the main set, and $5.8 \times 10^{-5}$ (undecided) and $1.1 \times 10^{-4}$ over a period-16 crystal in the corroborating sets.

*Sensitivity to $\kappa_2$.* The cut appears in a window of $\kappa_2$ in each set: 0.004–0.005 in the main set (the computed end of its series), 0.0035–0.004 in $(0.25, 1, 6, 6.45)$ and 0.0025–0.004 in $(0.25, 1.4, 7, 9)$. Below the window the brick is above the $d$-SC at 1/8; above it the underdoped flank recedes. A cut dome therefore needs the probe within a window of $\kappa_2$, from the crossing at 1/8 (Table S10) to below the first rung marked “ends”: about 0.001 wide in $(0.25, 1, 6, 6.45)$, about 0.002 in $(0.25, 1.4, 7, 9)$, and at least 0.0011 in the main set, whose series ends at 0.005.

*Standard and regular variants.* The regular variant of the join, used throughout, refuses irregular $8 \times 8$ states; the standard variant keeps them (Sec. S4B). For the main set the two agree at every point at $\kappa_2 = 0$–$0.003$. They differ at 1 point at $\kappa_2 = 0.0035$, 17 at 0.004, 7 at 0.0045, 15 at 0.005 and 40 of the pairing-muted diagram (Fig. S7, Table S12). Apart from one exact tie (an $FL^* + $ 2-DW against the $FL^* + $ 2-DW(j) at $\kappa_2 = 0.004$), the standard labels that differ are irregular $8 \times 8$ states, 76 of the 80 of them an $FL^* + $ 8-DW, lower than the regular labels by up to $5.7 \times 10^{-4}$ at $\kappa_2 > 0$ and $5.4 \times 10^{-3}$ with pairing muted. In the standard variant the brick at $\kappa_2 = 0.004$ is again one connected region (52 cells), through the same neck at $T = 0.0375$. These irregular states lie close to the regular labels, at most $3.4 \times 10^{-4}$ below them at $\kappa_2 = 0.004$ (Table S12), and irregular minima are many (Sec. S5I): a nearly degenerate landscape, which may reflect glassiness or a tendency toward incommensurate density waves, neither of which periodic cells can represent. We report the regular variant, whose crystals have a definite period and flux pattern, and list the differences here. Of the diagrams of the corroborating sets in Fig. S2, the variants differ in the pairing-muted ones (25 and 18 points) and at 2 points of $(0.25, 1, 6, 6.45)$ at $\kappa_2 = 0.0035$, ties between the $FL^* + $ 2-DW and the $FL^* + $ 2-DW(j) to $7 \times 10^{-14}$; their other rungs were not compared.

## I. Near-degenerate arrangements, and glassiness

The unpaired sector near 1/8 has many nearly degenerate states. The words “glass” and “jamming” below are our reading of the numbers, not results of a calculation designed to test them.

*The objects.* All crystals are packings of one composite: a $2 \times 2$ hole puddle whose four internal frame links are reversed, which puts flux $\pi$ on its four rim plaquettes and none inside, with no winding of $\Phi$ (Sec. S3D). In the brick at 1/8 each puddle binds 2.0 holes, 1.24 of them on its own sites (Sec. S5D), so the puddles lie about $\sqrt{2/p}$ apart, four lattice spacings at 1/8.

*Evidence for a rugged landscape.*

1. *The composite costs more than its arrangement.* At $(0.005, 1/8)$ the brick gains $5.7 \times 10^{-3}$ over the uniform $FL^*$ in the main set ($3.1$ and $2.6 \times 10^{-3}$ in the corroborating sets), while the next crystal lies only $3.2 \times 10^{-4}$ above

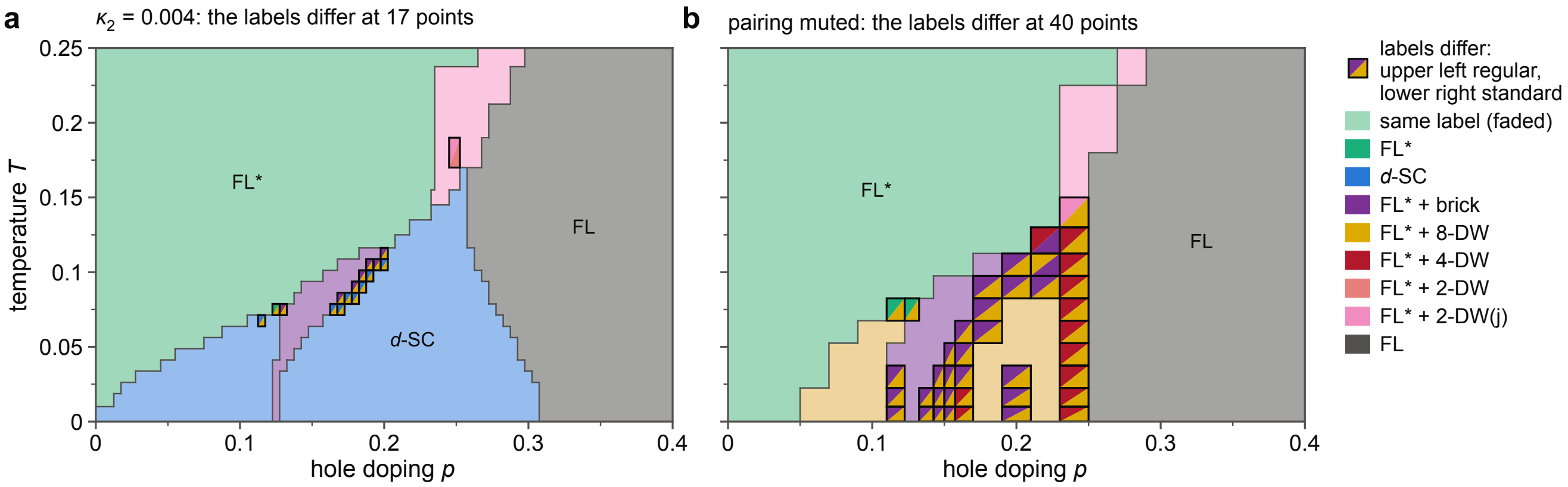


FIG. S7. Regular against standard variant of the join, main set $(0.3, 1, 7, 7.2)$: (a) $\kappa_2 = 0.004$, where the labels differ at 17 points; (b) pairing muted, 40 points. A cell where they differ is split: upper left the regular label (this paper), lower right the standard one. Cells where they agree are faded. Table S12 lists the differences.

it ($5.8 \times 10^{-5}$ and $1.1 \times 10^{-4}$; Table S8): the energy that makes the composites is 18 to 54 times the energy that orders them. Over the 82 crystal cells of the pairing-muted diagram of the main set, the gain over $\mathrm{FL}^*$ has median $3.6 \times 10^{-3}$ and the lead over the next crystal median $1.6 \times 10^{-4}$, ranging down to $2.6 \times 10^{-7}$.

2. *The period depends on the cell.* Crystals on $12 \times 12$ and $8 \times 6$ cells lie below the $8 \times 8$ label at 64 of the 312 cells of that diagram, by up to $7.6 \times 10^{-3}$, with periods 3, 6 and 12 (Sec. S5C).

3. *Many irregular minima.* The regular join refused 21,785 unpaired and 15,463 paired $8 \times 8$ records as irregular (Table S6); where they are lowest, the standard and regular labels differ, by up to $5.4 \times 10^{-3}$ (Sec. S5H). With every field free the lowest state is irregular at 19 of the 101 points checked at $\kappa_2 = 0.004$ (Sec. S5K).

4. *Rarely reached minima.* The lowest state of 89 of the 312 cells of the pairing-muted diagram of the main set, and of 57 of the 1,230 cells at $\kappa_2 = 0.004$, was reached by a single start.

*What it means.* Within the saddle point, the unpaired sector near $1/8$ is a landscape of many local minima, packings of composites of flux and holes that differ by $10^{-7}$ to a few $10^{-4}$ per site. A search ends in whichever packing it reaches, and moving a composite means unbinding holes from flux, so the packings are separated by barriers; we call this jamming. In a type-II superconductor, flux enters as quanta bound to a suppressed condensate [31], and with quenched disorder the vortex lattice can give way to a vortex glass, a phase in which the vortices are frozen without long-range order [38, 39]. The analogy is limited. Our model contains no disorder, so what we find is the near-degeneracy of a clean system, not a glass; and the composites are not vortices: they have no winding of $\Phi$, carry flux $\pi$ and bind two holes each. Being charged, they couple directly to dopant potentials and to the Coulomb repulsion, neither of which the model contains, and either can overturn differences of $10^{-5}$–$10^{-4}$ per site. With quenched disorder, long-range order of one packing should then give way to short-range order, possibly with a vestigial nematic order of the puddle chains [40], as in the short-range charge order of most cuprate families [41, 42]; the long-range period-4 order of $\mathrm{La}_{2-x}\mathrm{Ba}_x\mathrm{CuO}_4$ is pinned by a lattice distortion [43, 44] that the model lacks. Fluctuations point the same way: the configurational entropy of the packings is not in the Gaussian free energy, and at $T = 0.03$ an entropy of only $10^{-2}$ per site is worth $3 \times 10^{-4}$, comparable to the differences between packings but far less than the energy of a composite. We therefore expect a liquid or glass of intact composites, rather than one particular crystal, over much of the range where crystals appear. Monte Carlo simulations of a thermal $SU(2)$ lattice gauge theory with a fundamental Higgs field, which find intertwined orders arising from vortices with halos of charge order [17], are a natural place to test this.

*What not to take literally, and what is robust.* The specific patterns are not predictions. The $8 \times 8$ cell holds exactly four two-hole puddles at $1/8$, so part of the stability of the brick there may be commensuration; larger square cells than $12 \times 12$ are out of reach, and paired states were computed on $8 \times 8$ cells only. The absence of stripes uniform along one axis is a limit of the method, not a result: a period-4 stripe at $1/8$ would need composites of one hole, which a spin-singlet Gaussian state cannot bind. What is robust is the composite itself (flux $\pi$ on four rim plaquettes around one puddle per about two doped holes, with no Higgs vortex), its spacing $\sqrt{2/p}$, the mean flux of Eq. (S70) (0.61–1.08 times $2p$), and the hierarchy of Table S8. Numerical studies of the Hubbard and $t$–$J$ models find a similar

TABLE S13. Checks with every field free in the main set: the lowest unrestricted state against the label at each point. No change: the label's own state is returned (to $10^{-7}$). Lower, same label: a lower state of the same category. Label changes: a regular, single-phase state of another category is lower. Irregular: the lowest state is irregular (it is counted, not marked). Marks: points where a regular, single-phase state lies more than $10^{-7}$ below the label, all inside the window of the figures; a mark can fall at an irregular point when a regular state is lower too.

| $\kappa_2$ | points | no change | lower, same label | label changes | irregular | marks |
|---|---|---|---|---|---|---|
| 0 | 11 | 5 | 0 | 1 | 5 | 6 |
| 0.001 | 20 | 18 | 1 | 1 | 0 | 2 |
| 0.004 | 101 | 44 | 8 | 30 | 19 | 46 |

near-degeneracy between stripe arrangements and pairing patterns [45–49], with stripes of different periods $5 \times 10^{-4}t$ to $4 \times 10^{-3}t$ per site apart [48]. Here the near-degeneracy has two levels. Arrangements of the composites lie within $10^{-7}$ to a few $10^{-4}\,t_c$ per site of one another, far closer than the stripes of those studies. The competition between the crystals and the paired states, the near-degeneracy of the main text, is wider: at $p = 1/8$ and $\kappa_2 = 0$ the brick lies $6.0$–$8.4 \times 10^{-3}\,t_c$ above the $d$-SC and $1.2$–$1.4 \times 10^{-2}\,t_c$ above the lowest paired state (Tables S8 and S10), 8–17% of the $f$ layer's Lieb gain.

## J. Transitions

*Orders of the boundaries.* A boundary between neighboring dopings of a row is first order if both states are stored on both sides of it, a metastable branch beyond the boundary, with a jump of their order parameters. By this sign, in the main set:

- $d$-SC $\to$ FL along $p$ is first order everywhere: at all 24 such boundaries at $\kappa_2 = 0$ and all 20 at 0.004, a metastable $d$-SC is stored beyond the boundary and FL before it. At the crossing the $d$-SC still has $|\Phi|$ of 1.25–1.84 ($\kappa_2 = 0$) and 1.44–2.12 (0.004), against 0 in FL, and its flux jumps from $0.68$–$0.91\pi$ and $0.39$–$0.66\pi$ to $\pi$.

- $\mathrm{FL}^*$ $\to$ $d$-SC at $\kappa_2 = 0.004$ (11 boundaries, $T = 0.015$–$0.14$) is first order: a metastable $d$-SC is stored on the $\mathrm{FL}^*$ side at 10, and $|B|$ of the $d$-SC at the boundary is 0.41–1.28.

- The crystals appear and melt at first order: at every boundary of the brick with the $d$-SC (24) and with $\mathrm{FL}^*$ (6) at $\kappa_2 = 0.004$, and at every boundary between crystals, with $\mathrm{FL}^*$ and with FL in the pairing-muted diagram, both states are stored on both sides.

- $\text{2-PDW}^*$ $\to$ $d$-SC+2-PDW at $\kappa_2 = 0$ (22 boundaries) is first order by the same sign, while $d$-SC+2-PDW $\to$ $d$-SC (22) shows the signs of a continuous transition: the $d$-SC + 2-PDW is never stored on the $d$-SC side.

- The onsets of the $\text{2-PDW}^*$ from $\mathrm{FL}^*$ at $\kappa_2 = 0$ (16 boundaries) and of the $\mathrm{FL}^*$ + 2-DW(j) from $\mathrm{FL}^*$ (7 at $\kappa_2 = 0.004$, 5 with pairing muted) show them too: the ordered state is never stored on the $\mathrm{FL}^*$ side. These are mean-field signs only; the order of these transitions has not been checked further.

- Along $T$, at the top of the $d$-SC at each doping (55 columns at $\kappa_2 = 0.004$, 40 at $\kappa_2 = 0$), a metastable $d$-SC is stored on the row above at 51 and 39 of them.

Nothing in these diagrams moves the boundary between $d$-SC and FL toward continuity. In the absence of convex-hull windows (Sec. S4C), the coexistence ranges that these first-order boundaries imply are not drawn.

## K. Checks with every field free

*Protocol.* At 132 points of the main set, 11 at $\kappa_2 = 0$, 20 at 0.001 and 101 at 0.004, the search with every field free on $8 \times 8$ cells was run with the start protocol of Sec. S4B (2,112 records, 2,111 accepted). Its lowest state at each point is compared with the label. The points lie where the competition is close, so they are not a random sample.

*$\kappa_2 = 0$ and 0.001.* At $\kappa_2 = 0$ the labels hold except at $p = 0.20$, $T = 0.005$–$0.075$, where a regular PDW + 4-DW lies $0.8$–$3.5 \times 10^{-5}$ below the 2-PDW$^*$ (6 marks; at 5 of them an irregular PDW state is lower still, by up to $3.8 \times 10^{-5}$). These margins are of the size of the correction for the mesh of the $g$ layer, which only states with $B = 0$, the label among them, receive (Sec. S4B); the lower states carry a weak $B$ (root-mean-square 0.21–0.25). Compared on the same mesh without that correction, the regular states lead by only $0.04$–$0.9 \times 10^{-5}$ and the irregular ones by $0.4$–$1.4 \times 10^{-5}$, below $\eta_0$: these points are undecided. At 0.001 a $d$-SC + PDW + stripe lies $2.3 \times 10^{-3}$ below the $d$-SC at $(T, p) = (0.2, 0.26)$, and a density-modulated FL with $B \neq 0$ lies $2.0 \times 10^{-3}$ below FL at $(0.25, 0.30)$; the other 18 points do not change.

*The overdoped side at $\kappa_2 = 0.004$: a caveat.* At $\kappa_2 = 0.004$ the restricted families are not reliable at $p \geq 0.22$, at any temperature, nor at $p \geq 0.16$ above $T \approx 0.045$. All 41 points checked at $p \geq 0.22$ are marked: there, regular states with $B \neq 0$ and a strong density modulation (contrast 0.21–0.26), which no restricted family contains (Sec. S4B), lie $2.0$–$8.3 \times 10^{-3}$ below the label. They are $d$-SC + PDW + stripe states, mostly at $T \leq 0.06$ (16 of the 17 marks there), and density-modulated FL with $B \neq 0$, mostly at $T \geq 0.075$ (16 of 24). At $p < 0.22$ there are 5 marks, all $d$-SC + PDW + stripe: $1.1 \times 10^{-5}$ below the label at $(0.06, 0.16)$ and $1.4$–$3.1 \times 10^{-3}$ at $T = 0.075$–$0.12$, $p = 0.18$–$0.20$. At 19 points, at $p = 0.12$–$0.22$ and $T = 0.015$–$0.12$, the lowest state with every field free is irregular (contrast 0.22–0.42) and lies $4.7 \times 10^{-5}$ to $5.4 \times 10^{-3}$ below the label; 8 of them carry a mark, because a regular state lies below the label too, and the other 11 are counted but not marked. In this region the labels of Fig. 3(a) of the main text, the overdoped $d$-SC, FL, the FL$^*$ + 2-DW(j) and the upper end of the brick's band, are the lowest restricted states, not the lowest states of the functional; of the 26 FL$^*$ + 2-DW(j) cells one was checked, $(0.16, 0.24)$, and there a regular $d$-SC + PDW + stripe lies $4.5 \times 10^{-3}$ below the label. We keep them as computed; Fig. S2(c) marks the points where a regular state with every field free lies lower, and the figures of the main text do not; a family of $8 \times 8$ states with $B \neq 0$ for the overdoped side was not run.

*The cut at* 1/8. At 20 of the 22 points checked in the brick's column and neck region ($p = 0.125$–$0.14$, $T \leq 0.06$; the column proper is $p = 1/8$, $T \leq 0.0375$, Sec. S5F) the runs with every field free return the label's own state, brick or $d$-SC, to $3 \times 10^{-12}$, including both cells of the neck at $T = 0.0375$. The two exceptions are irregular: at $(0.03, 0.13)$ a PDW + 8-DW lies $2.1 \times 10^{-4}$ below the $d$-SC, and at $(0.0525, 0.14)$ a $d$-SC + PDW + 4-DW lies $4.7 \times 10^{-5}$ below the brick. No paired $8 \times 8$ state is a label at $\kappa_2 = 0.004$ in either variant of the join. Over all 23 checked points where the brick is the label, the runs with every field free return the brick at 17. At the other 6 an irregular state is lower: paired at $(0.0525, 0.14)$ and $(0.09, 0.145)$ (a PDW + 8-DW, $3.5 \times 10^{-4}$ below), and a density-modulated FL with $B \neq 0$ at four points at $p = 0.145$–$0.18$, $T = 0.06$–$0.105$, by up to $3.0 \times 10^{-3}$; at one of these, $(0.09, 0.18)$, a regular $d$-SC + PDW + stripe lies $1.9 \times 10^{-3}$ below the brick as well, and is marked. One further state, not yet verified, lies next to the column: an FL with $B$ of root-mean-square 0.68, carried from the set $(0.3, 1, 7, 7)$, lies $4.0 \times 10^{-4}$ below the $d$-SC at $(0.03, 0.14)$; the identity that checks such carried states was not applied to it.

*What the lower states look like.* The figures show the lowest states of the restricted families; the states of this section are recorded here and not drawn. Along each row, we compare each lower state with the lower convex hull of the labels' free energies (Sec. S4C), which a mixture of labeled phases reaches. At $\kappa_2 = 0$ and 0.001 every lower state lies above that hull, by $4 \times 10^{-4}$ to $10^{-2}$. At $\kappa_2 = 0.004$, 23 states with $B \neq 0$ and period 4 or 8 lie below it, by $5.4 \times 10^{-5}$ to $2.7 \times 10^{-3}$. Five are irregular crystals of puddles at $p = 0.13$–$0.16$. The other 18 are regular stripes of period 4 at $p = 0.22$–$0.28$: one row in four is hole-rich, with electron density 0.55–0.62 and $\Phi \approx 0$, and the other rows follow the mean density (0.77–0.84). They are paired at $T \leq 0.06$ ($d$-SC + 4-stripe) and unpaired above (FL + 4-stripe). In the stripe at $(T, p) = (0.005, 0.24)$ the hole-rich row has $|B| = 2.39$ and $\alpha^f_\square \approx 0.95\pi$, close to the uniform FL at its density ($|B| = 2.62$, flux $\pi$), while the hole-poor rows pair three to six times more weakly than the uniform $d$-SC at their density, with $\alpha^f_\square \approx 0.03\pi$ against $0.17\pi$; the other stripes examined, at $(0.03, 0.24)$, $(0.06, 0.24)$, $(0.075, 0.24)$ and $(0.005, 0.28)$, have similar hole-rich rows. These states thus resemble a separation, on the scale of the cell, into FL-like and $d$-SC-like regions, rather than an order of a new kind. They are not the separation into the phases at the ends of the hull, the $d$-SC at $p = 0.17$ and FL at 0.37: their hole-rich share stays at one row in four, where the lever rule would give 35–65%, and lying below the hull, they gain from their walls on $8 \times 8$ cells. Whether they coarsen on longer cells ($16 \times 4$, which allow periods up to 16 across the stripe) was not tested. None of the lower regular states has its pairing only at nonzero momentum with a period longer than 2, and in the five stripes above, the $d$-wave pair amplitude keeps one sign across the hole-rich rows: they are not long-period pair-density waves. The only lower state whose pair field must change sign is irregular: an 8-PDW + 4-DW + 8-DW(j) with $B \neq 0$ at $(0.015, 0.155)$, $2.4 \times 10^{-4}$ below the $d$-SC, reached from a single start.

*The pairing-muted diagram.* Unpaired states with $B \neq 0$ found in these checks lie below the label of the pairing-muted diagram at 47 points (18 of them regular), by up to $1.1 \times 10^{-2}$ at $p = 0.22$–$0.26$ and $T = 0.045$–$0.09$, and below its hull at 8. The statement that every density wave of the pairing-muted diagram has $B = 0$ [Fig. 2(c) of the main text] therefore holds for its labels, the lowest states of the restricted families, and not for every saddle point of the functional.

*The corroborating set* $(0.25, 1.4, 7, 9)$. It was checked with every field free at 319 points on nine rungs of $\kappa_2$. At 293 a lower state was found: at 248 above the hull of the labels of its row, at 16 within $2 \times 10^{-5}$ of it and at 29 below it. Those 29 are an $\mathrm{FL}^* + 8$-DW with $B = 0$ at $p = 0.155$–$0.16$ (17 entries), an unpaired crystal with $B \neq 0$ at $(T, p) = (0.045, 0.14)$ on four rungs, and $d$-SC stripes at $p = 0.24$–$0.26$, $T \leq 0.015$, $\kappa_2 \geq 0.0025$ (8 entries), the counterparts of the stripes of the main set. With pairing muted, 70 states lie below the label and 8 below the hull. The set $(0.25, 1, 6, 6.45)$ was not checked.

## L. Limits of the method

The results rest on a static Gaussian saddle point of the gauge–Higgs model, computed in restricted families. Its limits, and what each affects:

1. *No fluctuations* of $\Phi$, $B$, the links or the multipliers: mean-field temperatures, with $t_c = 0.4$ eV, several hundred kelvin for $T_c$, no Berezinskii–Kosterlitz–Thouless suppression of $T_c$ (estimated in Sec. S5M), no configurational entropy of the packings, and a deconfined $SU(2)_g$ sector in the starred phases. The asterisks are saddle-point statements; beyond the saddle point that sector is expected to confine, into Néel order at small $p$ (Sec. S1B).

2. *One-channel decoupling* (Sec. S2C). A condensate receives two thirds of its exact Gaussian exchange energy. Both exchanges are treated alike, which relabels $(J_K, J_\perp)$ by a common factor; with the fixed link moduli this makes our couplings incomparable with microscopic exchanges.

3. *Exact spin rotation symmetry*: no magnetism, no triplet pairing, no spin stripes.

4. *Fixed band and mean density, no Coulomb repulsion.* Every point is labeled at fixed density; the coexistence that first-order boundaries imply is not drawn, and a long-range repulsion would turn it into domains.

5. *Restricted families.* No family holds a state with $B \neq 0$ and a period longer than 2; at $\kappa_2 = 0.004$ such states lie lower at $p \geq 0.22$ and at $p \geq 0.16$ above $T \approx 0.045$ (Sec. S5K). The paired $8 \times 8$ family is absent from most points of the refined grid, and some lowest states come from single starts (Sec. S5A).

6. *Finite cells and mesh.* Periods 1, 2, 4 and 8, periods 3, 6 and 12 for unpaired states on $12 \times 12$ and $8 \times 6$ cells, and 16 along one axis at a few points. The $8 \times 8$ cell is commensurate with the brick at $1/8$, and larger cells hold crystals of other periods that lie below the label at 62 points of the main diagram (Sec. S5F). The residual error of the mesh, $\eta_0$, is comparable to the margins of the brick at $1/8$ and at its neck. Evaluated on a $96 \times 96$ mesh with the fields held fixed, the column at $1/8$ and the neck stay brick, the neck by $1.2 \times 10^{-5}$ (Sec. S5F); apart from the 17 $\mathrm{FL}^*$ points minimized again on meshes up to $384 \times 384$ to test their currents (Sec. S5G), the states at twelve points minimized again on $96 \times 96$ (Sec. S5F), and the uniform $d$-SC states recomputed on meshes up to $192 \times 192$ for their stiffness and gaps (Sec. S5M), no state of these diagrams was minimized on a finer mesh. The continuations of $\mathrm{FL}^*$ to $T = 0.001$ are minimized on $48 \times 48$ meshes (Sec. S5G).

7. *The probe.* $\kappa_2$ is a probe without a microscopic derivation (Sec. S1G), and the cut dome appears within windows of $\kappa_2$ about 0.001 to 0.002 wide (Sec. S5H). The hopping of $\Phi$, the natural next term, is kept off (Sec. S1F).

8. *Lieb's theorem* concerns $U(1)$ hopping phases on a decoupled half-filled layer [14, 15]; for $SU(2)$ links it was checked numerically on $2 \times 2$ cells, and with $\Phi \neq 0$ the $f$ layer is not decoupled (Sec. S3C).

9. *Open:* whether the brick region at $\kappa_2 = 0.004$ stays connected and reaches $T \to 0$ at $1/8$ when its states are minimized on finer meshes (its neck leads by $1.2 \times 10^{-5}$ on $96 \times 96$ with fixed fields); the overdoped side at $\kappa_2 = 0.004$ with states of $B \neq 0$ modulated on the cell; the order of the onsets of the 2-$\mathrm{PDW}^*$ and the $\mathrm{FL}^* + 2$-DW(j); and the main set above $\kappa_2 = 0.005$.

## M. The $d$-SC: stiffness, gaps and the sign of the $f$ hopping

This subsection describes the uniform $d$-SC of the main set at two strengths of the probe: $\kappa_2 = 0.001$, the diagram of Fig. 2(b) of the main text, where the $d$-SC is the lowest state across the dome, and $\kappa_2 = 0.004$, the diagram of Fig. 3 of the main text, whose panel (d) shows the stiffness and the superconducting gap of the $d$-SC saddle point at $T = 0.005$, and the antinodal gap of the $\mathrm{FL}^*$ at $T = 0.15$. Figure S8(a) compares the stiffness at the two strengths; its panel (b) shows the gaps at $\kappa_2 = 0.001$.

*The diagram at $\kappa_2 = 0.001$.* Figure 2(b) of the main text is the production diagram of the main set at $\kappa_2 = 0.001$. Of its 1,165 cells in the window, 580 are $d$-SC, 327 FL$^*$, 215 FL, 12 FL$^*$ + 2-DW(j) and 31 2-PDW$^*$; no $d$-SC cell carries bond currents. Along $T = 0.005$ the $d$-SC is the label from $p = 0.035$ to 0.385, and FL from 0.39. The 2-PDW$^*$ keeps 31 cells, at $p \leq 0.03$ and in a thin band along the underdoped edge of the dome up to $(T, p) = (0.06, 0.06)$. At each doping we take as the saddle-point $T_c$ the zero of the free energy of the $d$-SC, measured from the lowest state of another category, interpolated linearly between the last row of the $d$-SC column above $T = 0.005$ and the next row (the midpoint of the two rows where the table holds no $d$-SC on the next row). It is 0.047 at $p = 0.05$, 0.082 at 0.10 and 0.149 at 0.20, and largest, 0.2195, at $p = 0.28$. At $(T, p) = (0.005, 1/8)$ the $d$-SC lies $3.59 \times 10^{-3}$ below the brick, 4.1% of the Lieb gain of a decoupled $f$ layer, and $3.91 \times 10^{-3}$ below the FL$^*$ + 4-DW (Table S10).

*Superfluid stiffness.* A uniform vector potential $A$ along $x$ enters the electron hopping as $c^\dagger_{is} c_{js} \to c^\dagger_{is} c_{js} e^{-\mathrm{i}A(x_j - x_i)}$ on every electron bond; the other fields see it only through the electrons. The stiffness is $\rho_s = d^2\mathcal{F}/dA^2$ at $A = 0$, per site, with every field, link and multiplier relaxed at each $A$; the stiffness of the phase of the charge-2$e$ pair field is $\rho_s/4$. We compute it for the $1 \times 1$ $d$-SC states of the production table, reproduced on $48 \times 48$ meshes to $10^{-8}$ per site and recomputed on $192 \times 192$ meshes. Four estimates, a five-point fit of $\mathcal{F}(A)$, central differences, the derivative of the current, and the Schur complement of the Hessian of $\mathcal{F}$ in the fields, agree to $4 \times 10^{-3}$ on $192 \times 192$ meshes at 16 check points; we use the fit. Its part slowest to converge, from the nodal points of the Fermi surface, is corrected at fixed fields with meshes up to $1536 \times 1536$; with this correction the values on $192 \times 192$ and $384 \times 384$ meshes agree to 0.5% at all 16 check points.

At $\kappa_2 = 0.001$ and $T = 0.005$ the stiffness grows linearly with doping across the dome: a fit over $p = 0.04$–$0.38$ gives $\rho_s = 1.243\,p + 0.001$, and $\rho_s/p$ lies between 1.11 (at $p = 0.04$) and 1.29 (at 0.24). The mean square of the bi-fundamental boson, $\overline{B^2}$, is 11.2–13.2 times $p$, and $\rho_s/\overline{B^2} = 0.090$–$0.108$. When the electrons are twisted, the phases of the $f$ links follow: per unit $A$ they turn by $-0.90$ at $p = 0.05$, $-0.81$ at 0.10, $-0.71$ at 0.15, $-0.61$ at 0.20, $-0.50$ at 0.25, $-0.38$ at 0.30 and $-0.21$ at 0.38, and those of the $g$ links by $+0.05$ to $+0.11$. In FL$^*$ the $f$ links take up the whole twist ($-0.99$ to $-1.03$ at four check points), and its $d^2\mathcal{F}/dA^2$ vanishes up to the error of the mesh, as for a normal metal. We read this as follows. The condensate $\Phi$ ties $f$ to the electrons, so a twist of the electrons passes to the $f$ links, and $B$, which ties $f$ to the neutral $g$ spinons, resists it. On the underdoped side, where the $f$ links take up 80–90% of the twist, $B$ alone resists it, hence $\rho_s \propto \overline{B^2}$; toward the top of the dome the $f$ links take about half of the twist, so that $\Phi$ and $B$ resist about equally, as two stiffnesses in series [50], yet $\rho_s/\overline{B^2}$ stays between 0.090 and 0.108. And $\overline{B^2}$ grows in proportion to $p$ because each doped hole frees the $f$ partner of an electron to bind to $g$.

*Phase fluctuations.* At $\kappa_2 = 0.001$, along the rows below $T_c$ at 12 dopings, the stiffness $\rho_s(T)$ was computed in the same way, and $\tilde{T}_\theta$ solves $\tilde{T}_\theta = \pi\rho_s(\tilde{T}_\theta)/8$, the Berezinskii–Kosterlitz–Thouless temperature of the phase of the pair field [51, 52]. $\tilde{T}_\theta/T_c$ is 0.46 at $p = 0.04$, 0.45 at 0.06, 0.48 at 0.08, 0.50 at 0.10, 0.51 at 0.12, 0.52 at 0.15, 0.49 at 0.20, 0.44 at 0.25, 0.40 at 0.28 and 0.67 at 0.30; at 0.33 and 0.36 the crossing lies above $T_c$, so phase fluctuations do not lower it there. Up to the top of the dome they would thus lower $T_c$ by about half, nearly uniformly in $p$.

*Energy and entropy.* The free energy of a state is $\mathcal{F}(T) = E(0) - \int_0^T S\,dT'$, so two states whose free energies cross at $T_\times$ obey the exact sum rule $\Delta E = \int_0^{T_\times} (S_{\mathrm{N}} - S_{\mathrm{SC}})\,dT$, with $\Delta E$ the energy gain of the state that is lower at $T = 0$. We read the entropy $S = -d\mathcal{F}/dT$ by finite differences along the rows of the production tables of the main set, at $\kappa_2 = 0.001$ and 0.004, and the energy $E = \mathcal{F} + TS$ on the lowest row, $T = 0.005$; the sum rule then holds to within 1.6% at every doping where the competitor is stored down to that row. The $d$-SC has almost no entropy at low temperature: at $p = 1/8$ and $\kappa_2 = 0.004$ it has $S = 0.0047$ at $T = 0.03$, against 0.0727 for FL$^*$. The metals have $S \approx \gamma T$, with $\gamma = S/T$ at $T = 0.02$–$0.03$ between 2.30 and 2.47 for FL$^*$ (2.52 for the FL$^*$ + 2-DW(j) at $p = 0.25$) and between 1.74 and 2.20 for FL. The estimate $T_\times \approx (2\Delta E/\gamma)^{1/2}$, which takes $S_{\mathrm{SC}} = 0$ and a constant $\gamma$, lies below the computed crossing of the $d$-SC with FL$^*$ by 6–14% for $p \leq 0.2$: at $\kappa_2 = 0.004$ the crossing lies at $T_\times = 0.0426$, 0.0647, 0.0748, 0.0856 and 0.1141 at $p = 0.05$, 0.10, 0.125, 0.15 and 0.20, and the estimate at 0.0397, 0.0609, 0.0703, 0.0793 and 0.0998. It lies below because the entropy of the $d$-SC grows toward $T_\times$. At $p = 0.25$–$0.36$, where the competitor is FL or FL$^*$ + 2-DW(j), the estimate lies up to 22% below the crossing; at $p = 0.25$ and 0.28 at $\kappa_2 = 0.001$ the competitor, FL$^*$ + 2-DW(j), is not stored at low temperature, and the check is not made. Where a density wave is the label at $\kappa_2 = 0.004$, its entropy lies between those of the $d$-SC and of FL$^*$ at 56 of the 67 points at which all three are stored. The 11 exceptions are the brick, at $p = 1/8$ for $T \leq 0.0375$ and at $p = 0.13$–$0.145$ for $T = 0.06$–$0.09$, whose entropy lies at or below that of the $d$-SC (0.0016 against 0.0047 at $T = 0.03$ and $p = 1/8$); on warming, the brick therefore gives way to the $d$-SC, as in Fig. 3(a) of the main text. At $\kappa_2 = 0.001$ all 5 such points lie in between.

*Gaps.* For a state, $E_c(\mathbf{k})$ is the smallest $|E|$ among its Bogoliubov states at $\mathbf{k}$ with electron weight at least 0.01: the lowest electron excitation energy at $\mathbf{k}$. Along 181 rays from $(\pi, \pi)$, $\mathbf{k} = (\pi - s\cos\phi, \pi - s\sin\phi)$ with $\phi$ from $45^\circ$ to $90^\circ$ in steps of $0.25^\circ$, this energy has its minimum $E_*(\phi)$ at a point $\mathbf{k}_*(\phi)$; these points form the minimum-gap locus. The antinodal gap is the minimum of $E_c$ on the two whole zone edges,

$$\Delta_{\mathrm{AN}} = \min_k \, \min\left[E_c(\pi, k), E_c(k, \pi)\right]. \tag{S79}$$

In the $d$-SC, which keeps the fourfold rotation and the mirrors, the four half edges are equivalent and $\Delta_{\rm AN} = E_*(90^\circ)$; at every doping of both strengths of the probe it is also the largest $E_*$ along the locus. An FL$^*$ with currents breaks these symmetries, and the halves of an edge differ. The Bogoliubov charge $q$ of a quasiparticle is its particle weight minus its hole weight in the frame in which $\Phi$ and $B$ are proportional to the identity, where $f$ and $g$ carry the electron's charge. For a single band with dispersion $\xi_{\mathbf{k}}$ and gap function $\Delta_{\mathbf{k}}$, a quasiparticle has $E^2 = \xi_{\mathbf{k}}^2 + |\Delta_{\mathbf{k}}|^2$ and $q = \xi_{\mathbf{k}}/E$, so that $(1 - q^2)^{1/2}E = |\Delta_{\mathbf{k}}|$, the gap function projected on that band. We therefore call $|q|E$ the band part of a quasiparticle energy and $(1 - q^2)^{1/2}E$ its pairing part; the two add in quadrature. The superconducting gap is the largest pairing part along the locus,

$$\Delta_{\rm SC} = \max_{\phi} \left[1 - q_*(\phi)^2\right]^{1/2} E_*(\phi), \tag{S80}$$

with $q_*(\phi)$ the charge at $\mathbf{k}_*(\phi)$. It reads the pairing off the exact quasiparticles, with no unpaired band as a reference. For a single band the locus lies close to the Fermi surface, where $q_* \approx 0$, and $\Delta_{\rm SC}$ is close to the maximum of $|\Delta_{\mathbf{k}}|$ on the Fermi surface. Where the band crosses the Fermi level, $q_* \approx 0$ and $E_*$ is all pairing part; where the condensates gap the band, as on the zone edge at low doping, $E_*$ also holds a band part, which $\Delta_{\rm AN}$ keeps and $\Delta_{\rm SC}$ removes. Each ray holds 1,500 points; the minima of Eq. (S79) are taken on 3,001 points of each whole edge at $\kappa_2 = 0.001$ and for every FL$^*$, and on the ray $\phi = 90^\circ$ for the $d$-SC at $\kappa_2 = 0.004$. $\Delta_{\rm AN}$ changes by less than $10^{-10}$ when the weight threshold is 0.001 or 0.1, and by at most 3.5% on $96 \times 96$ meshes. We do not use $E_c(\pi, 0)$: in this band $(\pi, 0)$ lies below the Fermi level at every doping of the dome, by 0.97 at $p = 0.01$ and 0.26 at 0.30 (Sec. S1C), so that $E_c(\pi, 0)$ mostly measures the depth of the band there. The $d$-SC and the FL$^*$ are the uniform states of the production table at each doping, re-minimized on $48 \times 48$ meshes to $10^{-8}$ per site.

At $T = 0.005$ and $\kappa_2 = 0.001$ [Fig. S8(b)], $\Delta_{\rm AN}$ of the $d$-SC rises from 0.253 at $p = 0.035$ to 0.520 at 0.23 and falls to 0.253 at 0.385. Its minimum moves along the edge from $k_y = \pm 0.455\pi$ at $p = 0.035$ to $\pm 0.067\pi$ at 0.385, and its charge falls from $|q| = 0.94$ to 0.05: the band part is 0.24–0.29 up to $p = 0.20$ and falls to 0.013 at 0.385, while the pairing part grows from 0.085 at $p = 0.035$ to 0.468 at 0.25 and falls to 0.253 at 0.385. $\Delta_{\rm SC}$ is 0.149 at $p = 0.04$, largest, 0.468, at 0.25, and 0.264 at 0.38. The uniform FL$^*$, metastable at this temperature, has instead an antinodal gap that grows toward low doping: 0.144 at $p = 0.01$, 0.109 at 0.05, 0.051 at 0.10 and 0.007 at 0.14, and below $10^{-3}$ from 0.15, where one half of each zone edge becomes gapless (the FL$^*$ breaks the fourfold rotation, and the two halves of an edge differ). The bare band has no antinodal gap: it crosses the Fermi level on the zone edge at every doping below 0.50.

*At* $\kappa_2 = 0.004$. Figure 3(d) of the main text shows the uniform $d$-SC saddle point at $\kappa_2 = 0.004$ and $T = 0.005$ at the dopings computed from $p = 0.005$ to 0.30; its region in Fig. 3(a) ends at 0.305, and at the next doping computed, 0.31, FL is the label. The curves include the dopings where another state is lower (the FL$^*$ + brick near 1/8 and the states of the caveat of Sec. S5K at $p \geq 0.22$). Its stiffness again grows nearly linearly with $p$: $\rho_s/p$ lies between 1.12 and 1.43 for $p = 0.04$–$0.30$, where a fit gives $\rho_s = 1.397\,p - 0.023$, and one through the origin $\rho_s = 1.29\,p$; $\overline{B^2}/p$ lies between 11.75 and 14.28 and $\rho_s/\overline{B^2}$ between 0.095 and 0.102, as at $\kappa_2 = 0.001$. The temperature $\tilde{T}_\theta$, computed as above along the rows below $T_c$, is $0.36\,T_c$ at $p = 0.03$, 0.47 at 0.05, 0.55 at 0.08, 0.59 at 0.10, 0.61 at 0.12, 0.68 at 0.18, 0.59 at 0.20 and 0.50 at 0.25, and 0.88 at 0.15, where the crystal depresses $T_c$; at 0.28 and 0.30 the crossing lies above $T_c$. On the underdoped side $\tilde{T}_\theta$ is proportional to $p$, $\tilde{T}_\theta/p = 0.37$–$0.40$ for $p = 0.05$–$0.12$, and its fraction of $T_c$ is smallest at the lowest dopings, as in the scenario of Ref. [52], where phase fluctuations set $T_c$ on the underdoped side.

The superconducting gap $\Delta_{\rm SC}$ is 0.036 at $p = 0.005$; 0.147, 0.191, 0.244 and 0.333 at $p = 0.05$, 0.10, 0.15 and 0.20; largest, 0.434, at 0.27; and 0.370 at 0.30. Up to $p = 0.15$ its maximum lies off the zone edge, at $\phi = 46^\circ$ for $p = 0.005$, $59^\circ$ for 0.10 and $71.5^\circ$ for 0.15; from 0.16 it lies on the edge, where $\Delta_{\rm SC}$ is the pairing part of the antinodal gap. For $p = 0.02$–$0.15$ it follows the root-mean-square boson, $\Delta_{\rm SC}/(\overline{B^2})^{1/2} = 0.175$–$0.197$, while $\overline{B^2}/p = 11.7$–$12.0$, so that $\Delta_{\rm SC}$ grows about as $p^{1/2}$ (a power law fitted over this range has exponent 0.44, against 1.07 for $\rho_s$); at $p = 0.005$ and 0.01 the ratio is 0.146 and 0.145. The stiffness, which follows $\overline{B^2}$, therefore falls faster toward low doping: $\rho_s/\Delta_{\rm SC}$ lies between 0.735 and 0.764 for $p = 0.14$–$0.25$, and is 0.685 at $p = 0.12$, 0.619 at 0.10, 0.382 at 0.05, 0.218 at 0.02 and 0.124 at 0.005; beyond 0.25 it rises, to 1.155 at 0.30. Against the saddle-point $T_c$ of Fig. 3(a) of the main text, $2\Delta_{\rm SC}/T_c$ lies between 5.3 and 7.4 for $p = 0.01$–$0.12$ and 0.16–0.26, and is larger next to the crystal ($p = 0.13$–$0.15$) and beyond 0.26, where competing states cut $T_c$ short.

The antinodal gap of this $d$-SC, not drawn in Fig. 3(d), stays finite at low doping: it is 0.175 at $p = 0.005$; 0.244, 0.298, 0.354 and 0.421 at $p = 0.05$, 0.10, 0.15 and 0.20; largest, 0.478, at 0.25; and 0.374 at 0.30. Its minimum lies on the edge at $k_y = \pm 0.48\pi$ at $p = 0.005$, $\pm 0.41\pi$ at 0.10, $\pm 0.31\pi$ at 0.20 and $\pm 0.12\pi$ at 0.30. At low doping it is mostly a band gap: its charge is $|q| = 1.00$ at $p = 0.005$, 0.93 at 0.05, 0.84 at 0.10, 0.61 at 0.20 and 0.14 at 0.30, so that its band part stays between 0.17 and 0.26 up to $p = 0.25$, while its pairing part grows from 0.016 at $p = 0.005$ to 0.420 at 0.25.

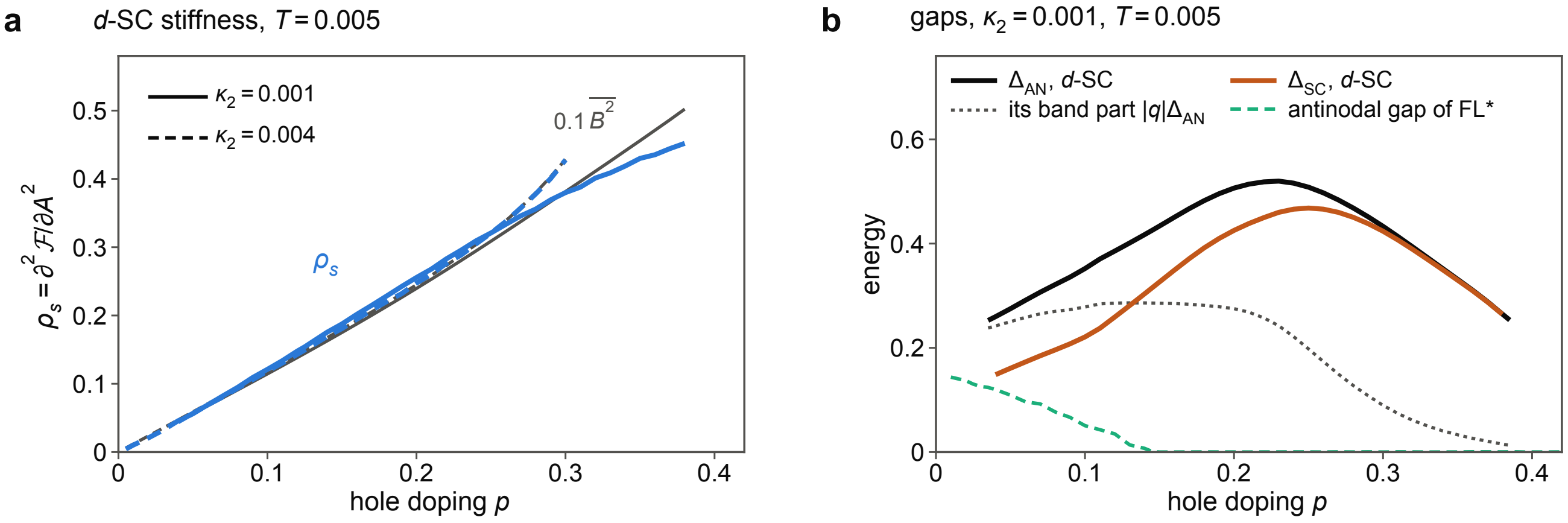


FIG. S8. The uniform $d$-SC of the main set $(0.3, 1, 7, 7.2)$ at $T = 0.005$. (a) Superfluid stiffness $\rho_s$ and $0.1\,\overline{B^2}$ at $\kappa_2 = 0.001$ (solid) and 0.004 (dashed). (b) At $\kappa_2 = 0.001$, where the $d$-SC is the lowest state: its antinodal gap $\Delta_{\mathrm{AN}}$ [Eq. (S79)], the band part $|q|\Delta_{\mathrm{AN}}$ of that gap, and its superconducting gap $\Delta_{\mathrm{SC}}$ [Eq. (S80)]; dashed: the antinodal gap of the uniform $\mathrm{FL}^*$ at the same temperature, metastable where the $d$-SC is lowest. Figure 3(d) of the main text shows $\rho_s$ and $\Delta_{\mathrm{SC}}$ of the $d$-SC at $\kappa_2 = 0.004$, and the antinodal gap of the $\mathrm{FL}^*$ at $T = 0.15$.

*The* $\mathrm{FL}^*$ *at* $T = 0.15$. The dashed curve of Fig. 3(d) of the main text is the antinodal gap, Eq. (S79), of the $\mathrm{FL}^*$ at $T = 0.15$, drawn where Fig. 3(a) shows the $\mathrm{FL}^*$ on that row, $p = 0.01$–$0.23$ (at 0.235 the $\mathrm{FL}^*$ + 2-DW(j) follows). It is taken from the cuts at $\kappa_2 = 0.001$: $H_2$ vanishes in a state that conserves charge, and the free energies of the $\mathrm{FL}^*$ at $\kappa_2 = 0.001$ and 0.004 agree to $2 \times 10^{-14}$ at all 1,332 points stored at both. The gap falls monotonically with doping: it is 0.668 at $p = 0.01$, 0.430 at 0.05, 0.330 at 0.10, 0.304 at 0.12, 0.283 at 0.14, 0.210 at 0.15, 0.089 at 0.20 and 0.035 at 0.23, and it closes at 0.25, beyond the region of the $\mathrm{FL}^*$. The drop between $p = 0.14$ and 0.145 marks the onset of currents: from $p = 0.145$ the $\mathrm{FL}^*$ carries currents at this temperature, and the two halves of an edge differ. At every point the quasiparticle at the minimum has $|q| = 1$ and every pairing part is below $2 \times 10^{-8}$: the gap is a band gap, without pairing. The same fall with doping holds at every temperature computed, $T = 0.005$, 0.0525, 0.105, 0.15 and 0.25, where the gap closes at $p = 0.15$, 0.17, 0.21, 0.25 and 0.38; at fixed doping it grows with temperature, at $p = 0.01$ from 0.144 at $T = 0.005$ to 0.274, 0.477, 0.668 and 0.990.

*Sign of the $f$ hopping.* In the gauge $\Phi_i = |\Phi_i|\mathbf{1}$ the $f$ spinons carry the electron's charge, and the nearest-neighbor element of their hopping can be compared with that of the electrons, whose hopping is $t_c = 1$ in $H = -t_c \sum c^\dagger c + \ldots$. We evaluate it at fixed fields, as the particle entry of $W(\mathrm{i}t_f U^f_{ij})W^\dagger$ with $W = \hat{\Phi}^\dagger$, on 73 $d$-SC states at $T = 0.005$ ($\kappa_2 = 0$, 0.001 and 0.004; $p = 0.005$–$0.42$) and on 18 uniform $\mathrm{FL}^*$ states ($T = 0.005$ and 0.105; $p = 0.02$–$0.22$). In every $d$-SC the element is real, and the $f$ hopping, in the electrons' convention, is negative: from $-0.299$ at $p = 0.04$ to $-0.255$ at $p = 0.30$ at $\kappa_2 = 0.001$, and $-0.225$ at $p = 0.42$ at $\kappa_2 = 0$. In the $\mathrm{FL}^*$ without currents it is $-t_f = -0.300$. Where the $\mathrm{FL}^*$ carries currents the element has a phase of up to $0.22\pi$ about this value, and its part even under time reversal keeps the opposite sign, at 0.76 to 1.00 of its magnitude. A check that does not depend on the convention compares the bandwidths $\varepsilon(0,0) - \varepsilon(\pi,\pi) = -8t_{\mathrm{nn}}$ of the particle entries of the electron and $f$ blocks of the Bloch Hamiltonian in this gauge: $-8.000$ for the electrons, against $+2.39$, $+2.32$ and $+2.04$ for $f$ in the $d$-SC at $p = 0.05$, 0.15 and 0.30 ($\kappa_2 = 0.001$), and $+2.40$ and $+2.27$ in the $\mathrm{FL}^*$ at $(T, p) = (0.105, 0.05)$ and $(0.005, 0.10)$. Level repulsion favors this sign: with opposite dispersions, each occupied electron state meets an empty $f$ state at the same momentum, so that the hybridization through $\Phi$ lowers the energy at every momentum. We have not compared the free energies of the two signs directly. Earlier ancilla theories argued for this sign heuristically, from the coherent motion of an electron bound to its correlation hole [1], and chose it to place the hole pockets of $\mathrm{FL}^*$ [1, 4].

### N. Cross-seeding of the pairing-muted crystals

*Why.* In the pairing-muted diagram of the main set the kind of crystal that is lowest changes from point to point [Fig. 2(c) of the main text]. The searches that produced it (Sec. S4B) run their chains upward in temperature, from $T = 0.005$ and again from 0.105, and seed each doping on its own. A crystal that a chain reaches only at a higher row, or only at another doping, is then never tried below that row or at the neighboring doping, so the interlacing could be an artifact of trapping in local minima.

*Protocol.* The sources are all 607 unpaired $8 \times 8$ states that the regular join keeps for this diagram (one per point and category of density wave) at the 15 dopings $p = 0.04$–$0.26$ of its grid and the 11 rows $T \leq 0.16$. Each source starts a minimization at each neighboring point inside this window: one row lower at the same doping, and the neighboring dopings of the grid on the same row. The start is the source's fields and multipliers; the solver, cell, mesh and tolerances are those of the production, and each result is labeled, and tested for regularity, by the production rules. The first round made 1,721 minimizations. A second round started the 36 results that lay below the stored best of their category at their point (98 minimizations), and a third the 2 results of the second round that did (6 minimizations); the third found nothing lower. All 1,825 minimizations converged, 1,720 to regular and 105 to irregular states, and every one of the 165 points of the window received at least one.

*Results.* At 3 of the 165 points a regular state of another category lies below the label: at $(T, p) = (0.075, 0.125)$ an $\mathrm{FL}^* + 8$-DW, $8.2 \times 10^{-5}$ below $\mathrm{FL}^*$; at $(0.09, 0.22)$ an $\mathrm{FL}^* + 4$-DW, $2.45 \times 10^{-4}$ below the brick; and at $(0.075, 0.22)$, in the second round, an $\mathrm{FL}^* + 4$-DW, $2.9 \times 10^{-5}$ below the $\mathrm{FL}^* + 8$-DW. At 5 more points a lower state of the label's own category was found, by $1.9 \times 10^{-6}$ (below the resolution of Sec. S4C) to $2.4 \times 10^{-4}$: bricks at $(0.03, 0.16)$, $(0.045, 0.155)$ and $(0.045, 0.16)$, an $\mathrm{FL}^* + 8$-DW at $(0.045, 0.22)$ and an $\mathrm{FL}^* + 4$-DW at $(0.105, 0.24)$. The other 157 labels hold. The diagrams are not redrawn.

Irregular states lie below the label at 24 points, at $p = 0.10$–$0.24$ and $T = 0.005$–$0.105$, by $1.1 \times 10^{-5}$ to $5.7 \times 10^{-3}$; 23 of them carry the category $\mathrm{FL}^* + 8$-DW apart from their irregularity. The gain exceeds $10^{-3}$ at 15 points, all at $p = 0.18$–$0.24$: $5.7 \times 10^{-3}$ at $(0.015, 0.22)$, $5.6 \times 10^{-3}$ at $(0.005, 0.22)$ and $5.0 \times 10^{-3}$ at $(0.015, 0.20)$. The regular join refuses them (Sec. S4B), as it refuses the irregular states of the production search.

*Reading.* Trapping in local minima does not explain the interlacing: cross-seeding changes 3 of 165 labels, each by less than $2.5 \times 10^{-4}$, and the search runs dry in its third round. The interlacing reflects the closeness of the crystal kinds, whose median lead over the next crystal is $1.6 \times 10^{-4}$ (Sec. S5I), and their commensuration with the $8 \times 8$ cell (Sec. S5C). Near $p = 0.2$ at the lowest rows the regular rule also hides irregular states up to $5.7 \times 10^{-3}$ below the labels.

# S6. DATA AND CODE AVAILABILITY

The phase diagrams of this paper are the regular joins of the production records of the three coupling sets of Table S2 (Sec. S4B). For every point of every diagram the data hold the label, its free energy and those of the lowest state of every other category and family, the flags of Sec. S5A, and the fields of the lowest states in slim form: moduli and fluxes of the Higgs fields and links, densities and folded currents. The checks with every field free of Sec. S5K are stored in the same form, and the $96 \times 96$ check of Sec. S4B as its table of free energies and its labels per point. The scripts of the figures produce Figs. 2 and 3 of the main text and Figs. S2–S8 from these files and print every number of their captions; two further scripts compute every number quoted in the main text and in this Supplemental Material, each with the file it comes from, into one list, except those of four checks that their own scripts compute and store: the test of the $\mathrm{FL}^*$ currents on finer meshes (Secs. S4B, S5G), with its table of free energies, fields and currents per point and mesh; the convex-hull reading of Sec. S4C; the stiffness, gaps and $f$ hopping of the $d$-SC (Sec. S5M), with its energy–entropy reading; and the cross-seeding of the pairing-muted crystals (Sec. S5N), with its record of every minimization. The two bias values of Sec. S4B that come from earlier tests are copied into that list with their sources. The data, these scripts, the code of the solver and the plotting code will be deposited in a public GitHub repository, with an archival copy under a persistent identifier, at publication.

---



\end{document}